\pdfoutput=1
\documentclass[11pt,a4paper]{article}

\newif\ifanonymous
\anonymousfalse

\usepackage[margin=1in]{geometry}
\usepackage[T1]{fontenc}
\usepackage[utf8]{inputenc}
\usepackage{lmodern}
\usepackage{amsmath,amssymb,amsthm,bm}
\usepackage{booktabs}
\usepackage{array}
\usepackage{tabularx}
\usepackage{multirow}
\usepackage{graphicx}
\usepackage{xcolor}
\usepackage{algorithm}
\usepackage{algpseudocode}
\usepackage{url}
\usepackage[
  colorlinks=true,
  citecolor=blue!60!black,
  linkcolor=blue!60!black,
  urlcolor=blue!60!black,
  pdftitle={Parameter Recovery of Parallel-Residual Transformers under Finite Precision: Attack on Pythia-14M}
]{hyperref}

\ifanonymous
  \hypersetup{pdfauthor={Anonymous Submission}}
\else
  \hypersetup{pdfauthor={Yantian Shen, Jiashuo Liu, Yi Chen, Anyu Wang, Xiaoyun Wang}}
\fi

\theoremstyle{plain}
\newtheorem{theorem}{Theorem}[section]
\newtheorem{proposition}[theorem]{Proposition}
\newtheorem{lemma}[theorem]{Lemma}

\theoremstyle{definition}

\theoremstyle{remark}
\newtheorem{remark}[theorem]{Remark}

\newcommand{\keywords}[1]{%
  \par\medskip\noindent\textbf{Keywords: }%
  {\def\and{\unskip\ $\cdot$\ \ignorespaces}#1}%
}

\newcommand{\R}{\mathbb{R}}

\newcommand{\E}{\mathbb{E}}
\newcommand{\1}{\mathbf{1}}
\newcommand{\tr}{\operatorname{tr}}

\newcommand{\diag}{\operatorname{diag}}
\newcommand{\erf}{\operatorname{erf}}

\newcommand{\GELU}{\operatorname{GELU}}
\newcommand{\SiLU}{\operatorname{SiLU}}
\newcommand{\LN}{\operatorname{LN}}

\newcommand{\FinalLN}{\operatorname{FinalLN}}
\newcommand{\softmax}{\operatorname{softmax}}
\newcommand{\logit}{\operatorname{logit}}

\newcommand{\rms}{\operatorname{rms}}

\newcommand{\fl}{\operatorname{fl}}
\newcommand{\epsmach}{\epsilon_{\mathrm{mach}}}
\newcommand{\Frob}{\mathrm{F}}
\newcommand{\T}{\top}
\newcommand{\OV}{\mathrm{OV}}
\newcommand{\stat}{\mathrm{stat}}
\newcommand{\rot}{\mathrm{rot}}
\newcommand{\tot}{\mathrm{tot}}
\newcommand{\eff}{\mathrm{eff}}
\newcommand{\unemb}{\mathrm{out}}
\newcommand{\quot}{\mathrm{quot}}
\newcommand{\RealTok}{\textnormal{\textsc{RealTok}}}

\newcommand{\DetTokTotal}{1,901,966}
\newcommand{\DetTokMillion}{1.90}
\newcommand{\DetCallsTotal}{446}
\newcommand{\DetSeqsTotal}{1,001,331}
\newcommand{\DetExtSec}{2870.8}
\newcommand{\DetExtMin}{47.8}
\newcommand{\DetEvalSec}{199.5}

\newcommand{\DetTokStageZero}{2,110}
\newcommand{\DetTokStageOneA}{177,056}
\newcommand{\DetTokStageOneB}{768,036}
\newcommand{\DetTokStageTwo}{782,476}
\newcommand{\DetTokStageThree}{20,992}
\newcommand{\DetTokStageFour}{151,296}
\newcommand{\DetWlmRel}{1.83\times 10^{-7}}
\newcommand{\DetBlmRel}{3.48\times 10^{-8}}
\newcommand{\DetWlmLinf}{5.71\times 10^{-7}}

\newcommand{\DetHeadsExt}{24}
\newcommand{\DetHeadsExp}{24}
\newcommand{\DetHeadLayerAcc}{100.0\%}
\newcommand{\DetMovCosMed}{0.99999998}
\newcommand{\DetMovCosMin}{0.9999991}
\newcommand{\DetMovLinfMax}{1.72\times 10^{-5}}
\newcommand{\DetMovLinfMed}{6.34\times 10^{-6}}

\newcommand{\DetFfnMatched}{3,072}
\newcommand{\DetFfnExpected}{3,072}
\newcommand{\DetFfnPrec}{100.0\%}
\newcommand{\DetFfnRec}{100.0\%}
\newcommand{\DetFfnLayerAcc}{100.0\%}
\newcommand{\DetWRelMed}{1.36\times 10^{-4}}
\newcommand{\DetWRelMedPct}{0.0136\%}
\newcommand{\DetWRelPNinety}{3.33\times 10^{-4}}
\newcommand{\DetARelMed}{2.06\times 10^{-4}}
\newcommand{\DetWCosMed}{0.99999999}

\newcommand{\DetCBlockPRel}{1.27\times 10^{-3}}
\newcommand{\DetCBlockFullRel}{8.19\times 10^{-3}}

\newcommand{\DetStageTwoPreTpi}{2,849}
\newcommand{\DetStageTwoRemTail}{223}
\newcommand{\DetGZeroValRel}{6.86\times 10^{-5}}
\newcommand{\DetCliffA}{9.26}
\newcommand{\DetCliffB}{8.33}
\newcommand{\DetGlueAffMin}{0.9910}
\newcommand{\DetGlueAffMed}{0.9993}
\newcommand{\DetVpSymErr}{6.20\times 10^{-16}}
\newcommand{\DetVpCondG}{888.4}
\newcommand{\DetVpRankJump}{9.93\times 10^{-6}}
\newcommand{\DetVpTailLeak}{4.60\times 10^{-4}}
\newcommand{\DetDgZeroSOneB}{7.02\times 10^{-4}}
\newcommand{\DetDgZeroSFour}{6.71\times 10^{-4}}
\newcommand{\DetAdjErrSThree}{1.39\times 10^{-18}}
\newcommand{\DetGaugeBalDiff}{1.60\times 10^{-16}}
\newcommand{\DetAdjErrLie}{7.13\times 10^{-18}}
\newcommand{\DetAdjErrBias}{8.05\times 10^{-19}}
\newcommand{\DetValMotifInit}{0.0259}
\newcommand{\DetValMotifFinal}{0.0142}
\newcommand{\DetHeadMovLZeroHZero}{1.64\times 10^{-5}}
\newcommand{\DetHeadMovLZeroHOne}{6.22\times 10^{-6}}
\newcommand{\DetHeadMovLZeroHTwo}{1.72\times 10^{-5}}
\newcommand{\DetHeadMovLZeroHThree}{1.24\times 10^{-5}}
\newcommand{\DetLayerMovMaxLZero}{1.72\times 10^{-5}}
\newcommand{\DetLayerFfnMatchLZero}{512}
\newcommand{\DetLayerFfnExpLZero}{512}
\newcommand{\DetHeadMovLOneHZero}{6.47\times 10^{-6}}
\newcommand{\DetHeadMovLOneHOne}{1.11\times 10^{-5}}
\newcommand{\DetHeadMovLOneHTwo}{9.37\times 10^{-6}}
\newcommand{\DetHeadMovLOneHThree}{1.08\times 10^{-5}}
\newcommand{\DetLayerMovMaxLOne}{1.11\times 10^{-5}}
\newcommand{\DetLayerFfnMatchLOne}{512}
\newcommand{\DetLayerFfnExpLOne}{512}
\newcommand{\DetHeadMovLTwoHZero}{1.08\times 10^{-5}}
\newcommand{\DetHeadMovLTwoHOne}{4.57\times 10^{-6}}
\newcommand{\DetHeadMovLTwoHTwo}{1.63\times 10^{-5}}
\newcommand{\DetHeadMovLTwoHThree}{5.73\times 10^{-6}}
\newcommand{\DetLayerMovMaxLTwo}{1.63\times 10^{-5}}
\newcommand{\DetLayerFfnMatchLTwo}{512}
\newcommand{\DetLayerFfnExpLTwo}{512}
\newcommand{\DetHeadMovLThreeHZero}{1.32\times 10^{-5}}
\newcommand{\DetHeadMovLThreeHOne}{1.17\times 10^{-5}}
\newcommand{\DetHeadMovLThreeHTwo}{4.55\times 10^{-6}}
\newcommand{\DetHeadMovLThreeHThree}{1.08\times 10^{-5}}
\newcommand{\DetLayerMovMaxLThree}{1.32\times 10^{-5}}
\newcommand{\DetLayerFfnMatchLThree}{512}
\newcommand{\DetLayerFfnExpLThree}{512}
\newcommand{\DetHeadMovLFourHZero}{4.84\times 10^{-6}}
\newcommand{\DetHeadMovLFourHOne}{4.70\times 10^{-6}}
\newcommand{\DetHeadMovLFourHTwo}{4.54\times 10^{-6}}
\newcommand{\DetHeadMovLFourHThree}{5.28\times 10^{-6}}
\newcommand{\DetLayerMovMaxLFour}{5.28\times 10^{-6}}
\newcommand{\DetLayerFfnMatchLFour}{512}
\newcommand{\DetLayerFfnExpLFour}{512}
\newcommand{\DetHeadMovLFiveHZero}{3.55\times 10^{-6}}
\newcommand{\DetHeadMovLFiveHOne}{4.17\times 10^{-6}}
\newcommand{\DetHeadMovLFiveHTwo}{3.96\times 10^{-6}}
\newcommand{\DetHeadMovLFiveHThree}{6.20\times 10^{-6}}
\newcommand{\DetLayerMovMaxLFive}{6.20\times 10^{-6}}
\newcommand{\DetLayerFfnMatchLFive}{512}
\newcommand{\DetLayerFfnExpLFive}{512}
\newcommand{\DetRTTopOne}{99.07\%}
\newcommand{\DetRTTopFive}{100.00\%}
\newcommand{\DetRTPplSurr}{360.82}
\newcommand{\DetRTPplVic}{360.68}
\newcommand{\DetRTPplDrift}{0.041\%}
\newcommand{\DetRTKL}{1.92\times 10^{-4}}
\newcommand{\DetRTXSRel}{7.90\times 10^{-3}}
\newcommand{\DetWTCXValTopOne}{99.02\%}

\newcommand{\DetWTCXTstTopOne}{99.16\%}
\newcommand{\DetWTCXTstTopFive}{100.00\%}

\newcommand{\DetWTCXTstDrift}{0.128\%}
\newcommand{\DetWTCXTstKL}{2.05\times 10^{-4}}
\newcommand{\DetWTCXTstXSRel}{7.82\times 10^{-3}}
\newcommand{\DetWTValTopOne}{97.88\%}
\newcommand{\DetWTValTopFive}{99.99\%}
\newcommand{\DetWTValPplSurr}{58.44}
\newcommand{\DetWTValPplVic}{58.11}
\newcommand{\DetWTValDrift}{0.560\%}

\newcommand{\DetWTTstTopOne}{97.55\%}
\newcommand{\DetWTTstTopFive}{100.00\%}
\newcommand{\DetWTTstPplSurr}{78.16}
\newcommand{\DetWTTstPplVic}{77.55}
\newcommand{\DetWTTstDrift}{0.779\%}
\newcommand{\DetWTTstKL}{1.02\times 10^{-3}}
\newcommand{\DetWTTstXSRel}{1.76\times 10^{-2}}
\newcommand{\DetWTTstPosATopOne}{98.19\%}
\newcommand{\DetWTTstPosATopFive}{100.00\%}
\newcommand{\DetWTTstPosAKL}{4.00\times 10^{-4}}
\newcommand{\DetWTTstPosAXSRel}{1.12\times 10^{-2}}
\newcommand{\DetWTTstPosADrift}{0.43\%}
\newcommand{\DetWTValPosATopOne}{98.54\%}
\newcommand{\DetWTTstPosBTopOne}{97.51\%}
\newcommand{\DetWTTstPosBTopFive}{100.00\%}
\newcommand{\DetWTTstPosBKL}{8.00\times 10^{-4}}
\newcommand{\DetWTTstPosBXSRel}{1.59\times 10^{-2}}
\newcommand{\DetWTTstPosBDrift}{0.70\%}
\newcommand{\DetWTValPosBTopOne}{98.05\%}
\newcommand{\DetWTTstPosCTopOne}{97.36\%}
\newcommand{\DetWTTstPosCTopFive}{100.00\%}
\newcommand{\DetWTTstPosCKL}{1.25\times 10^{-3}}
\newcommand{\DetWTTstPosCXSRel}{1.91\times 10^{-2}}
\newcommand{\DetWTTstPosCDrift}{1.07\%}
\newcommand{\DetWTValPosCTopOne}{97.85\%}
\newcommand{\DetWTTstPosDTopOne}{97.12\%}
\newcommand{\DetWTTstPosDTopFive}{100.00\%}
\newcommand{\DetWTTstPosDKL}{1.63\times 10^{-3}}
\newcommand{\DetWTTstPosDXSRel}{2.23\times 10^{-2}}
\newcommand{\DetWTTstPosDDrift}{0.89\%}
\newcommand{\DetWTValPosDTopOne}{97.07\%}
\newcommand{\ProgBTok}{4,599,854}
\newcommand{\ProgBExtMin}{21.2}
\newcommand{\ProgBMovMax}{2.32\times 10^{-4}}
\newcommand{\ProgBFfnMatched}{3,071}
\newcommand{\ProgBFfnLayerAcc}{96.6\%}
\newcommand{\ProgBCPRel}{2.19\times 10^{0}}
\newcommand{\ProgBRTTopOne}{16.21\%}
\newcommand{\ProgBWTCXTstTopOne}{13.52\%}
\newcommand{\ProgBWTTstTopOne}{8.52\%}
\newcommand{\ProgBWTValTopOne}{9.52\%}
\newcommand{\ProgCTok}{4,608,862}
\newcommand{\ProgCExtMin}{48.5}
\newcommand{\ProgCMovMax}{2.29\times 10^{-4}}
\newcommand{\ProgCFfnMatched}{3,072}
\newcommand{\ProgCFfnLayerAcc}{100.0\%}
\newcommand{\ProgCCPRel}{5.91\times 10^{-3}}
\newcommand{\ProgCRTTopOne}{96.78\%}
\newcommand{\ProgCWTCXTstTopOne}{95.94\%}
\newcommand{\ProgCWTTstTopOne}{86.87\%}
\newcommand{\ProgCWTValTopOne}{87.05\%}
\newcommand{\ProgDTok}{1,692,010}
\newcommand{\ProgDExtMin}{47.9}
\newcommand{\ProgDMovMax}{1.06\times 10^{-4}}
\newcommand{\ProgDFfnMatched}{3,072}
\newcommand{\ProgDFfnLayerAcc}{100.0\%}
\newcommand{\ProgDCPRel}{5.07\times 10^{-3}}
\newcommand{\ProgDRTTopOne}{95.80\%}
\newcommand{\ProgDWTCXTstTopOne}{95.61\%}
\newcommand{\ProgDWTTstTopOne}{88.93\%}
\newcommand{\ProgDWTValTopOne}{88.89\%}
\newcommand{\ProgETok}{1,875,342}
\newcommand{\ProgEExtMin}{43.5}
\newcommand{\ProgEMovMax}{3.04\times 10^{-5}}
\newcommand{\ProgEFfnMatched}{3,072}
\newcommand{\ProgEFfnLayerAcc}{100.0\%}
\newcommand{\ProgECPRel}{2.87\times 10^{-3}}
\newcommand{\ProgERTTopOne}{97.36\%}
\newcommand{\ProgEWTCXTstTopOne}{97.13\%}
\newcommand{\ProgEWTTstTopOne}{93.43\%}
\newcommand{\ProgEWTValTopOne}{92.91\%}
\newcommand{\ProgFTok}{1,875,342}
\newcommand{\ProgFExtMin}{49.1}
\newcommand{\ProgFMovMax}{7.96\times 10^{-5}}
\newcommand{\ProgFFfnMatched}{3,072}
\newcommand{\ProgFFfnLayerAcc}{100.0\%}
\newcommand{\ProgFCPRel}{2.13\times 10^{-3}}
\newcommand{\ProgFRTTopOne}{98.00\%}
\newcommand{\ProgFWTCXTstTopOne}{98.05\%}
\newcommand{\ProgFWTTstTopOne}{95.29\%}
\newcommand{\ProgFWTValTopOne}{95.68\%}
\newcommand{\ProgGTok}{1,875,342}
\newcommand{\ProgGExtMin}{54.0}
\newcommand{\ProgGMovMax}{3.29\times 10^{-5}}
\newcommand{\ProgGFfnMatched}{3,072}
\newcommand{\ProgGFfnLayerAcc}{100.0\%}
\newcommand{\ProgGCPRel}{1.89\times 10^{-3}}
\newcommand{\ProgGRTTopOne}{99.27\%}
\newcommand{\ProgGWTCXTstTopOne}{99.08\%}
\newcommand{\ProgGWTTstTopOne}{97.45\%}
\newcommand{\ProgGWTValTopOne}{98.14\%}

\newcommand{\GqaFPThreeTwoErr}{0.175\%}
\newcommand{\SwiFPThreeTwoErr}{7.62\times 10^{-6}}
\newcommand{\QwenGqaFPThreeTwoErr}{3.61\%}
\newcommand{\QwenSingRatio}{199,171}
\newcommand{\QwenSingFPThreeTwoErr}{4.62\times 10^{-7}}
\newcommand{\PythiaSeventyOutlierDR}{401.2}
\newcommand{\PythiaSeventyOutlierFP}{0.86\%}
\newcommand{\PythiaSeventyMedWFP}{2.34\%}

\title{\textbf{Parameter Recovery of Parallel-Residual Transformers under Finite Precision: Attack on Pythia-14M}}

\ifanonymous
  \author{Anonymous Submission}
\else
  \author{%
    Yantian Shen\textsuperscript{1,*} \hspace{1.2em}
    Jiashuo Liu\textsuperscript{2,*} \hspace{1.2em}
    Yi Chen\textsuperscript{1} \hspace{1.2em}
    Anyu Wang\textsuperscript{1} \hspace{1.2em}
    Xiaoyun Wang\textsuperscript{1}\\[6pt]
    {\normalsize \textsuperscript{1}Tsinghua University, Beijing, China}\\[2pt]
    {\normalsize \textsuperscript{2}Cyberspace Force Information Engineering University, Zhengzhou, Henan, China}\\[4pt]
    {\small \textsuperscript{*}Equal contribution.}%
  }
\fi
\date{}

\begin{document}

\maketitle

\begin{abstract}
Existing black-box parameter-extraction attacks on multilayer Transformers require 64-to-128-bit target arithmetic, and published residual-decoupling attacks evaluate only simplified, randomly initialized models.
Lowering target inference to standard 32-bit (\texttt{FP32}) precision on a real pretrained language model introduces severe rounding noise, realistic architectural complexities, large families of continuous parameter symmetries, and irregular trained weight distributions that break prior probing methods.
We present a deterministic cryptanalytic extraction framework for complete black-box parameter recovery of parallel-residual Transformers under native \texttt{FP32} arithmetic.
Instead of relying on fragile high-order finite differences or unconstrained numerical search, our framework removes continuous parameter symmetries analytically and recovers the outer output head, all attention heads, all feed-forward neurons, layer ordering and biases, and long-range rotary alignment in a structured five-stage pipeline.

Targeting unmodified \texttt{EleutherAI/pythia-14m} under strictly audited native \texttt{FP32} continuous post-embedding queries (recovering the 50,304-token output head from logits and the 6-layer backbone from pre-Final-LN queries with zero ground-truth access), our attack recovers the complete post-embedding model---the outer vocabulary head, all \DetHeadsExt/\DetHeadsExp{} attention heads, and all \DetFfnMatched/\DetFfnExpected{} feed-forward neurons in their exact layers with zero spurious units---using \DetTokTotal{} query tokens in \DetExtMin{} minutes on a single consumer GPU.
On unseen natural text, the recovered model closely reproduces the original \texttt{Pythia-14M}, achieving \DetRTTopOne{} short-context Top-1 agreement (\DetRTTopFive{} Top-5) and \DetWTTstTopOne{} test (\DetWTTstTopFive{} Top-5) / \DetWTValTopOne{} validation (\DetWTValTopFive{} Top-5) across full 2,048-token WikiText-2 sequences.
Beyond \texttt{Pythia-14M}, we show that our native-\texttt{FP32} extraction primitives generalize to modern language-model components---including grouped-query attention, SwiGLU feed-forward blocks, and challenging layers of \texttt{Pythia-70M} and \texttt{Qwen2.5-0.5B}---and we establish fundamental finite-context limits for recovering ultra-slow rotary position embeddings.

\end{abstract}

\section{Introduction}
\label{sec:intro}

Cryptanalytic model extraction treats a trained neural network as a secret function accessible only through black-box input--output queries~\cite{tramer2016stealing,jagielski2020high,carlini2020cryptanalytic}.
Unlike task-level distillation---which trains a student model to imitate predictions on a narrow dataset---cryptanalytic extraction aims to recover the target network's actual internal weights (up to inherent function-preserving symmetries) so that the extracted model matches the original everywhere in input space.
Over the past several years, this line of research has progressed from piecewise-linear ReLU networks~\cite{carlini2020cryptanalytic,canales2024polynomial,chen2025hardlabel,carlini2025hardlabel} to smooth activations~\cite{asselineau2026nonlinear}, isolated attention and gated feed-forward layers~\cite{vaswani2017attention,wang2026attention,bhattamishra2026learning,shi2026glu}, output projection layers of production language models~\cite{carlini2024stealing}, and multilayer Transformers~\cite{lin2026multilayer,lin2026deep}.

\paragraph{Why Prior Multilayer Transformer Attacks Break in Standard 32-Bit Practice.}
At a high level, multilayer Transformer extraction exploits pre-layer normalization (Pre-LN~\cite{ba2016layernorm} or Pre-RMSNorm~\cite{zhang2019rmsnorm}): feeding large continuous post-embedding inputs temporarily suppresses cross-layer feedback and exposes a flat sum of all attention heads and feed-forward (FFN) neurons across the network, while smaller input scales reveal how components are ordered across layers~\cite{lin2026multilayer}.
Lin et al.~\cite{lin2026multilayer} first demonstrated this principle on 6-layer simplified Transformers in 128-bit precision, and Lin et al.~\cite{lin2026deep} lowered the precision requirement to 64-bit arithmetic on randomly initialized, bias-free serial Transformers up to 24 layers.

Despite these advances, existing multilayer attacks still assume high-precision (64-to-128-bit) target arithmetic and randomly initialized weights, leaving open whether complete parameter recovery of a real pretrained Transformer is feasible under standard 32-bit (\texttt{FP32}) inference.
Moving from high-precision random models to native \texttt{FP32} inference on a real language model introduces two compounding obstacles:
\begin{enumerate}
  \item \emph{Challenge I: 32-bit rounding noise and realistic Transformer architectures~\cite{xu2026finiteprecision,zheng2026singleblock}.}
  Dropping from 64-bit to standard 32-bit floating-point arithmetic drastically reduces numerical precision.
  Extreme-scale queries suffer severe rounding cancellation, high-order finite differences drown in noise, naive inversion of a final normalization layer blows up rapidly, and coarse perturbation steps create spurious artifacts that hide weak attention heads.
  At the same time, real open-source language models such as GPT-NeoX and Pythia~\cite{black2022gptneox,biderman2023pythia} use \emph{parallel} attention-and-FFN residual branches, full biases on every linear and normalization layer, partial rotary position embeddings (RoPE), non-gated GELU activations, and a final LayerNorm.
  These architectural features break both the bias-free and serial-layer assumptions of prior multilayer attacks~\cite{lin2026multilayer,lin2026deep}, introduce tens of thousands of continuous parameter symmetries that stall unconstrained solvers, and make slow rotary position frequencies very hard to separate over short sequences.

  \item \emph{Challenge II: Irregular weight geometry in real pretrained language models.}
  Prior multilayer attacks~\cite{lin2026multilayer,lin2026deep} evaluated only isotropic Gaussian weights, where heads and neurons are evenly scaled and well separated.
  Real checkpoints trained by gradient descent behave very differently: attention heads share strongly overlapping subspaces and produce sharp, saturated attention patterns; ultra-slow rotary frequencies barely turn over short contexts and blend into static attention weights; extreme FFN weight outliers mask much weaker neurons; pairs of FFN neurons align in opposing directions that cancel local signals; and very small token-embedding norms amplify even minor early-layer extraction errors through downstream normalization layers.
  As a result, missing even a single weak neuron can sharply degrade real-text accuracy.
\end{enumerate}

\paragraph{Our Setting and Main Result.}
We enforce a strict boundary between \emph{online native-\texttt{FP32} target inference} (executed strictly in standard 32-bit floating-point arithmetic, with hardware TF32 disabled and automated checks against hidden precision promotion) and \emph{offline deterministic cryptanalysis} with zero access to ground-truth weights, intermediate activations, or evaluation text.
Consistent with prior multilayer residual-decoupling threat models~\cite{lin2026multilayer,lin2026deep}, the attacker queries continuous post-embedding inputs (the discrete input embedding table lies outside this interface): we recover the 50,304-token output vocabulary head from full-logits queries and the complete 6-layer backbone from pre-Final-LN queries (while also establishing the tangent reduction from logits).
Rather than using unconstrained optimization that stalls inside continuous symmetry directions, our offline extractor removes all continuous parameter symmetries analytically and recovers the model deterministically across five stages.

Targeting the unmodified pretrained model \texttt{EleutherAI/\allowbreak pythia-14m}, our pipeline recovers the complete post-embedding model---its outer vocabulary head, all \DetHeadsExt/\DetHeadsExp{} attention heads, and all \DetFfnMatched/\DetFfnExpected{} feed-forward neurons in their exact layers with zero spurious units---using \DetTokTotal{} query tokens in \DetExtMin{} minutes on a single consumer GPU.
Evaluated strictly post-hoc on unseen natural text, the recovered model achieves \DetRTTopOne{} short-context Top-1 agreement (\DetRTTopFive{} Top-5), \DetWTCXTstTopOne{} on 128-token WikiText-2, and \DetWTTstTopOne{} test (\DetWTTstTopFive{} Top-5) / \DetWTValTopOne{} validation (\DetWTValTopFive{} Top-5) across full 2,048-token WikiText-2 sequences.
Table~\ref{tab:intro_comparison} summarizes our threat model, methodology, and headline results alongside prior multilayer Transformer attacks.

\begin{table}[t]
\centering
\caption{High-level comparison between prior multilayer Transformer extraction attacks and our native-\texttt{FP32} framework.}
\label{tab:intro_comparison}
\scriptsize
\setlength{\tabcolsep}{3.6pt}
\begin{tabularx}{\linewidth}{@{}lXXX@{}}
\toprule
\textbf{Dimension} & \textbf{128-Bit Multilayer}~\cite{lin2026multilayer} & \textbf{64-Bit Deep Serial}~\cite{lin2026deep} & \textbf{This Work (Native \texttt{FP32})} \\
\midrule
Target architecture & Bias-free serial / parallel toy & Bias-free serial Pre-RMSNorm & Parallel Pre-LN + full biases; GQA / SwiGLU extensions \\
Activation \& RoPE & SwiGLU / GELU; full / 1-freq & SwiGLU; full RoPE & Exact GELU (partial RoPE) \& SwiGLU \\
Output interface & Pre-Final-LN residual & Pre-Final-LN residual only & Logits (outer head) + Pre-Final-LN backbone \\
Online target precision & 128-bit (\texttt{binary128}) & 64-bit (\texttt{binary64}) & \textbf{Native 32-bit \texttt{FP32}} (TF32 disabled) \\
Extraction paradigm & High-order extended precision & Low-order subspace + serial order & \textbf{Symmetry-reduced algebraic \& Riemannian} \\
Real pretrained model & None (synthetic only) & None (random weights only) & \textbf{Complete \texttt{Pythia-14M}} (\DetTokMillion M tok, \DetExtMin\;min) \\
Full-context NL fidelity & --- & --- & \textbf{\DetWTTstTopOne{}--\DetWTValTopOne{} Top-1 / \DetWTValTopFive{}--\DetWTTstTopFive{} Top-5} \\
\bottomrule
\end{tabularx}
\end{table}

\subsection{Related Work}
\label{subsec:related}

Black-box model extraction originated with prediction-API learning attacks~\cite{tramer2016stealing,jagielski2020high} and was formalized as cryptanalytic key recovery by Carlini, Jagielski, and Mironov~\cite{carlini2020cryptanalytic}.
For piecewise-linear ReLU networks, differential critical-point methods achieve polynomial-time deep extraction~\cite{canales2024polynomial} and hard-label recovery~\cite{chen2025hardlabel,carlini2025hardlabel}.
For smooth Transformer components, recent work analyzes isolated nonlinear activations~\cite{asselineau2026nonlinear}, single-layer softmax attention~\cite{bhattamishra2026learning,wang2026attention}, isolated bias-free gated FFN blocks~\cite{shi2026glu}, and the final output projection of production language models~\cite{carlini2024stealing}.

In finite-precision cryptanalysis, Xu, Zhang, and Wang~\cite{xu2026finiteprecision} studied finite-difference rounding propagation, and Zheng, Chen, and Dong~\cite{zheng2026singleblock} analyzed single-block finite-precision extraction.
For deep multilayer stacks, Lin et al.~\cite{lin2026multilayer} introduced radial decoupling in 128-bit arithmetic, and Lin et al.~\cite{lin2026deep} lowered online precision to 64-bit arithmetic on randomly initialized, bias-free serial Pre-RMSNorm networks.
Building on the low-order subspace philosophy of~\cite{lin2026deep}, our work brings multilayer Transformer cryptanalysis into the \emph{native 32-bit} and \emph{real pretrained} regime (Table~\ref{tab:intro_comparison}).

\subsection{Our Contributions}
\label{subsec:contrib}

Centered on \emph{standard 32-bit inference}, \emph{symmetry-reduced deterministic extraction}, and \emph{complete real pretrained model recovery}, this paper makes four contributions:
\begin{itemize}
  \item \textbf{1. Complete Native-32-Bit Extraction of a Real Pretrained Transformer (Section~\ref{sec:experiments}).}
  Under strictly audited native-\texttt{FP32} post-embedding queries with zero ground-truth access, we recover the complete post-embedding \texttt{EleutherAI/\allowbreak pythia-14m} model---its outer 50,304-token output head, all \DetHeadsExt/\DetHeadsExp{} attention heads, and all \DetFfnMatched/\DetFfnExpected{} feed-forward neurons in their exact layers with zero spurious units---in \DetTokTotal{} tokens and \DetExtMin{} minutes on a single GPU.
  On unseen natural text, the recovered surrogate closely matches the target across short contexts (\DetRTTopOne{} Top-1) and full 2,048-token WikiText-2 sequences (\DetWTTstTopOne{} test / \DetWTValTopOne{} validation Top-1; \DetWTTstTopFive{} / \DetWTValTopFive{} Top-5).

  \item \textbf{2. Symmetry-Reduced Algebraic and Riemannian Recovery Framework (Sections~\ref{sec:theory}--\ref{sec:workflow}).}
  We characterize the exact parameter symmetries of biased parallel-residual partial-RoPE Transformers and build a five-stage deterministic pipeline that removes continuous gauge redundancies analytically before solving.
  Its core building blocks decouple the outer vocabulary head without unstable normalization inversion, separate overlapping attention heads and long-range rotary parameters without sequential deflation distortion, extract heavy-tailed and near-canceling GELU neurons with exact pruning and sign recovery, determine parallel layer ordering and biases accurately, and perform full-depth second-order refinement directly on the reduced physical attention manifold.

  \item \textbf{3. Generalization to Modern Language-Model Components (Sections~\ref{subsec:modern_arch} and~\ref{sec:exp_cross_arch}).}
  We demonstrate that our native-\texttt{FP32} extraction primitives are not limited to parallel-residual GELU models, verifying accurate module-level recovery under native 32-bit inference on grouped-query attention (GQA), SwiGLU feed-forward blocks, extreme outlier layers of \texttt{Pythia-70M}, and both GQA and near-singular normalization layers of \texttt{Qwen2.5-0.5B}.

  \item \textbf{4. Fundamental Finite-Precision Limits and Pretrained Weight Analysis (Section~\ref{sec:deep_analysis}).}
  We formalize the rounding floors and outlier tolerances of native-\texttt{FP32} probing, prove minimax lower bounds showing why ultra-slow rotary position embeddings create unavoidable finite-horizon parameter ambiguities that nevertheless cancel during normal inference (grounding a three-tier evaluation framework), and contrast real pretrained weights against matched random controls to show how learned weight geometry raises extraction difficulty along every structural axis.
\end{itemize}

\paragraph{Paper Organization.}
Section~\ref{sec:prelim} formalizes the parallel-residual architecture (Figure~\ref{fig:pythia_arch}), audited native-\texttt{FP32} threat model, parameter symmetries, evaluation taxonomy, and finite-precision failure modes.
Section~\ref{sec:theory} develops the deterministic algebraic operators for outer-head, attention, FFN, and layer-ordering recovery, and Section~\ref{sec:practical} presents full-depth quotient-manifold refinement (Figure~\ref{fig:manifold_geometry}) together with extensions to GQA, SwiGLU, and Pre-RMSNorm.
Section~\ref{sec:workflow} assembles the end-to-end five-stage pipeline (Figure~\ref{fig:pipeline}, Algorithm~\ref{alg:e2e_workflow}), Section~\ref{sec:experiments} reports complete \texttt{Pythia-14M} recovery, progressive ablations, natural-text fidelity, and cross-architecture results, Section~\ref{sec:deep_analysis} establishes our finite-precision and rotary minimax theory alongside the pretrained-versus-random analysis, Section~\ref{sec:conclusion} concludes, and Appendices~\ref{app:proofs}--\ref{app:tables} provide complete proofs and detailed per-layer tables.

\section{Preliminaries}
\label{sec:prelim}

We formalize the parallel-residual Transformer family, our audited native-\texttt{FP32} threat model and deterministic contract, the exact parameter symmetries and Three-Tier canonical evaluation taxonomy, and the quantitative finite-precision failure laws that shape our operators.

\subsection{Target Architecture}
\label{subsec:arch}

Our primary target family is the parallel-residual GPT-NeoX / Pythia / GPT-J architecture~\cite{wang2021gptj,black2022gptneox,biderman2023pythia} with $L$ layers, hidden dimension $d$, centered Helmert dimension $p = d - 1$, $H_\ell$ attention heads per layer ($H = \sum_{\ell=0}^{L-1} H_\ell$), head dimension $r = d / H_\ell$, partial rotary dimension $r_{\rot} = 2B$ across $B$ base frequencies $\Theta = (\theta_0, \dots, \theta_{B-1})$, and $m_\ell$ exact-GELU feed-forward neurons per layer ($m = \sum_{\ell=0}^{L-1} m_\ell$).
Let $U \in \R^{d \times p}$ denote a fixed orthonormal Helmert basis of the mean-zero subspace $\1_d^\perp \subset \R^d$ ($U^\T U = I_p$, $U^\T \1_d = 0$, $P := U U^\T = I_d - \frac{1}{d}\1\1^\T$), and let $J_z := I_p - \frac{1}{d} z z^\T$ denote the spherical tangent projector on $\mathbb{S}_p(\sqrt{d}) := \{z \in \R^p : \|z\|_2 = \sqrt{d}\}$.
For unmodified \texttt{EleutherAI/\allowbreak pythia-14m}, $(L, d, p, H, r, r_{\rot}, B, m, V) = (6, 128, 127, 24, 32, 8, 4, 3072, 50304)$ with $\Theta = (1, 10^{-1}, 10^{-2}, 10^{-3})$.

\begin{figure}[t]
\centering
\includegraphics[width=\linewidth]{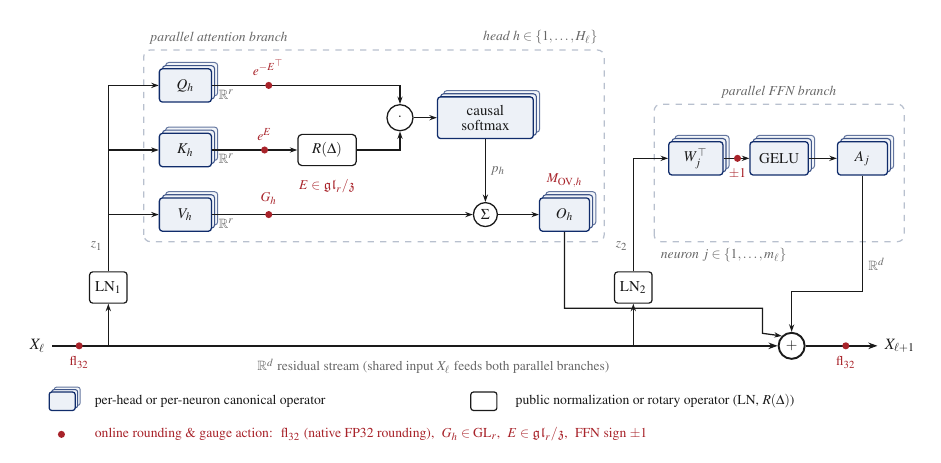}
\caption{Parallel-residual GPT-NeoX / Pythia layer circuit and native-\texttt{FP32} rounding/gauge loci. Shared residual state $X_\ell$ feeds parallel attention ($\LN_1$, partial-RoPE $R(\Delta)$, causal softmax, $M_{\OV,h} = O_h V_h$) and exact-GELU FFN ($\LN_2$, $W_j^\top$, $A_j$) branches. Crimson markers locate online \texttt{FP32} rounding $\fl_{32}$ and the continuous gauge actions ($G_h \in \mathrm{GL}_r$, $E \in \mathfrak{gl}_r/\mathfrak{z}$, FFN sign $\pm 1$) eliminated by our operators.}
\label{fig:pythia_arch}
\end{figure}

Given an input sequence $X_0 \in \R^{n \times d}$ of $n$ continuous post-embedding vectors, each layer $\ell \in \{0, \dots, L-1\}$ updates the residual stream through two parallel pre-normalized branches sharing the identical pre-layer state $X_\ell$:
\begin{equation}
\label{eq:parallel_block}
  X_{\ell+1} = X_\ell + \mathrm{Attn}_\ell(\LN_{\ell,1}(X_\ell)) + \mathrm{FFN}_\ell(\LN_{\ell,2}(X_\ell)) + c_\ell,
\end{equation}
where $c_\ell \in \R^d$ collects the additive output biases of the attention and FFN projections at layer $\ell$.
Layer normalization acts row-wise on $x \in \R^d$ via
\begin{equation}
\label{eq:layernorm}
  \LN_{\gamma,\beta}(x) = \gamma \odot \frac{Px}{\sqrt{\|Px\|_2^2 / d + \varepsilon}} + \beta,
  \qquad P = I_d - \frac{1}{d}\1\1^\T,
\end{equation}
with $\varepsilon = 10^{-5}$.
Inside head $h$ of layer $\ell$, queries, keys, and values are affine maps of $z_1 = \LN_{\ell,1}(x)$:
$q_{h,t} = W_{Q,h} z_{1,t} + b_{Q,h}$, $k_{h,s} = W_{K,h} z_{1,s} + b_{K,h}$, and $v_{h,s} = W_{V,h} z_{1,s}$.
Partial rotary position embedding (RoPE~\cite{su2024roformer}, using GPT-NeoX half-split pairing between coordinates $\nu$ and $\nu + B$ for $\nu \in \{0,\dots,B-1\}$) rotates only the leading $r_{\rot} = 2B$ coordinates by the block-diagonal relative rotation matrix $R(\Delta)$ acting as $R_{\theta_\nu}(\Delta)$ on each pair $(\nu, \nu+B)$ at lag $\Delta = t - s \ge 0$, while leaving the trailing $r - r_{\rot}$ pass-through coordinates unrotated ($I_{r-r_{\rot}}$).
Causal attention then produces
\begin{equation}
\label{eq:attention}
  \mathrm{Attn}_\ell(Z_1)_t = \sum_{h \in \mathcal{H}_\ell} \sum_{s=0}^{t} p_{h,t,s}\, M_{\OV,h} z_{1,s},
  \qquad p_{h,t,s} = \softmax_{s \le t}\!\left(\frac{q_{h,t}^\T R(t-s) k_{h,s}}{\sqrt{r}}\right),
\end{equation}
where $M_{\OV,h} = W_{O,h} W_{V,h} \in \R^{d \times d}$ is the rank-$r$ value-output matrix.
In parallel, the non-gated exact-GELU~\cite{hendrycks2016gelu} feed-forward branch computes
\begin{equation}
\label{eq:ffn_gelu}
  \mathrm{FFN}_\ell(Z_2)_t = \sum_{j \in \mathcal{F}_\ell} a_j\,\GELU(w_j^\T z_{2,t} + b_j),
  \qquad \GELU(u) = \frac{u}{2}\!\left(1 + \erf\!\left(\frac{u}{\sqrt{2}}\right)\right),
\end{equation}
which obeys the exact odd-linearization identity
\begin{equation}
\label{eq:gelu_parity}
  \GELU(u) - \GELU(-u) \equiv u,
  \qquad \frac{\GELU(u) + \GELU(-u)}{2} = \frac{u}{2}\erf\!\left(\frac{u}{\sqrt{2}}\right) =: \phi_{\mathrm{even}}(u).
\end{equation}
Finally, the output head applies $\FinalLN$ followed by the unembedding projection $Y_{\mathrm{logits}}(X_0) = \FinalLN(X_L) W_{\mathrm{lm}}^\T + b_{\mathrm{lm}}$.
Figure~\ref{fig:pythia_arch} depicts one parallel-residual block, showing both branches reading $X_\ell$ alongside the exact internal wires where native-\texttt{FP32} rounding $\fl_{32}$ and continuous gauge transformations act.
In Sections~\ref{sec:practical} and~\ref{sec:experiments}, we also verify our native-\texttt{FP32} operators on modern serial Pre-RMSNorm~\cite{zhang2019rmsnorm} models with 7:1 grouped-query attention (GQA) and SwiGLU, where $\SiLU(u) - u/2 = \frac{1}{2}u\tanh(u/2)$ is strictly even.

Figure~\ref{fig:pythia_arch} illustrates two structural properties central to our method.
First, because both branches consume the identical pre-layer state $X_\ell$ via separate normalizations $\LN_1$ and $\LN_2$, FFN-to-FFN interactions vanish identically at leading order in two-token causal differences.
Second, all continuous parameter redundancies enter on internal wires ($G_h$ between $V_h$ and $O_h$, $e^{E}$ and $e^{-E^\top}$ across $Q_h$ and $K_h$, and sign flips $\pm 1$ before $\GELU$), whereas online rounding $\fl_{32}$ acts directly on the residual stream at every block boundary.

\subsection{Threat Model, Interface Scope, and Audit Contract}
\label{subsec:threat}

We assume black-box query access to an online oracle $\mathcal{O}_{32}$ executing the unmodified target model strictly in native IEEE-754 \texttt{FP32} arithmetic (mantissa $t_{\mathrm{m}} = 23$, machine epsilon $\epsmach = 2^{-23} \approx 1.19\times 10^{-7}$, unit roundoff $u_{32} = 2^{-24} \approx 5.96\times 10^{-8}$).
The adversary knows public architectural hyperparameters $(L, d, H_\ell, r, r_{\rot}, m_\ell, \varepsilon, \Theta)$ and submits continuous post-embedding sequences $X_0 \in \R^{n \times d}$.
In our full-model \texttt{Pythia-14M} protocol, Stage~0 queries the full-vocabulary logits endpoint $X_0 \mapsto Y_{\mathrm{logits}}(X_0)$ to recover the outer head $(W_{\mathrm{lm}}, b_{\mathrm{lm}})$ and centered tangent projector, while Stages~1--4 query the pre-Final-LN backbone endpoint $X_0 \mapsto X_L$ directly (matching the residual-stream threat model of~\cite{lin2026multilayer,lin2026deep}; as Proposition~\ref{prop:fln_tangent} shows, Stage~0 also reduces pure-logits queries to the centered $(d-1)$-dimensional backbone subspace).
No access to target weights, intermediate activations, discrete token embeddings, or evaluation text corpora is permitted during extraction.
Consistent with~\cite{lin2026multilayer,lin2026deep}, the discrete input vocabulary table (\texttt{embed\_in}) lies outside the continuous post-embedding interface; post-hoc natural-text evaluation forms $X_0$ using the target's public input embedding map.

To prevent silent precision promotion or evaluation leakage, every online run enforces four runtime invariants:
(i) \emph{Native-\texttt{FP32} Arithmetic Lock}: hardware TF32 is disabled and all online weights, inputs, and activations execute strictly in IEEE-754 \texttt{FP32};
(ii) \emph{Precision-Enforcement Canaries}: both backbone and logits endpoints are tested with sub-half-ULP (unit-in-the-last-place) perturbations (strictly zero output change) and super-ULP perturbations (strictly positive response) to rule out hidden \texttt{FP64} promotion;
(iii) \emph{Query-Integrity Ledger}: every oracle batch is committed to a SHA-256 hash chain verifying exact stage-by-stage token accounting and excluding evaluation-corpus identifiers; and
(iv) \emph{Analytical Deterministic Solver}: offline extraction operates in double precision via closed-form spectral decompositions (symmetric eigendecomposition, thin SVD/QR), matrix-free Krylov solvers (PCG/LSQR), and exact analytical Jacobian--vector / vector--Jacobian products (JVP/VJP) without black-box automatic differentiation, explicit matrix inversions, or stochastic first-order optimization.
This analytical formulation is motivated numerically rather than merely stylistically: it enforces exact gauge-quotient projections, exposes analytical adjoint errors to machine precision ($10^{-18}$), and guarantees deterministic reproducibility given fixed pseudorandom probe seeds.
All natural-language evaluations are conducted strictly post-hoc on a standalone saved surrogate checkpoint.

\subsection{Parameter Symmetries, Canonical Accounting, and Three-Tier Taxonomy}
\label{subsec:gauge}

Because LayerNorm centers and normalizes its input, parameter identifiability holds up to exact real-valued function-preserving symmetries.
After absorbing each branch's Pre-LN parameters $(\gamma, \beta)$ into the downstream projections via $U$, let $Q_{a,h} := [W_{Q,h}^{\eff}, b_{Q,h}^{\eff}] \in \R^{r \times (p+1)}$ denote the augmented effective query matrix (top $p$ columns for centered inputs and last column for the query bias), $W_{K,h}^{\eff} \in \R^{r \times p}$ the effective key matrix, and $b_{K,h,\rot}^{\eff} \in \R^{r_{\rot}}$ the rotated key-bias entries.
We state the exact real-valued gauge group cleanly and distinguish it from finite-precision rounding behavior, where arbitrarily ill-conditioned transforms do not preserve bit-exact \texttt{FP32} outputs.

\begin{proposition}[Real-Valued Gauge Group, Interface Degrees of Freedom, and Exact Zero-Mode Count]
\label{prop:gauge}
Consider an $L$-layer parallel-residual partial-RoPE Transformer~\eqref{eq:parallel_block}--\eqref{eq:ffn_gelu} in exact real arithmetic under the generic non-degeneracy assumption that all FFN neuron directions $(w_j, b_j)$ are pairwise distinct, all head factors $(Q_{a,h}, W_{K,h}^{\eff}, W_{O,h}, W_{V,h}^{\eff})$ have full rank $r$, per-head attention maps within each layer are pairwise distinct, and no residual branch vanishes identically.
The exact function-preserving symmetry group consists of five families:
\begin{enumerate}
  \item \emph{Pre-LN absorption:} Diagonal scales $\gamma_{\ell,1}, \gamma_{\ell,2}$ and shifts $\beta_{\ell,1}, \beta_{\ell,2}$ absorb into downstream linear maps, restricting all linear inputs to the centered $(d-1)$-dimensional Helmert subspace $P\R^d$ ($\tilde{W} = W \diag(\gamma) P$, $\tilde{b} = b + W\beta$).
  \item \emph{Value-output $\mathrm{GL}_r$ gauge ($H r^2$ modes):} Replacing $(W_{O,h}, W_{V,h}) \mapsto (W_{O,h} G_h^{-1}, G_h W_{V,h})$ for any $G_h \in \mathrm{GL}_r(\R)$ preserves $M_{\OV,h} = W_{O,h} W_{V,h}$ identically in real arithmetic (in \texttt{FP32}, equivalence holds up to $O(\kappa(G_h) u_{32})$, motivating the gauge balancing of Section~\ref{subsec:lie_quotient}).
  \item \emph{Query--key centralizer and static key-bias gauges ($H[(r-r_{\rot})^2 + r_{\rot} + (r-r_{\rot})]$ modes):} Any $E_h$ commuting with all rotary lag matrices $R(\delta)$---specifically $\mathrm{GL}_{r-r_{\rot}}(\R)$ on pass-through coordinates plus $(\mathrm{SO}(2)\times\R_+)^B$ on each rotary pair---preserves all attention logits, and all $H(r-r_{\rot})$ pass-through key-bias entries $b_{K,h,\mathrm{pass}}$ cancel identically inside causal softmax.
  \item \emph{Within-layer discrete permutations:} Reordering heads within $\mathcal{H}_\ell$ or neurons within $\mathcal{F}_\ell$ preserves layer outputs.
  \item \emph{Mean-bias gauge across interfaces:} Shifting layer biases by $c_\ell \mapsto c_\ell + \alpha_\ell \1_d$ with $\sum_{\ell=0}^{L-1} \alpha_\ell = 0$ leaves all intermediate $\LN$ outputs and $X_L$ identically invariant.
  Consequently, the pre-Final-LN backbone interface identifies exactly $L(d-1) + 1$ bias coordinates ($L(d-1)$ centered coordinates $c_{\ell,p} = U^\T c_\ell$ plus the global mean sum $\bar{c}_{\tot}$), whereas the post-Final-LN logits interface annihilates $\bar{c}_{\tot}$ through $\FinalLN$ and identifies exactly $L(d-1)$ bias coordinates.
\end{enumerate}
On \texttt{Pythia-14M} ($L=6, d=128, H=24, r=32, r_{\rot}=8$), raw backbone weights contain $1{,}189{,}632$ scalars reducing to $1{,}179{,}067$ canonical backbone parameters after absorbing Pre-LN $(\gamma, \beta)$ and centering constraints alone (excluding the $38{,}592$ bilinear factorization gauge zero-modes); unconstrained attention harbors $24{,}576 + 13{,}824 + 192 = 38{,}592$ continuous bilinear gauge zero-modes plus $576$ unidentifiable pass-through key-bias entries; and the $5$-dimensional mean-bias gauge leaves $763$ identifiable backbone bias coordinates ($762$ under pure logits), imposing an irreducible full-$d$ bias floor of $\approx 8.09\times 10^{-3}$ while $c_{\ell,p}$ remains uniquely identifiable.
\end{proposition}

\paragraph{Gauge-Invariant Attention Harmonics and Three-Tier Canonical $L_\infty$ Taxonomy.}
Let $q_{a,h,i} \in \R^{p+1}$ and $k_{h,i} \in \R^p$ denote the $i$-th rows of $Q_{a,h}$ and $W_{K,h}^{\eff}$ written as column vectors.
Eliminating all continuous query--key centralizer symmetries of Proposition~\ref{prop:gauge}(3) decomposes the lag-$\Delta$ bilinear attention score matrix $M_{\Delta,h} := r^{-1/2} Q_{a,h}^\T R(\Delta) W_{K,h}^{\eff} \in \R^{(p+1) \times p}$ and rotated key-bias shift $b_{k,\Delta,h} \in \R^{p+1}$ into elementary static and per-frequency harmonic invariants:
\begin{align}
\label{eq:rope_harmonics}
  M_{\Delta,h} &= N_{\stat,h} + \sum_{\nu=0}^{B-1}\!\big(\cos(\Delta\theta_\nu)\,C_{\nu,h} + \sin(\Delta\theta_\nu)\,S_{\nu,h}\big), \\
\label{eq:rope_bk_harmonics}
  b_{k,\Delta,h} &= \sum_{\nu=0}^{B-1}\!\big((\cos(\Delta\theta_\nu) - 1)\,\beta_{C,\nu,h} + \sin(\Delta\theta_\nu)\,\beta_{S,\nu,h}\big),
\end{align}
where $N_{\stat,h} = r^{-1/2}\sum_{i=r_{\rot}}^{r-1} q_{a,h,i} k_{h,i}^\T$ captures the static pass-through rows, and for each rotary frequency pair $(\nu, \nu+B)$ ($\nu \in \{0,\dots,B-1\}$),
$C_{\nu,h} = r^{-1/2}(q_{a,h,\nu}k_{h,\nu}^\T + q_{a,h,\nu+B}k_{h,\nu+B}^\T)$,
$S_{\nu,h} = r^{-1/2}(q_{a,h,\nu}k_{h,\nu+B}^\T - q_{a,h,\nu+B}k_{h,\nu}^\T)$,
$\beta_{C,\nu,h} = r^{-1/2}(q_{a,h,\nu}b_{K,h,\nu}^{\eff} + q_{a,h,\nu+B}b_{K,h,\nu+B}^{\eff})$, and
$\beta_{S,\nu,h} = r^{-1/2}(q_{a,h,\nu}b_{K,h,\nu+B}^{\eff} - q_{a,h,\nu+B}b_{K,h,\nu}^{\eff})$.
When head index $h$ is clear from context, we suppress it and write $N_{\stat}, C_\nu, S_\nu, \beta_{C,\nu}, \beta_{S,\nu}$ (with $C_{\min}, S_{\min}, \beta_{C,\min}, \beta_{S,\min}$ denoting the slowest plane $\nu = B-1$).

Because finite-horizon probing over lags $\Delta \le N-1$ gives $O(1)$ conditioning on core blocks but $\Omega((\theta_{\min} N)^{-2})$ minimax conditioning on elementary ultra-slow RoPE splits when $\Phi_{\min}(N) := \theta_{\min}(N-1) \lesssim 1$ (proved formally in Theorem~\ref{thm:ultraslow_rope}, Section~\ref{subsec:deep_rope}), canonical parameter blocks naturally stratify into three tiers:
\begin{itemize}
  \item \emph{Tier~I (Non-Degenerate Core Blocks, $\kappa = O(1)$):} $M_{\OV,h}$, FFN weights and biases $(W_{\eff}, b_{\eff}, A_{\eff})$, identifiable layer biases $c_{\ell,p}$, and fast rotary planes ($C_{0,1}, S_{0,1}, \beta_{C/S,0,1}$);
  \item \emph{Tier~II (Horizon-Bounded Operational Lag Quotient):} operational lag matrices $M_\Delta$ and key-bias invariants $b_{k,\Delta}$ ($\Delta \le N-1$) in~\eqref{eq:rope_harmonics}--\eqref{eq:rope_bk_harmonics}, which automatically quotient out the finite-horizon near-gauge direction $(N_{\stat} + \Delta_{\mathrm{g}}, C_{\min} - \Delta_{\mathrm{g}})$;
  \item \emph{Tier~III (Ultra-Slow Elementary RoPE Splits):} $N_{\stat}, C_{2,3}, S_{2,3}$, and $\beta_{C/S,2,3}$, whose elementary perturbations cancel by $\Theta(\Phi_{\min}^{-2})$ over operational lags.
\end{itemize}
Table~\ref{tab:notation} summarizes our core notation.

\begin{table}[t]
\centering
\caption{Core notation used throughout the deterministic native-\texttt{FP32} extraction framework.}
\label{tab:notation}
\footnotesize
\setlength{\tabcolsep}{4.8pt}
\begin{tabularx}{\linewidth}{@{}lX@{}}
\toprule
\textbf{Symbol} & \textbf{Definition} \\
\midrule
$L, d, p, H, r, r_{\rot}, m$ & Depth ($6$), hidden dim ($128$), Helmert dim $p{=}d{-}1$ ($127$), total heads ($24$), head dim ($32$), rotary dim ($8$), total FFN units ($3{,}072$) \\
$U, P, J_z, \mathbb{S}_p(\sqrt{d})$ & Orthonormal Helmert basis $U \in \R^{d\times p}$, centering projector $P{=}UU^\T$, spherical tangent projector $J_z{=}I_p{-}\frac{1}{d}zz^\T$ \\
$u_{32}, \epsmach, \fl_{32}(\cdot)$ & Native \texttt{FP32} unit roundoff $2^{-24}$, machine epsilon $2^{-23}$, and online \texttt{FP32} rounding \\
$G_0(X), G_1(X), \mathcal{D}G_1$ & Leading $O(1)$ flat sum, $O(\eta^{-1})$ cross-layer term, and two-token causal difference of $\eta(X_L(\eta X) - \eta X)$ \\
$Q_{a,h}, M_{\OV,h}, M_{\Delta,h}$ & Augmented query $[W_{Q,h}^{\eff}, b_{Q,h}^{\eff}]$, value-output $W_{O,h}W_{V,h}$, and lag-$\Delta$ score $r^{-1/2} Q_{a,h}^\T R(\Delta) W_{K,h}^{\eff}$ \\
$N_{\stat}, C_\nu, S_\nu, \beta_{C/S,\nu}$ & Elementary static and per-frequency harmonic invariants of $M_\Delta$ and $b_{k,\Delta}$ in~\eqref{eq:rope_harmonics}--\eqref{eq:rope_bk_harmonics} \\
$H_{\mathrm{GP}}, \Pi_{\quot}, \mathfrak{z}$ & Orthogonal Golub--Pereyra Hessian, Schur-quotient projector onto $\mathfrak{gl}_r/\mathfrak{z}$, and rotary centralizer \\
$s_j^{\mathrm{LOO}}, \mathrm{VIF}_j^{\mathrm{reg}}$ & Exact spectral rank-1 Schur leave-one-out score and regularized variance inflation factor of neuron $j$ \\
$c_{\ell,p}, P_{\ell+1}$ & Centered $(d-1)$-dim identifiable layer bias $U^\T c_\ell$ and propagated Jacobian sensitivity $\partial X_L / \partial X_{\ell+1}$ \\
\bottomrule
\end{tabularx}
\end{table}

\subsection{Native-FP32 Failure Modes}
\label{subsec:failures}

Evaluating a Pre-LN Transformer at radial scale $\eta \gg 1$ yields the asymptotic expansion
\begin{equation}
\label{eq:asymp_exp}
  \tilde{G}(\eta; X) := \fl_{32}\!\big(X_L(\eta X) - \eta X\big) = G_0(X) + \eta^{-1} G_1(X) + \eta^{-2} G_2(X) + O(\eta^{-3}) + O(\eta u_{32}),
\end{equation}
where $G_0(X) = \sum_{h=1}^{H} \mathrm{Attn}_h^{(0)}(X) + \sum_{j=1}^{m} a_j \GELU(w_j^\T \hat{x} + b_j) + c_{\tot}$ is the flat sum of all heads and neurons on the normalized sphere $\hat{x} = \sqrt{d}\,Px / \|Px\|_2$.
Diagnosing~\eqref{eq:asymp_exp} under native \texttt{FP32} arithmetic exposes five quantitative failure laws that dictate our operator design:
\begin{enumerate}
  \item \emph{Truncation vs.\ Radial Cancellation Law:} For $K$-point extrapolation of $G_0(Z)$ at scales $\eta_i = \eta_0 \rho^i$ with Lagrange weights $w_i$, total error obeys
  \begin{equation}
  \label{eq:trunc_cancel}
    \|\widehat{G}_0 - G_0\| \lesssim C_{\mathrm{trunc}}\left(\frac{L}{\eta_0}\right)^K + \epsmach \sqrt{d} \sum_{i=0}^{K-1} |w_i| \eta_i.
  \end{equation}
  In particular, two-point Richardson extrapolation $\mathrm{Rich}(\eta, 2\eta) = 2\tilde{G}(2\eta) - \tilde{G}(\eta)$ balances $O(\eta^{-2})$ truncation against $O(3\eta u_{32})$ cancellation at optimal aperture $\eta^\star \propto u_{32}^{-1/3}$ ($\mathrm{Rich}(64, 128)$ achieves $G_0$ error $4.94\times 10^{-5}$ in \texttt{FP32}), whereas prior $\eta_0 = 8{,}192$ stencils collapse in \texttt{FP32}.

  \item \emph{Naive Final-LN Inversion Cubic Barrier:} Directly inverting $\FinalLN$ at radial scale $\eta$ amplifies quantization error cubically as
  \begin{equation}
  \label{eq:fln_cubic}
    \|\widehat{X}_L - X_L\| = \Omega(\eta^3 u_{32}),
  \end{equation}
  necessitating carrier-free tangent decoupling (Stage~0) rather than direct output-layer inversion.

  \item \emph{Spherical Curvature Ghosts:} Differentiating along spherical arcs with step $t_s$ injects an $O(t_s^2)$ rank-1 ghost term $-\frac{t_s^2}{2}\sum_h (M_{\OV,h} y)(\nabla_x p_h(y)^\T E_{\mathrm{in}})$ that masks weak heads at $t_s = 0.25$ (collapsing the 24th-head spectral gap to $1.05\times$).

  \item \emph{Short-Lag Rotary Harmonic Conditioning Cliff:} For Pythia's partial-RoPE spectrum $\Theta = (1, 10^{-1}, 10^{-2}, 10^{-3})$, separating all four rotary planes over lags $\Delta \le 128$ yields an 8-column harmonic Vandermonde condition number $\kappa(\Phi) = 1.81\times 10^6$ ($\sigma_{\min} = 2.25\times 10^{-6}$), magnifying \texttt{FP32} noise into severe long-context drift.

  \item \emph{Structural Completeness Cliff at Natural-Text Scale:} Real \texttt{Pythia-14M} embeddings have RMS norm $\|X_0\|_{\rms} \approx 0.027$, inducing an initial Pre-LN gain of $\approx 37\times$.
  Omitting even the single weakest FFN neuron in the network (Layer~2, unit~105, $\|w\|_2 = 0.2993$) caps full-context 2,048-token Top-1 agreement at $79.44\%$ ($+21.0\%$ perplexity drift) even when every other weight is exact, making exact zero-ghost structural completeness mathematically indispensable.
\end{enumerate}

\section{Deterministic Algebraic Module Extraction}
\label{sec:theory}

Guided by the native-\texttt{FP32} failure laws of Section~\ref{subsec:failures}, we construct deterministic algebraic operators for every extraction stage: outer head decoupling (Stage~0), overlapping dual-half attention gluing and exact orthogonal variable projection (Stages~1A--1B), large-step nullspace polarization with sparse-tail Tensor Power Iteration (TPI), exact Schur pruning, and two-layer GELU sign algebra (Stage~2), and parallel causal-difference ordering with mean-compensated verification and low-aperture bias closure (Stage~3).
Complete proofs appear in Appendix~\ref{app:proofs}.

\subsection{Stage 0: Single-Scale Dyadic Haar Outer Decoupling}
\label{subsec:theory_fln}

Because naive inversion of $\FinalLN$ suffers the cubic barrier~\eqref{eq:fln_cubic}, we decouple the outer vocabulary head at a single dyadic large scale $\eta_{\mathrm{lm}} = 2^{12}$ using $K$-fold orthogonal Haar frames, eliminating carrier subtraction altogether.

\begin{proposition}[Single-Scale Dyadic Outer Decoupling]
\label{prop:fln_tangent}
Let $U = [u_1, \dots, u_p] \in \R^{d \times p}$ be a Haar orthonormal basis of the centered subspace $P\R^d$.
Querying antipodal pairs $\pm \eta_{\mathrm{lm}} u_k$ ($k = 1, \dots, p$) on the logits endpoint yields
\begin{align}
\label{eq:stage0_logits}
  \widehat{b}_{\mathrm{lm}} &= \frac{1}{2p}\sum_{k=1}^{p}\big(Y_{\mathrm{logits}}(\eta_{\mathrm{lm}} u_k) + Y_{\mathrm{logits}}(-\eta_{\mathrm{lm}} u_k)\big), \nonumber\\
  \widehat{A}_{\unemb} &= \frac{1}{2\sqrt{d}}\sum_{k=1}^{p}\big(Y_{\mathrm{logits}}(\eta_{\mathrm{lm}} u_k) - Y_{\mathrm{logits}}(-\eta_{\mathrm{lm}} u_k)\big) u_k^\T,
\end{align}
which recovers $b_{\mathrm{lm}} + W_{\mathrm{lm}}\beta_f$ and $W_{\mathrm{lm}}\diag(\gamma_f) P$ to $O(\eta_{\mathrm{lm}}^{-1} + u_{32})$ without carrier subtraction.
On the tangent space orthogonal to a large carrier $x$, the spherical derivative $T_x^\perp$ annihilates radial scaling identically and projects logit perturbations directly onto $(G_0^\perp, G_1^\perp)$ (App.~\ref{app:fln_tangent}).
\end{proposition}

On unmodified \texttt{Pythia-14M} in native \texttt{FP32}, Proposition~\ref{prop:fln_tangent} uses only \DetTokStageZero{} tokens to recover the $50{,}304 \times 128$ output head to $\DetWlmRel$ relative weight error ($\DetBlmRel$ bias error).

\subsection{Stage 1: Dual-Half Gluing, Orthogonal GP-VP-GN, and Long-Lag RoPE}
\label{subsec:theory_attn}

Extracting attention parameters in native \texttt{FP32} faces two structural obstacles: (i) spherical step $t_s = 0.25$ generates $O(t_s^2)$ rank-1 curvature ghosts that collapse the spectral gap between the 24th head and noise to $1.05\times$, while sequential orthogonal deflation $P_\perp$ distorts collinear heads; and (ii) unconstrained $(Q, K, M_{\OV})$ optimization stalls inside $24{,}576$ value-output gauge zero-modes and short-lag harmonic ill-conditioning ($\kappa = 1.81\times 10^6$).

\paragraph{Stage 1A: Optimal Dyadic Step and Overlapping Dual-Half Subspace Gluing.}
Balancing the $O(t_s^2)$ curvature ghost against the $O(\varepsilon_{\mathrm{rich}} / t_s)$ Richardson noise floor gives the optimal dyadic step $t_s^\star = (\varepsilon_{\mathrm{rich}} / (2 C_{\mathrm{grad}}))^{1/3} = 2^{-5} = 0.03125$, suppressing curvature ghosts by $64\times$ and lifting the head--noise spectral cliff from $1.05\times$ to $\DetCliffA\times$ (Half~A) and $\DetCliffB\times$ (Half~B) without query dithering.
In pretrained checkpoints, sequential orthogonal deflation $P_\perp$ distorts collinear heads whose input subspaces overlap strongly.
To avoid sequential deflation, we partition the $p = 127$ Helmert basis via a single Haar orthogonal matrix $Q_{\mathrm{sp}} = [E_1\,(60),\, E_{\mathrm{ov}}\,(8),\, E_2\,(59)]$ into two overlapping halves $E_A = [E_1, E_{\mathrm{ov}}]$ (anchored in $E_2 \perp E_A$) and $E_B = [E_{\mathrm{ov}}, E_2]$ (anchored in $E_1 \perp E_B$).
Because both halves share the 8-dimensional bridge $E_{\mathrm{ov}}$, extracting all $H = 24$ head subspaces independently on $E_A$ and $E_B$ via $\mathrm{Rich}(64, 128)$ allows exact cross-half alignment.
We match heads via Hungarian assignment on the combined left-singular-subspace and overlap affinity
\begin{equation}
\label{eq:dual_half_aff}
  S_{h h'} = \frac{1}{2}\!\left(\frac{\|U_{A,h}^\T U_{B,h'}\|_\Frob^2}{r} + \frac{|\langle \widehat{M}_{h,A}|_{\mathrm{ov}}, \widehat{M}_{h',B}|_{\mathrm{ov}}\rangle_\Frob|}{\|\widehat{M}_{h,A}|_{\mathrm{ov}}\|_\Frob \|\widehat{M}_{h',B}|_{\mathrm{ov}}\|_\Frob}\right),
\end{equation}
compute the exact signed relative scale $\rho_h = \langle \widehat{M}_{h,A}|_{\mathrm{ov}}, \widehat{M}_{\pi(h),B}|_{\mathrm{ov}}\rangle_\Frob / \|\widehat{M}_{\pi(h),B}|_{\mathrm{ov}}\|_\Frob^2$, glue the halves across $Q_{\mathrm{sp}}$, and project each glued matrix to rank $r$ via thin SVD.
Scalar-only warm locking then fixes all $24$ signed norms in \DetTokStageOneA{} total tokens with minimum gluing affinity $\DetGlueAffMin$ (median $\DetGlueAffMed$).

\paragraph{Stage 1B: Exact Orthogonal Golub--Pereyra Variable Projection.}
To eliminate all $H r^2 = 24{,}576$ value-output gauge zero-modes analytically during query--key recovery, we cast multi-head fitting as a separable nonlinear least-squares problem~\cite{golub1973varpro,kaufman1975varpro} over $\theta = (W_Q, b_Q, W_K, b_K)$.
For design matrix $F(\theta) \in \R^{N_{\eff} \times Hp}$, form the symmetric Gram matrix $G(\theta) = F(\theta)^\T F(\theta) = V\Lambda V^\T$ via symmetric eigendecomposition (zero explicit inversion), spectral inverse $G^+ = V \Lambda^{-1} V^\T$, optimal linear value-output weights $M^\star(\theta) = G^+ F(\theta)^\T Y$, orthogonal projector $P_F = F G^+ F^\T$, and residual $R(\theta) = P_F^\perp(\theta) Y$.

Before stating the theorem, note the geometric intuition: differentiating the projected residual $R = P_F^\perp Y$ yields one term strictly orthogonal to $\mathrm{range}(F)$ (measuring how perturbations in $F$ shift $FM^\star$) and a second term lying strictly inside $\mathrm{range}(F)$ (measuring how $M^\star$ readjusts to stay orthogonal to $R$).
Because these two subspaces are perpendicular, the second term vanishes in the gradient and decouples completely in the Gauss--Newton Hessian.

\begin{theorem}[Exact Orthogonal Golub--Pereyra Hessian Splitting]
\label{thm:gp_vp}
Suppose $F(\theta) \in \R^{N_{\eff} \times Hp}$ has constant full column rank $Hp$ on an open neighborhood of $\theta$ (equivalently, the spectral cutoff satisfies $\tau < \sigma_{\min}^2(F)/\sigma_{\max}^2(F)$ so no positive singular value is truncated).
For the reduced variable-projection objective $\mathcal{L}_{\mathrm{VP}}(\theta) = \frac{1}{2}\|R(\theta)\|_\Frob^2$:
\begin{enumerate}
  \item The exact Fr\'echet derivative splits orthogonally as $DR[\delta\theta] = -J_1[\delta\theta] - J_2[\delta\theta]$, where $J_1[\delta\theta] = P_F^\perp(DF[\delta\theta]\,M^\star) \in \mathrm{range}(F)^\perp$ and $J_2[\delta\theta] = F G^+(DF[\delta\theta]^\T R) \in \mathrm{range}(F)$, satisfying $\langle J_1[\delta\theta_1], J_2[\delta\theta_2]\rangle_\Frob \equiv 0$ for all $\delta\theta_1, \delta\theta_2$.
  \item The exact gradient is $\nabla_\theta \mathcal{L}_{\mathrm{VP}} = -J_1^\T R$, and the exact full Golub--Pereyra Gauss--Newton Hessian has zero cross-terms and is strictly positive semidefinite:
  \begin{equation}
  \label{eq:h_gp}
    H_{\mathrm{GP}}(\theta) = (J_1 + J_2)^\T(J_1 + J_2) = J_1^\T J_1 + J_2^\T J_2 \succeq 0.
  \end{equation}
  \item Suppose $Y = F(\theta^\star) M_{\mathrm{true}} + \Xi$ with independent zero-mean finite-precision noise $\Xi$ of RMS scale $\sigma_\xi$.
  Under local nonlinear error $\|\Delta\theta\| \ll 1$, Eckart--Young rank-$r$ projection incurs relative tail leakage
  \[
    \tau_{\mathrm{tail}} := \frac{\|M^\star(\theta) - \Pi_r(M^\star(\theta))\|_\Frob}{\|M^\star(\theta)\|_\Frob}
    = O\!\left(\kappa(G)^{1/2}\Big(\|\Delta\theta\| + \frac{\sigma_\xi}{\|M_{\mathrm{true}}\|_\Frob}\sqrt{\frac{Hp}{N_{\eff}}}\Big)\right).
  \]
  Because $M^\star(\theta)$ minimizes the training residual at fixed $F(\theta)$, rank-$r$ truncation increases the \emph{training} squared residual by exactly $\|F(\theta)(M^\star - \Pi_r(M^\star))\|_\Frob^2 = O(\tau_{\mathrm{tail}}^2)$, and for an independent evaluation set drawn from the same isotropic probe distribution with $N_{\mathrm{val}}$ samples, increases expected validation error by $O(\tau_{\mathrm{tail}}^2 + \tau_{\mathrm{tail}} / \sqrt{N_{\mathrm{val}}})$ (App.~\ref{app:gp_vp}).
\end{enumerate}
\end{theorem}

\begin{remark}[Active Spectral Truncation]
If a threshold $\tau$ actively truncates small nonzero singular values of $F(\theta)$, the projection derivative acquires an $O(\sqrt{\tau})$ spectral-subspace perturbation remainder.
In our native-\texttt{FP32} runs on \texttt{Pythia-14M}, the final Gram condition number is $\kappa(G) = \DetVpCondG$ ($\sigma_{\min}^2/\sigma_{\max}^2 = 1/\kappa(G) \approx 1.13\times 10^{-3} \gg \tau = 10^{-10}$), placing the solver strictly inside the constant-rank regime of Theorem~\ref{thm:gp_vp}.
\end{remark}

On \texttt{Pythia-14M}, matrix-free preconditioned conjugate gradient (PCG) on~\eqref{eq:h_gp} achieves Hessian symmetry error $\DetVpSymErr$, rank-$r$ tail leakage $\DetVpTailLeak$, and a validation jump of only $\DetVpRankJump$ after exact rank-$r$ projection.
Moreover, shared-$[Y]$ lag-1 queries recycle $3N_1$ exact single-token $G_0$ samples at position $0$ for Stage~2 at zero extra query cost.

\paragraph{Multi-Copy RoPE Fr\'echet Derivative and Harmonic Vandermonde Escape.}
To overcome the short-lag harmonic conditioning cliff without hand-tuned ridge penalties, we query balanced multi-copy sequences $[X^{k_x}, Y^{\Delta - k_x + 1}]$ across multi-tier lags extending to $\Delta = 1{,}024$ and solve a Euclidean Schur-constrained rotary system using the exact log-sum-exp Fr\'echet derivative.

\begin{theorem}[Multi-Copy RoPE Fr\'echet Derivative and Harmonic Conditioning Cliff]
\label{thm:multicopy_vandermonde}
Consider a causal multi-copy sequence $[X^{k_x}, Y^{\Delta - k_x + 1}]$ read at position $t = \Delta$, with foreground lags $\mathcal{K}_{\mathrm{fg}} = \{\Delta - k_x + 1, \dots, \Delta\}$ and background lags $\mathcal{K}_{\mathrm{bg}} = \{0, \dots, \Delta - k_x\}$.
\begin{enumerate}
  \item The exact first-order Fr\'echet derivative of the foreground-versus-background attention logit $\eta_h$ is
  \begin{equation}
  \label{eq:lse_frechet}
    \delta\eta_h = \frac{1}{\sqrt{r}}\big(\delta q \cdot \Delta k_{\mathrm{diff}} + q_{R_{\mathrm{fg}}} \cdot \delta k_x - q_{R_{\mathrm{bg}}} \cdot \delta k_y\big),
  \end{equation}
  where $w_k^{\mathrm{fg}} := \softmax_{k \in \mathcal{K}_{\mathrm{fg}}}(r^{-1/2} q^\T R(k) k_x)$ (analogously $w_k^{\mathrm{bg}}$ over $\mathcal{K}_{\mathrm{bg}}$ with key $k_y$), $(\bar{c}_{\mathrm{fg}}, \bar{s}_{\mathrm{fg}}) = \sum_{k \in \mathcal{K}_{\mathrm{fg}}} w_k^{\mathrm{fg}} (\cos k\theta, \sin k\theta)$ (analogously for $\mathrm{bg}$), $q_{R_{\mathrm{fg}}} = R(\bar{c}_{\mathrm{fg}}, -\bar{s}_{\mathrm{fg}}) q$, $q_{R_{\mathrm{bg}}} = R(\bar{c}_{\mathrm{bg}}, -\bar{s}_{\mathrm{bg}}) q$, and $\Delta k_{\mathrm{diff}} = R(\bar{c}_{\mathrm{fg}}, \bar{s}_{\mathrm{fg}}) k_x - R(\bar{c}_{\mathrm{bg}}, \bar{s}_{\mathrm{bg}}) k_y$.
  \item For Pythia rotary frequencies $\theta_\nu = 10^{-\nu}$ ($\nu = 0,1,2,3$) evaluated on our Stage~1B Fibonacci--dyadic lag schedule $\mathcal{D}_{\mathrm{short}} = \{2,3,5,8,13,21,34,55,89,128\}$, the 8-column harmonic Vandermonde matrix $\Phi(\mathcal{D}) = [\cos(\Delta\theta_\nu) - \cos\theta_\nu,\, \sin(\Delta\theta_\nu) - \sin\theta_\nu]_{\Delta \in \mathcal{D}}$ suffers $\kappa(\Phi) = 1.81\times 10^6$ ($\sigma_{\min} = 2.25\times 10^{-6}$) at $\Delta_{\max} = 128$; extending $\mathcal{D}_{\mathrm{short}}$ with dyadic long lags $\{256, 512, 1{,}024\}$ collapses $\kappa(\Phi)$ by $36{,}918\times$ to $\kappa(\Phi) = 49.12$ ($\sigma_{\min} = 0.1019$) at $\Delta_{\max} = 1{,}024$ (on the dense integer set $\{2,\dots,\Delta_{\max}\}$, $\kappa(\Phi)$ analogously drops from $4.09\times 10^5$ to $41.93$).
  \item On paired spherical chord probes $X_\pm = \alpha_c Y \pm \beta_c U$ with $\alpha_c^2 + \beta_c^2 = 1$ and $Y \perp U$ ($Y, U \in \mathbb{S}_p(\sqrt{d})$), writing the augmented query vector as $\tilde{Y} := [Y^\T, 1]^\T \in \R^{p+1}$, the zero-extra-query lag-0 observable
  \[
    \delta_{0,h}(Y) := \frac{1}{2}\big(\logit(p_h^+) + \logit(p_h^-)\big) + (1-\alpha_c)\tilde{Y}^\T M_{1,h} Y
  \]
  identically equals $r^{-1/2} q_{h,\rot}(Y)^\T (R_{1,\rot} - I_{r_{\rot}}) (W_{K,h,\rot} Y + b_{K,h,\rot})$, annihilating all pass-through gauge blocks and yielding an $O(\theta_3)$ affine rotary constraint (App.~\ref{app:multicopy}).
\end{enumerate}
\end{theorem}

Alternating two inverse-MSE $Q/K$ updates with best linear unbiased estimation (BLUE) refreshes of $M_{\OV,h}$ drives Stage~1B unbiased $\Delta G_0$ validation error to $\DetDgZeroSOneB$ and worst-case full-$d$ $M_{\OV}$ $L_\infty$ error down to $\DetMovLinfMax$ in \DetTokStageOneB{} total tokens.

\subsection{Stage 2: Nullspace Polarization, Exact Schur Pruning, and Two-Layer Sign Algebra}
\label{subsec:theory_ffn}

Recovering all $m = 3{,}072$ exact-GELU neurons in native \texttt{FP32} with zero ghosts requires neutralizing heavy-tailed outliers, capturing weak tail units, pruning collinear duplicates cleanly, and locking exact global signs.

\paragraph{Large-Step Two-Sided Nullspace Polarization and Iterative Sparse-Tail TPI.}
Replacing fragile small-step second differences with the $O(1)$ large-step 4-point symmetric polarization operator
\begin{equation}
\label{eq:polarization_op}
  \mathcal{B}(e, y) = \frac{1}{2}\!\left[G_0\!\left(\frac{e+y}{\sqrt{2}}\right) + G_0\!\left(\frac{-e-y}{\sqrt{2}}\right) - G_0\!\left(\frac{e-y}{\sqrt{2}}\right) - G_0\!\left(\frac{-e+y}{\sqrt{2}}\right)\right]
\end{equation}
annihilates constants, linear residual streams, and all odd Taylor powers identically.
When both arms $(e, y)$ are restricted to the two-sided orthogonal nullspace $\mathcal{N}_{\mathrm{null}}$ of previously extracted outlier neurons, those outliers drop to zero pre-activation and contribute only $O(u_{32}^2 \rho^2)$ second-order rounding leakage rather than $O(u_{32} \rho)$ linear masking---expanding tolerable outlier dynamic range quadratically from $\rho^* \approx u_{32}^{-1/2}$ to $\rho_{\text{2-sided}}^* \approx u_{32}^{-1}$ (Section~\ref{subsec:deep_fp32_laws}).
Because exact GELU retains higher-order even terms under large steps, we do not treat the full 3,072-neuron pool as a single rank-1 trilinear tensor.
Instead, we first extract the bulk of the network ($\DetStageTwoPreTpi$ units on \texttt{Pythia-14M}) via cross-Gram Haar--Stein slicing---evaluating the even response along random orthogonal Haar frames and separating individual neuron directions through second-order cross-Gram structure with nullspace pre-deflation---leaving a sparse tail residual of only $m_{\mathrm{rem}} = \DetStageTwoRemTail$ weak neurons (down to $\|w\|_2 = 0.2993$).
We recover this sparse tail over four iterative rounds of Tensor Power Iteration (TPI) on a single-frame polarization tensor $T_{\mathrm{pol}}[:,j,k]$ evaluated over $8{,}001$ cached pairs ($64{,}008$ tokens) and deflated by exact hollow-tensor Hadamard-Gram least squares $\mathcal{G}_{uv} = (a_u^\T a_v)((w_u^\T w_v)^2 - (w_u^{\circ 2})^\T (w_v^{\circ 2}))$.

\paragraph{Exact Block-Schur Downdate and Spectral Rank-1 Schur-LOO / VIF Pruning.}
Deleting spurious ghost neurons in bulk while freezing the nonlinear parameters of retained atoms leaves behind an exact quadratic residual jump, explaining why local variable-projection re-absorption is structurally required.

\begin{theorem}[Exact Block-Schur Downdate and Spectral Schur-LOO / VIF Separation]
\label{thm:schur_loo_vif}
Consider regularized FFN output regression $\mathcal{J}(\Lambda) = \|\tilde{\Phi}\Lambda - Y_{\mathrm{tr}}\|_\Frob^2 + \lambda_\Phi\|\Lambda\|_\Frob^2$ ($\lambda_\Phi > 0$) with $\tilde{\Phi} = [\Phi, z_{\mathrm{sc}} Z, \1]$, strictly positive definite Gram matrix $G = \tilde{\Phi}^\T\tilde{\Phi} + \lambda_\Phi I = V\Lambda V^\T \succ 0$, retained atoms $\mathcal{K}$, deleted atoms $\mathcal{D}$, and Schur complement $S_{\mathcal{D}|\mathcal{K}} = ((G^{-1})_{\mathcal{D}\mathcal{D}})^{-1}$.
\begin{enumerate}
  \item Holding nonlinear parameters $(W_{\mathcal{K}}, b_{\mathcal{K}})$ fixed and removing $\mathcal{D}$ causes the exact nonnegative residual increase
  \begin{equation}
  \label{eq:block_schur_jump}
    \mathcal{J}(\Lambda_{\mathcal{K}}^{\mathrm{down}}) - \mathcal{J}(\Lambda^{(0)}) = \tr\!\big(A_{\mathcal{D}}^{(0)} S_{\mathcal{D}|\mathcal{K}} A_{\mathcal{D}}^{(0)\T}\big) \ge 0.
  \end{equation}
  \item For any single atom $j$, since $G \succ 0$, the exact inverse diagonal $h_{jj} = (G^{-1})_{jj} = \sum_k V_{jk}^2 / \lambda_k$ computed purely from symmetric eigendecomposition of $G$ (zero explicit inversion) yields the exact leave-one-out marginal residual score and regularized variance inflation factor:
  \begin{equation}
  \label{eq:schur_loo_vif}
    s_j^{\mathrm{LOO}} = \frac{\|a_j\|_2}{\sqrt{h_{jj}}\,\|Y_{\mathrm{tr}}\|_\Frob} = \frac{\|a_j\|_2 \|\phi_j\|_2}{\sqrt{\mathrm{VIF}_j^{\mathrm{reg}}}\,\|Y_{\mathrm{tr}}\|_\Frob},
    \qquad \mathrm{VIF}_j^{\mathrm{reg}} := \|\phi_j\|_2^2 h_{jj} \ge \frac{\|\phi_j\|_2^2}{\|\phi_j\|_2^2 + \lambda_\Phi},
  \end{equation}
  reducing to the classical $\mathrm{VIF}_j^{(0)} \ge 1$ as $\lambda_\Phi \to 0^+$.
  \item High-bias or collinear ghost atoms with large $\mathrm{VIF}_g^{\mathrm{reg}}$ inflate total-bias error as $\|\hat{c}_{\tot} - c_{\tot}^\star\|_2 = O(\varepsilon_{\mathrm{res}}(\|Y_{\mathrm{tr}}\|_\Frob/\sqrt{N_{\mathrm{tr}}}) \max_g \sqrt{\mathrm{VIF}_g^{\mathrm{reg}}})$ (App.~\ref{app:schur_loo_vif}).
\end{enumerate}
\end{theorem}

Pairing batched spectral Schur-LOO/VIF pruning with two steps of local variable-projection Gauss--Newton refinement on the unit sphere (direction-aligned and stabilized by two-pass Cholesky-QR orthogonalization) re-absorbs any residual shift induced by pruning, eliminating every ghost while protecting the weakest true neuron ($s^{\mathrm{LOO}} = 4.51\times 10^{-4}$) and locking exactly \DetFfnMatched/\DetFfnExpected{} neurons (\DetFfnPrec{} precision, \DetFfnRec{} recall, zero ghosts).

\paragraph{Two-Layer Orthogonal FFN Sign Algebra.}
Under orthogonal Haar--Stein subspace splits $x_\pm = c z_{\mathrm{anc}} \pm s u_m$ ($S \perp T$), flipping a cross-block relative sign $w_T \mapsto -w_T$ merely exchanges $x_+$ and $x_-$, giving zero Fisher information on the even average.
By contrast, recycling exact single-token antipodal pairs $(+z, -z)$ spanning full $\R^p$ (already collected at zero extra cost from position $0$ of Stage~1B probes) breaks this invariance identically, and the exact GELU parity identity~\eqref{eq:gelu_parity} maps any remaining global sign flip to a rank-1 linear defect.

\begin{theorem}[Two-Layer Orthogonal FFN Sign Algebra]
\label{thm:two_layer_sign}
Let $\GELU(u) - \GELU(-u) \equiv u$ and $\phi_{\mathrm{even}}(u) = \frac{1}{2}u\erf(u/\sqrt{2})$.
\begin{enumerate}
  \item \emph{Zero-extra-token relative sign lock:} On general-position isotropic full-$\R^p$ single-token antipodal pairs $(+z, -z)$ yielding a full-rank $2m$-column even-basis design, $G_{\mathrm{even}}^{\mathrm{full}}(z) = \frac{1}{2}(G_0(z) + G_0(-z)) - c_0$ distinguishes $v_+ = \hat{w}_S + \hat{w}_T$ from $v_- = \hat{w}_S - \hat{w}_T$ via $(v_+^\T z)^2 - (v_-^\T z)^2 = 4(\hat{w}_S^\T z)(\hat{w}_T^\T z) \not\equiv 0$, so a $2m \times 2m$ SPD Hadamard-Gram solve uniquely resolves cross-block relative signs and $\operatorname{sgn}(a_j)$ while remaining strictly invariant to global sign flips $(w_j, b_j) \mapsto (-w_j, -b_j)$ (which shift only the constant intercept by $-b_j a_j$).
  \item \emph{Global sign recovery via linear-nuisance annihilation:} Assume the rank-1 outer products $\{a_j (w_j^{\mathrm{cur}})^\T\}_{j=1}^m$ are linearly independent in $\R^{d \times p}$.
  Flipping any subset $\mathcal{F}$ of neurons $(w_j, b_j) \mapsto (-w_j, -b_j)$ leaves all nonlinear terms in $\Phi(Z)$ unchanged, shifts the constant intercept $\1$ by $-\sum_{j\in\mathcal{F}} b_j^{\mathrm{cur}} a_j$, and injects the exact linear defect $\Delta L = -\sum_{j \in \mathcal{F}} a_j (w_j^{\mathrm{cur}})^\T$ into $[\Phi, z_{\mathrm{sc}} Z, \1]$ regression.
  Solving the SPD Hadamard-Gram system
  \begin{equation}
  \label{eq:hadamard_sign}
    \big((W_{\mathrm{cur}} W_{\mathrm{cur}}^\T) \odot (A^\T A)\big)\alpha = -\diag\!\big(A^\T \Delta L\, W_{\mathrm{cur}}^\T\big)
  \end{equation}
  uniquely recovers the exact flip indicator $\alpha_j = 1$ for $j \in \mathcal{F}$ and $\alpha_j = 0$ for $j \notin \mathcal{F}$ (App.~\ref{app:two_layer_sign}).
\end{enumerate}
\end{theorem}

On \texttt{Pythia-14M}, Stage~2 achieves flat-sum validation error $\DetGZeroValRel$, median weight relative error $\DetWRelMed$ ($\DetWRelMedPct$, median cosine $\DetWCosMed$), median output relative error $\DetARelMed$, and exact signs across all \DetFfnMatched{} neurons in \DetTokStageTwo{} tokens.
Because~\eqref{eq:hadamard_sign} resolves all global signs in one SPD linear solve, zero sign errors propagate into layer ordering.

\subsection{Stage 3: Parallel Layer Ordering, Mean-Compensated Verifier, and Bias Closure}
\label{subsec:theory_order}

Once all $H$ heads and $m$ neurons are recovered as a flat pool, we assign every component to its true layer $\ell \in \{0, \dots, L-1\}$ and solve for the identifiable layer biases $c_{\ell,p}$.
Because parallel branches consume the same pre-layer input $X_\ell$, the two-token causal difference $\mathcal{D}G_1(x, y) = G_1([x, y])_1 - G_1([y])_0$ annihilates all FFN-to-FFN interactions identically and yields an exact linear precedence system $\mathcal{M}_{\mathrm{ord}} u = \mathcal{D}G_1$ in $u = (B_{\mathrm{AF}}, B_{\mathrm{FA}}, B_{\mathrm{AA}}, C_{\mathrm{pr}})$, where $B_{\mathrm{AF}}, B_{\mathrm{FA}} \in \R^{H \times m}$ and $B_{\mathrm{AA}} \in \R^{H \times H}$ encode the pairwise cross-layer precedence indicators (attention$\to$FFN, FFN$\to$attention, and attention$\to$attention, respectively) and $C_{\mathrm{pr}} \in \R^{H \times p}$ collects the prior-layer bias projections entering each head (derived in full streaming 2D-BLAS form in Appendix~\ref{app:streaming_ord}).
We solve this system via Hutchinson column-equilibrated streaming Helmert LSQR~\cite{paige1982lsqr} (exact analytical adjoint error $\DetAdjErrSThree$), avoiding 4D intermediate contraction tensors.

Two finite-precision pitfalls remain after initial ordering: (i) layer biases can absorb the DC mean activation $\bar{\phi}_j a_j$ of a misplaced neuron, masking naive layer-swap tests; and (ii) high-aperture ($\eta \in \{2, 8\}$) $\eta^2$-weighted bias regressions amplify flat-sum error $\Delta G_0$ into differential biases.
Theorem~\ref{thm:bias_layer} resolves both cleanly.

\begin{theorem}[Pre-LN Bias Conditioning, \texorpdfstring{$T=1$}{T=1} Orthogonality, and Mean-Compensated Verifier]
\label{thm:bias_layer}
For an $L$-layer Pre-LN parallel-residual network with layer biases $c_0, \dots, c_{L-1} \in \R^d$:
\begin{enumerate}
  \item \emph{$O(1/\eta)$ bias conditioning law:} Since $\partial\LN(h_\ell)/\partial c_k = O(\eta^{-1})$, the residual expansion $\mathrm{res}(\eta z) = \Delta G_0(z) + \Delta c_{\tot} + \eta^{-1}\sum_{k=0}^{L-2} J_{>k}(z)\Delta c_k + O(\eta^{-2})$ implies that weighting residuals by $\eta^2$ amplifies $\eta$-independent flat-sum error $\Delta G_0$ directly into differential biases $\Delta c_k$ and inflates $\kappa(G)$ quadratically in $\eta_{\max}/\eta_{\min}$.
  Equal-weighted low-aperture multi-scale Gauss--Newton ($\eta \in \{0.25, 0.5, 1.0, 2.0\}$, $w_\eta \equiv 1$) over the $L(d-1)+1$ identifiable backbone bias coordinates balances all Jacobian columns to $O(1)$.
  \item \emph{Exact $T=1$ attention-bias orthogonality:} For sequence length $T = 1$, causal softmax weights equal $1$ identically ($\partial X_L / \partial(W_Q, b_Q, W_K, b_K) \equiv 0$), strictly decoupling layer-bias recovery from all rotary query--key errors.
  \item \emph{DC-mean-compensated propagated-sensitivity verifier:} Let $P_{\ell+1} := \partial X_L / \partial X_{\ell+1}$ denote the propagated downstream Jacobian from layer $\ell+1$, and let $z_{\ell}$ denote the post-$\LN_{\ell,2}$ state at layer $\ell$.
  Pairing a candidate single-unit move $\ell_0 \to \ell'$ with the $c_{\tot}$-conserving bias transfer $c_{\ell_0} \leftarrow c_{\ell_0} + \bar{\phi}_j a_j$, $c_{\ell'} \leftarrow c_{\ell'} - \bar{\phi}_j a_j$ produces the exact first-order response
  \begin{equation}
  \label{eq:dc_comp_move}
    \Delta y_n^{\mathrm{mc}}(j; \ell_0 \to \ell') = (\phi_j(z_{\ell'}) - \bar{\phi}_j) P_{\ell'+1} a_j - (\phi_j(z_{\ell_0}) - \bar{\phi}_j) P_{\ell_0+1} a_j,
  \end{equation}
  immune to prior DC absorption by layer biases.
  In the noiseless single-unit displacement model ($r = \alpha_{\mathrm{true}} \Delta y^{\mathrm{mc}}$ with $\alpha_{\mathrm{true}} \in \{0, 1\}$ and $\|\Delta y^{\mathrm{mc}}\|_\Frob > 0$), the scale-invariant optimal projection $\alpha_j^\star = \langle r, \Delta y^{\mathrm{mc}}\rangle_\Frob / \|\Delta y^{\mathrm{mc}}\|_\Frob^2$ recovers $\alpha_{\mathrm{true}} \in \{0, 1\}$ exactly (App.~\ref{app:bias_layer}).
\end{enumerate}
\end{theorem}

On \texttt{Pythia-14M}, equal-weighted low-aperture Gauss--Newton lowers bias normal-equation conditioning $184\times$ relative to $\eta^2$-weighted regression, and Stage~3 locks \DetHeadLayerAcc{} (\DetHeadsExt/\DetHeadsExp{}) head layer accuracy and \DetFfnLayerAcc{} (\DetFfnMatched/\DetFfnExpected{}) FFN layer accuracy using only \DetTokStageThree{} tokens, driving identifiable layer-bias error down to $\DetCBlockPRel$.

\section{Full-Depth Quotient Closure and Modern Architecture Extensions}
\label{sec:practical}

Algebraic Stages~0--3 lock the exact discrete network topology (\DetHeadsExt/\DetHeadsExp{} heads and \DetFfnMatched/\DetFfnExpected{} zero-ghost FFN neurons in their exact layers with exact signs) and drive single-token flat-sum validation error to $\DetGZeroValRel$.
Yet on pretrained checkpoints at natural-text input scale ($\|X_0\|_{\rms} \approx 0.027$) across 2,048-token sequences, subtle long-lag rotary misalignments across all six layers amplify through downstream LayerNorms.

\subsection{Pretrained Weight Pathologies in Native FP32}
\label{subsec:real_pathologies}

Diagnosing why naive unconstrained full-depth optimization stalls on real pretrained checkpoints identifies three interacting mechanisms:
(i) \emph{continuous gauge nullspaces} ($38{,}592$ attention zero-modes from Proposition~\ref{prop:gauge}), which render unconstrained Jacobians severely rank-deficient and perturb the already-accurate lag-1 bilinear score matrix $M_{1,h}$;
(ii) \emph{Hessian row-norm inflation}, where input-space Rademacher Hessian-vector products measure row $\ell_2$-norms rather than true diagonal entries $H_{ii}$, distorting slow-frequency step scales by orders of magnitude; and
(iii) \emph{long-sequence softmax Fisher collapse}, where i.i.d.\ Gaussian sequences spread attention mass uniformly as $O(1/t)$ across long contexts.
We resolve all three mechanisms deterministically via Schur-quotient Riemannian optimization, unbiased output-space diagonal curvature, and synthetic repeated-motif probes.

\subsection{Stage 4: Schur-Quotient Lie-\texorpdfstring{$\mathrm{GL}(r)$}{GL(r)} Closure on the Constant-\texorpdfstring{$M_1$}{M1} Manifold}
\label{subsec:lie_quotient}

\begin{figure}[t]
\centering
\includegraphics[width=\linewidth]{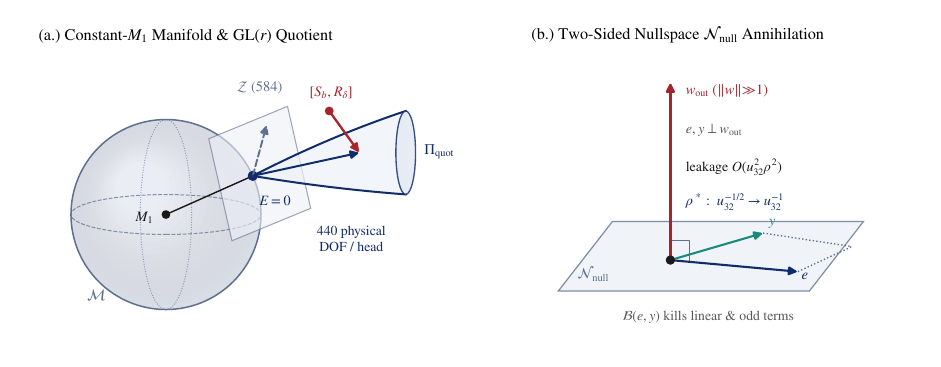}
\caption{Geometric mechanisms underlying deterministic quotient closure and nullspace polarization. Panel~(a) shows how Schur's Lemma separates the 584-dimensional centralizer gauge fiber $\mathcal{Z}$ on the constant-$M_1$ manifold $\mathcal{M}$ from the 440-dimensional physical quotient $\Pi_{\quot}$, retaining non-commuting squeeze directions $[S_b, R_\delta] \neq 0$. Panel~(b) shows how restricting both polarization arms $e, y$ to the outlier orthogonal complement $\mathcal{N}_{\mathrm{null}}$ reduces rounding leakage to $O(u_{32}^2 \rho^2)$, expanding outlier tolerance quadratically from $u_{32}^{-1/2}$ to $u_{32}^{-1}$.}
\label{fig:manifold_geometry}
\end{figure}

Rather than optimizing all $196{,}608$ raw query--key--bias coordinates $(W_{Q,h}, b_{Q,h}, W_{K,h}, b_{K,h})$ (which perturbs the well-conditioned lag-1 matrix $M_{1,h} = r^{-1/2} Q_{a,h}^\T R_1 W_{K,h}^{\eff}$, with $Q_{a,h}$ as defined in Section~\ref{subsec:gauge}), we optimize strictly along the exponential action of $\mathrm{GL}(r)$ preserving $M_{1,h}$ identically and project $\mathfrak{gl}(r)$ orthogonally onto the physical quotient $\mathfrak{gl}(r)/\mathfrak{z}$ characterized by Schur's Lemma (Figure~\ref{fig:manifold_geometry}(a)).

\begin{theorem}[Schur-Quotient Lie-$\mathrm{GL}(r)$ Transitivity and Exact Dimension]
\label{thm:schur_lie}
Let $M_{1,h} = r^{-1/2} Q_{a,h}^\T R_1 W_{K,h}$ have full rank $r$ for each head $h$, with block-diagonal rotary lag operator $R(\Delta) = \diag(R_{\theta_0}(\Delta), \dots, R_{\theta_{B-1}}(\Delta), I_{r-r_{\rot}})$ ($r_{\rot} = 2B$) whose base frequencies satisfy $\theta_b \not\equiv 0, \pi \pmod{2\pi}$ for all $b$ and $\theta_a \not\equiv \pm \theta_b \pmod{2\pi}$ for all $a \neq b$.
\begin{enumerate}
  \item \emph{Exact $M_1$-invariance and transitivity:} For any $E_h \in \mathfrak{gl}(r)$, the matrix-exponential retraction (zero matrix inversion)
  \begin{equation}
  \label{eq:lie_retract}
    W_{K,h}^{\mathrm{new}} = \exp(E_h)\,W_{K,h},
    \qquad
    Q_{a,h}^{\mathrm{new}} = R_1 \exp(-E_h^\T) R_1^\T Q_{a,h}
  \end{equation}
  preserves $M_{1,h}$ identically, and $\mathrm{GL}^+(r)$ acts transitively on the constant-$M_1$ equivalence class (up to pass-through sign flip).
  \item \emph{Centralizer via Schur's Lemma:} Under the non-resonant frequency condition above, the Lie algebra centralizer $\mathfrak{z}(\{R(\delta)\}_{\delta \in \mathbb{Z}}) = \{E \in \mathfrak{gl}(r) : [E, R(\delta)] = 0\;\forall\delta\}$ has exact dimension $(r - r_{\rot})^2 + r_{\rot}$, spanned by the pass-through block $E[r_{\rot}{+}1{:}r,\, r_{\rot}{+}1{:}r]$ and the $B$ conformal subalgebras $\alpha_b I_2 + \beta_b J_2$ inside each $2 \times 2$ rotary block $(b, B+b)$.
  \item \emph{Lossless quotient dimension:} The orthogonal projector $\Pi_{\quot} = \Pi_{\quot}^\T = \Pi_{\quot}^2$ onto $\mathfrak{gl}(r)/\mathfrak{z}$ retains exact dimension
  \begin{equation}
  \label{eq:quot_dim}
    d_{\quot} = r^2 - (r - r_{\rot})^2 - r_{\rot}
  \end{equation}
  ($d_{\quot} = 440$ per head for $r = 32, r_{\rot} = 8$), retaining all $2B$ non-commuting traceless symmetric squeeze modes $S_b = \begin{pmatrix}\gamma_b & \tau_b \\ \tau_b & -\gamma_b\end{pmatrix}$ satisfying $[S_b, R_{\theta_b}(\delta)] = 2\sin(\theta_b \delta) S_b' \neq 0$, where $S_b' := \begin{pmatrix}\tau_b & -\gamma_b \\ -\gamma_b & -\tau_b\end{pmatrix}$.
  Together with the $r_{\rot} = 8$ rotary key-bias coordinates $b_{K,h,\rot}$ per head, the full physical attention quotient has $H(d_{\quot} + r_{\rot})$ coordinates ($24 \times 440 + 192 = 10{,}752$ on \texttt{Pythia-14M}).
  \item \emph{Riemannian tangent and adjoint pullback:} At $E = 0$, $dW_K = \Pi_{\quot}(dE) W_K$, $dQ_a = -(R_1 \Pi_{\quot}(dE)^\T R_1^\T) Q_a$, and the exact adjoint pullback is $G_E = \Pi_{\quot}(G_{W_K} W_K^\T - R_1^\T (Q_a G_{Q_a}^\T) R_1)$ (App.~\ref{app:schur_lie}).
\end{enumerate}
\end{theorem}

\begin{remark}[Stability on the Estimated Level Set $\widehat{M}_1$]
When Stage~4 initializes from Stage~1B's estimated lag-1 matrix $\widehat{M}_{1,h}$ with $\|\widehat{M}_{1,h} - M_{1,h}^\star\|_\Frob = \delta_{M_1} \ll 1$, restricting updates to the constant-$\widehat{M}_{1,h}$ orbit leaves an $O(\delta_{M_1})$ residual floor on lag-1 scores while preventing catastrophic drift along the $584$ centralizer zero-modes per head.
Our Stage~1B solver drives $\delta_{M_1}$ into the $10^{-4}$ regime prior to Stage~4 entry.
\end{remark}

Across all 24 heads of \texttt{Pythia-14M}, Theorem~\ref{thm:schur_lie} compresses the $196{,}608$ raw query--key--bias parameters into $10{,}752$ physical frozen-$c$ attention coordinates---an exact \textbf{$18.29\times$ lossless dimension reduction} with zero gauge nullspace (or $17.13\times$ when counting the $768$ raw layer-bias scalars alongside attention parameters).
Because the self-adjoint LayerNorm tangent operator $\mathcal{T}_{\LN}^* = \mathcal{T}_{\LN}$ yields an exact 6-layer analytical JVP/VJP in double precision without automatic differentiation, our Lie-manifold adjoint passes inner-product verification to $\DetAdjErrLie$ (and $\DetAdjErrBias$ for decoupled layer-bias steps).

Figure~\ref{fig:manifold_geometry} illustrates both geometric projections side by side.
In panel~(a), projecting tangent updates through $\Pi_{\quot}$ confines every step strictly to the constant-$M_1$ level set while eliminating all $584$ centralizer zero-modes per head so Gauss--Newton curvature focuses exclusively on the $440$ physical cross-frequency and squeeze coordinates.
In panel~(b), placing both large-step polarization vectors $e$ and $y$ inside the outlier orthogonal complement $\mathcal{N}_{\mathrm{null}}$ zeroes first-order outlier pre-activations identically, compressing finite-precision outlier leakage from $O(u_{32}\rho)$ down to $O(u_{32}^2 \rho^2)$ and enabling clean weak-neuron recovery in the presence of heavy-tailed pretrained outliers.

\paragraph{Exact 32-Row Gauge Balancing and Three-Block Preconditioner Floor.}
Before launching Stage~4, imbalances between the row norms of $Q_{a,h}$ and $W_{K,h}$ skew the induced Riemannian metric by over $10^4\times$.
We apply a single exact function-preserving gauge balancing pass (measured validation invariance $\DetGaugeBalDiff$): each rotary pair $(b, B+b)$ is rescaled by $s_b = (\|Q_{[b,B+b]}, b_{Q,[b,B+b]}\|_\Frob / \|K_{[b,B+b]}, b_{K,[b,B+b]}\|_\Frob)^{1/2}$, and the 24 pass-through rows are balanced via thin SVD $M_{\mathrm{pass},h} = U_p \Sigma_p V_p^\T \implies Q_{\mathrm{pass,aug}} = \Sigma_p^{1/2} U_p^\T$, $W_{K,\mathrm{pass}} = \Sigma_p^{1/2} V_p^\T$, $b_{K,\mathrm{pass}} = 0$.
Because the rotary--rotary block $(1{:}r_{\rot},\, 1{:}r_{\rot})$ and the two rotary--pass-through cross-blocks $(1{:}r_{\rot},\, r_{\rot}{+}1{:}r)$ and $(r_{\rot}{+}1{:}r,\, 1{:}r_{\rot})$ carry distinct curvature scales, assigning an isotropic damping floor per block and symmetrizing within each $2 \times 2$ rotary block ensures the diagonal preconditioner commutes with the quotient projector ($D_E \Pi_{\quot} = \Pi_{\quot} D_E$) and lowers worst-head conditioning by $540\times$.

\subsection{Unbiased Output-Space VJP Diagonal Curvature and Motif Probes}
\label{subsec:vjp_diag}

Preconditioned conjugate gradients on the 10,752-dimensional quotient manifold require an accurate diagonal preconditioner $H_{ii}$ of the weighted Gauss--Newton Hessian $H = J_{\mathrm{6L}}^\T W J_{\mathrm{6L}}$.
Estimating diagonal curvature via input-space Rademacher Hessian--vector products (HVPs) $\sqrt{\E_v[(Hv)_i^2]}$~\cite{girard1989fast,hutchinson1989stochastic} instead measures the Hessian \textbf{row $\ell_2$-norm} $\|H_{i,:}\|_2 = \sqrt{\sum_j H_{ij}^2}$, overestimating slow-frequency diagonal entries $H_{ii}$ by $10\times$--$9{,}835\times$ whenever off-diagonal cross-head or cross-frequency couplings exist.

\begin{theorem}[Unbiased Output-Space VJP Diagonal Curvature and Variance Bound]
\label{thm:vjp_diag}
Let $H = J_{\mathrm{6L}}^\T W J_{\mathrm{6L}}$ with $W = \diag(w_k) \succeq 0$, and draw $M$ independent Rademacher probes $z_{\mathrm{out}}^{(1)}, \dots, z_{\mathrm{out}}^{(M)} \in \{\pm 1\}^{N_{\mathrm{out}}}$ strictly in \emph{output space}.
Define the $M$-sample reverse-mode VJP estimator (zero JVP, $2\times$ faster per draw than an HVP):
\begin{equation}
\label{eq:vjp_diag}
  \widehat{H}_{ii}^{(M)} := \frac{1}{M}\sum_{s=1}^{M}\big(J_{\mathrm{6L}}^\T \sqrt{W}\,z_{\mathrm{out}}^{(s)}\big)_i^2.
\end{equation}
Then $\widehat{H}_{ii}^{(M)} \ge 0$ almost surely, is strictly unbiased ($\E[\widehat{H}_{ii}^{(M)}] = \sum_k w_k J_{\mathrm{6L},ki}^2 \equiv H_{ii}$), and satisfies the exact finite-sample variance bound
\begin{equation}
\label{eq:vjp_var}
  \mathrm{Var}\!\big(\widehat{H}_{ii}^{(M)}\big) = \frac{2}{M}\Big(H_{ii}^2 - \sum_k w_k^2 J_{\mathrm{6L},ki}^4\Big) \le \frac{2}{M} H_{ii}^2.
\end{equation}
On the Schur-quotient manifold, summing $Q_a$ and $W_K$ pullbacks inside each draw via $g_{E,u} = \Pi_{\quot}(g_{E,K}(u) + g_{E,Q}(u))$ prior to squaring preserves exact $M_1$-level-set cancellation (App.~\ref{app:vjp_diag}).
\end{theorem}

\paragraph{Zero-GT Repeated-Motif Probes and Softmax Fisher Collapse.}
Probing long contexts ($T = 2{,}048$) solely with i.i.d.\ Gaussian vectors causes flat attention heads to spread probability mass uniformly as $a_{t,s} = O(1/t)$, collapsing slow-frequency Fisher information by $1{,}500\times$.

\begin{proposition}[Long-Sequence $O(1/t)$ Softmax Fisher Collapse and Motif Escape]
\label{prop:fisher_cliff}
On length-$T$ i.i.d.\ isotropic Gaussian sequences, any head with bounded logit variance obeys $\max_{s \le t} a_{t,s} = O(1/t)$, causing rotary Fisher information to decay as $\mathcal{I}_t(\theta_{\rot}) = O(\sum_{s=1}^{t} a_{t,s}^2) = O(1/t)$.
Whenever a head has a non-degenerate rotary projection ($\|M_{\Delta,h,\rot}\|_\Frob > 0$) attaining target-horizon logit margin $\gamma_h \ge \log T + c_0$ ($c_0 \in \R$), embedding synthetic zero-GT repeated motif blocks at controlled lags restores concentrated attention mass $a_{t,s^\star} = \Omega(1)$ and $O(1)$ Fisher information (App.~\ref{app:fisher_cliff}).
\end{proposition}

Empirically on \texttt{Pythia-14M}, synthetic motif blocks raise target-lag attention peaks into $[0.2, 0.8]$ with $100\%$ token utilization.
Our Stage~4 solver queries four purely synthetic zero-GT probe families---low-rank Gaussian, low-rank Zipf with a beginning-of-sequence (BOS) anchor, full-rank Zipf with a BOS anchor, and multi-scale long-lag repeated motifs---consuming \DetTokStageFour{} tokens in total.
It executes strictly monotonic trust-region Gauss--Newton steps~\cite{nocedal2006numerical} on the frozen-$c$ Schur-quotient Lie-$\mathrm{GL}(32)$ manifold (reducing held-out motif residual from $\DetValMotifInit$ to $\DetValMotifFinal$), applies a strictly gated zero-token $M_{\OV}$ refresh, and finishes with decoupled double-precision layer-bias closure.

\subsection{Native-FP32 Extensions to GQA, SwiGLU, and Singular-Channel RMSNorm}
\label{subsec:modern_arch}

To confirm that our deterministic operators are not specific to parallel-residual GELU checkpoints, we extend them directly in native \texttt{FP32} to three core building blocks of modern language models (such as \texttt{Qwen2.5} and \texttt{Llama-3}):
\begin{enumerate}
  \item \emph{Zero-Truncation SwiGLU 4-Point Polarization:} Because $\SiLU(t) - \frac{1}{2}t = \frac{1}{2}t\tanh(t/2)$ is strictly even, evaluating~\eqref{eq:polarization_op} on SwiGLU blocks eliminates all constant, linear, and odd-power terms with \emph{zero truncation error}, achieving $\SwiFPThreeTwoErr$ median weak-neuron error and $100\%$ gate/up swap and sign accuracy in native \texttt{FP32}.
  \item \emph{Cai--Zhang Shared-$V$ Subspace Denoising for $g$:1 GQA~\cite{cai2018rate}:} Stacking the $g$ query heads that share one value projection $V_k$ into a joint tall matrix scales the signal singular values of the shared right singular subspace by $\sqrt{g}$ relative to isotropic rounding noise; by Cai and Zhang's rate-optimal singular-subspace perturbation bound~\cite{cai2018rate}, this shrinks right-subspace error by $O(1/\sqrt{g})$ (filtering $92.9\%$ of isotropic noise energy under 7:1 GQA).
  \item \emph{RMSNorm Singular-Column Spectral-Gap Guard:} Real Pre-RMSNorm checkpoints exhibit extreme near-zero scale channels (e.g., $\kappa = \QwenSingRatio\times$ at Layer~9, channel~490 of \texttt{Qwen2.5-0.5B}).
  Isolating near-singular coordinates $\mathcal{I}_{\mathrm{sing}}$ via an SVD spectral-gap guard prevents numerical blow-up and preserves $\QwenSingFPThreeTwoErr$ good-subspace recovery error in native \texttt{FP32} with zero false positives.
\end{enumerate}

\section{End-to-End Deterministic Extraction Pipeline}
\label{sec:workflow}

We now assemble the algebraic module operators of Section~\ref{sec:theory} and the Schur-quotient full-depth closure of Section~\ref{sec:practical} into a unified five-stage deterministic native-\texttt{FP32} extraction pipeline operating under the audited threat model of Section~\ref{subsec:threat}.

\subsection{Five-Stage Operator Dependency Roadmap and Algorithm}
\label{sec:workflow_arch}

\begin{figure}[t]
\centering
\includegraphics[width=\linewidth]{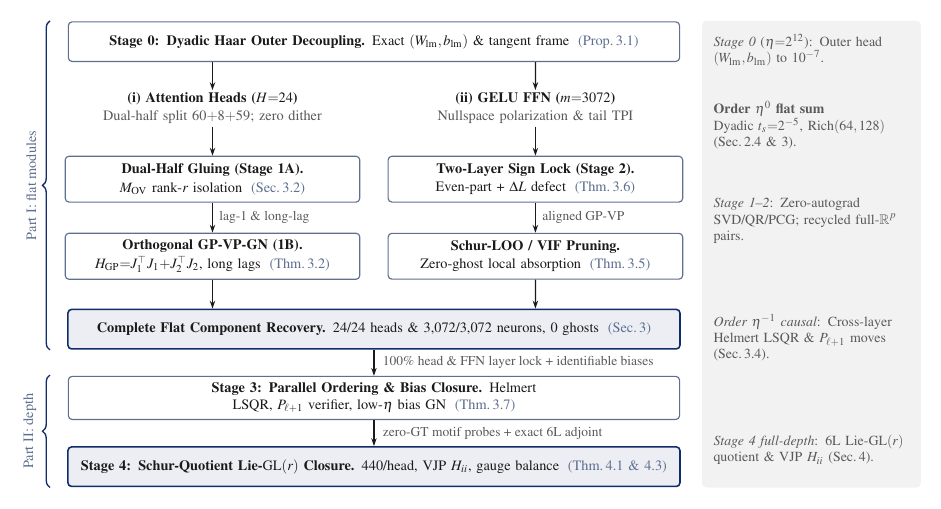}
\caption{Dependency roadmap of the five-stage deterministic native-\texttt{FP32} extraction pipeline. Part~I (Stages~0--2) isolates the outer head, all 24 attention heads, and all 3,072 exact-GELU neurons with zero ghosts at $O(1)$ radial order; Part~II (Stages~3--4) locks parallel layer order, identifiable layer biases, and full-depth rotary closure on the 440-dimensional Schur-quotient Lie-$\mathrm{GL}(r)$ manifold. The marginal summary tracks the query scale and section reference of each stage.}
\label{fig:pipeline}
\end{figure}

Figure~\ref{fig:pipeline} maps the complete dependency graph from Stage~0 outer decoupling through Stage~4 Schur-quotient closure, linking every stage to its governing theorem and asymptotic query scale.
Algorithm~\ref{alg:e2e_workflow} states the complete key-recovery procedure, and Table~\ref{tab:stage_summary} summarizes the core mathematical operator, asymptotic query order, and verified \texttt{Pythia-14M} invariant of each stage.

As shown in Figure~\ref{fig:pipeline}, Part~I operates purely on flat-sum order-$\eta^0$ observables: Stage~0 extracts the outer vocabulary head and tangent frame, branch~(i) isolates attention heads via overlapping dual-half gluing and exact orthogonal Golub--Pereyra variable projection while recycling single-token antipodal pairs, and branch~(ii) recovers all FFN units with exact signs and zero ghosts via nullspace polarization, iterative sparse-tail TPI, two-layer sign algebra, and exact Schur-LOO/VIF pruning.
Part~II transitions to order-$\eta^{-1}$ causal differences and full-depth synthetic motif probes, locking parallel layer order and identifiable biases in Stage~3 before closing long-lag rotary errors on the constant-$M_1$ Lie-$\mathrm{GL}(r)$ quotient in Stage~4.

\begin{algorithm}[tp]
\caption{Deterministic Native-\texttt{FP32} Extraction of Parallel-Residual Transformers}
\label{alg:e2e_workflow}
\scriptsize
\begin{algorithmic}[1]
\Require Audited native-\texttt{FP32} oracle $\mathcal{O}_{32}$ (TF32 disabled, query ledger active); public architecture hyperparameters $(L, d, H_\ell, r, r_{\rot}, m_\ell, \varepsilon, \Theta)$.
\Ensure Complete canonical parameter tuple $\widehat{\Theta}_{\mathrm{can}}$ (outer head $(W_{\mathrm{lm}}, b_{\mathrm{lm}})$, all $H$ attention heads, all $m$ FFN units, and all $L(d-1)+1$ identifiable backbone biases).

\Statex \textbf{Stage 0: Precision Canary and Dyadic Haar Outer Decoupling}
\State Verify dual-endpoint sub-half-ULP zero-plateau and super-ULP step responses on $\mathcal{O}_{32}$.
\State Query antipodal Haar frames on the logits endpoint at $\eta_{\mathrm{lm}} = 2^{12}$ to recover $(\widehat{A}_{\unemb}, \widehat{b}_{\mathrm{lm}})$ via~\eqref{eq:stage0_logits} (Prop.~\ref{prop:fln_tangent}).

\Statex \textbf{Stage 1A--1B: Dual-Half Gluing, Orthogonal GP-VP-GN, and Long-Lag RoPE}
\State Split $P\R^d$ via Haar $Q_{\mathrm{sp}} = [E_1\,(60), E_{\mathrm{ov}}\,(8), E_2\,(59)]$; probe overlapping halves at $t_s^\star = 2^{-5}$ with $\mathrm{Rich}(64, 128)$; match heads via~\eqref{eq:dual_half_aff}, glue with exact overlap scale $\rho_h$, project to rank $r$, and scalar-lock signed norms.
\State Query shared-$[Y]$ lag-1 probes (recycling single-token antipodal pairs $(+z, -z)$ for Stage~2); solve rank-$r$ bilinear Gauss--Newton and exact orthogonal GP-VP-GN~\eqref{eq:h_gp} via symmetric eigendecomposition and matrix-free PCG (Thm.~\ref{thm:gp_vp}).
\State Query multi-tier balanced long-lag blocks $[X^{k_x}, Y^{\Delta-k_x+1}]$ up to $\Delta = 1{,}024$; solve Euclidean Schur-constrained rotary updates using~\eqref{eq:lse_frechet} and lag-0 observables (Thm.~\ref{thm:multicopy_vandermonde}); run two alternating inverse-MSE $Q/K$ and BLUE $M_{\OV}$ refreshes.

\Statex \textbf{Stage 2: Nullspace Polarization, Sparse-Tail TPI, Sign Algebra, and Exact Pruning}
\State Extract dominant outlier subspace via pre-pass cross-Gram Haar--Stein slicing; project subsequent slices into orthogonal nullspace $\mathcal{N}_{\mathrm{null}}$ and apply large-step polarization~\eqref{eq:polarization_op}.
\State Lock cross-block relative signs at zero extra queries via full-$\R^p$ recycled even-part Hadamard-LS; lift complementary coordinates; recover exact global signs via $[\Phi, z_{\mathrm{sc}} Z, \1]$ linear-defect Hadamard-Gram solve~\eqref{eq:hadamard_sign} (Thm.~\ref{thm:two_layer_sign}).
\State Run spherical GP-VP-GN (stabilized via two-pass Cholesky-QR); capture the remaining $m_{\mathrm{rem}}$ weak tail neurons over 4 iterative rounds of cached single-frame hollow-Gram deflated TPI; remove ghosts via exact spectral Schur-LOO/VIF pruning~\eqref{eq:schur_loo_vif} paired with 2-step local GP-VP-GN re-absorption (Thm.~\ref{thm:schur_loo_vif}).

\Statex \textbf{Stage 3: Parallel Causal-Difference Ordering and Low-Aperture Bias Closure}
\State Solve streaming Helmert LSQR on $\mathcal{D}G_1$ (App.~\ref{app:streaming_ord}) with Hutchinson column equilibration to assign all $H$ heads and $m$ neurons; verify single-unit assignments via DC-mean-compensated propagated sensitivity~\eqref{eq:dc_comp_move} (Thm.~\ref{thm:bias_layer}).
\State Recover all $L(d-1)+1$ identifiable backbone layer biases via equal-weighted low-aperture multi-scale Gauss--Newton ($\eta \in \{0.25, 0.5, 1.0, 2.0\}$, $w_\eta \equiv 1$).

\Statex \textbf{Stage 4: Schur-Quotient Lie-$\mathrm{GL}(r)$ Full-Depth Closure}
\State Apply exact 32-row gauge balancing (rotary pair norms + pass-through thin SVD) preserving $M_1$ to machine precision.
\State Query four zero-GT synthetic motif probe families (Prop.~\ref{prop:fisher_cliff}); estimate exact diagonal curvature $H_{ii}$ via $M$-sample output-space VJP estimator~\eqref{eq:vjp_diag} with 3-block isotropic floor $D_E \Pi_{\quot} = \Pi_{\quot} D_E$ (Thm.~\ref{thm:vjp_diag}).
\State Execute strictly monotonic analytical 6-layer JVP/VJP Gauss--Newton steps on the $d_{\quot}=440$/head Schur-quotient Lie-$\mathrm{GL}(r)$ manifold~\eqref{eq:lie_retract}--\eqref{eq:quot_dim} (Thm.~\ref{thm:schur_lie}), followed by strictly gated zero-token $M_{\OV}$ refresh and decoupled \texttt{FP64} layer-bias closure.
\State \Return canonical parameter tuple $\widehat{\Theta}_{\mathrm{can}}$ and SHA-256 query ledger.
\end{algorithmic}
\end{algorithm}

\begin{table}[t]
\centering
\caption{Summary of the six deterministic native-\texttt{FP32} operators in Algorithm~\ref{alg:e2e_workflow}, their asymptotic query scales, and verified \texttt{Pythia-14M} invariants.}
\label{tab:stage_summary}
\scriptsize
\setlength{\tabcolsep}{3.8pt}
\begin{tabularx}{\linewidth}{@{}llXX@{}}
\toprule
\textbf{Stage} & \textbf{Order} & \textbf{Deterministic Operator Core} & \textbf{Verified Invariant (\texttt{Pythia-14M})} \\
\midrule
Stage 0 & $\eta{=}2^{12}$ & Single-scale dyadic Haar outer decoupling (Prop.~\ref{prop:fln_tangent}) & $W_{\mathrm{lm}}$ rel.\ $\DetWlmRel$, $b_{\mathrm{lm}}$ rel.\ $\DetBlmRel$ \\
Stage 1A & $\eta^0$ & $t_s^\star{=}2^{-5}$ overlapping dual-half gluing ($60{+}8{+}59$) & 24/24 heads, cliffs $\DetCliffA\times / \DetCliffB\times$, affinity $\ge \DetGlueAffMin$ \\
Stage 1B & $\eta^0$ & Orthogonal GP-VP-GN (Thm.~\ref{thm:gp_vp}) + $\Delta{\le}1024$ Schur RoPE (Thm.~\ref{thm:multicopy_vandermonde}) & $\max_h M_{\OV}\;L_\infty = \DetMovLinfMax$, $\Delta G_0 = \DetDgZeroSOneB$ \\
Stage 2 & $\eta^0$ & Nullspace pol., 4-round tail TPI, Schur-LOO/VIF (Thm.~\ref{thm:schur_loo_vif}), $\Delta L$ signs (Thm.~\ref{thm:two_layer_sign}) & \DetFfnMatched/\DetFfnExpected{} (0 ghosts), med.\ $w$ rel.\ $\DetWRelMed$ \\
Stage 3 & $\eta^{-1}$ & Streaming Helmert LSQR, DC-comp.\ $P_{\ell+1}$ verifier, low-$\eta$ bias GN (Thm.~\ref{thm:bias_layer}) & \DetHeadLayerAcc{} head \& \DetFfnLayerAcc{} FFN layers, $c_p = \DetCBlockPRel$ \\
Stage 4 & Full-6L & 32-row gauge balance + 440/head Schur-Lie (Thm.~\ref{thm:schur_lie}) + VJP $H_{ii}$ (Thm.~\ref{thm:vjp_diag}) & Gauge diff.\ $\DetGaugeBalDiff$, Lie adj.\ $\DetAdjErrLie$, motif $\DetValMotifInit \to \DetValMotifFinal$ \\
\bottomrule
\end{tabularx}
\end{table}

\subsection{Query Budget, Memory Scaling, and Audit Guarantees}
\label{sec:workflow_scaling}

Eliminating iterative heuristic restarts and unconstrained parameter searches yields tight online and offline resource footprints:
\begin{itemize}
  \item \emph{Query budget:} Across the complete post-embedding \texttt{Pythia-14M} model (including Stage~0 outer unembedding), Algorithm~\ref{alg:e2e_workflow} consumes \DetTokTotal{} tokens across \DetCallsTotal{} batched oracle calls (\DetSeqsTotal{} sequences): \DetTokStageZero{} in Stage~0, \DetTokStageOneA{} in Stage~1A, \DetTokStageOneB{} in Stage~1B, \DetTokStageTwo{} in Stage~2, \DetTokStageThree{} in Stage~3, and \DetTokStageFour{} in Stage~4---roughly $1.61$ online tokens per canonical backbone parameter.
  \item \emph{Offline compute and memory:} Because every linear solve relies on symmetric eigendecomposition, thin SVD/QR, or matrix-free PCG/LSQR without autograd computation graphs or explicit matrix inversions, full native-\texttt{FP32} extraction completes in \DetExtMin{} minutes (\DetExtSec\;s extraction plus \DetEvalSec\;s post-hoc evaluation) within $8.96\;\mathrm{GiB}$ peak GPU memory on a single consumer RTX~3090.
  \item \emph{Auditability:} Every online batch is recorded in the SHA-256 query ledger with exact per-stage token accounting, dual-endpoint precision canaries rule out silent \texttt{FP64} promotion, and post-hoc evaluation runs strictly on a standalone saved surrogate checkpoint.
\end{itemize}

\section{Experimental Evaluation}
\label{sec:experiments}

We evaluate our deterministic native-\texttt{FP32} operator framework on unmodified \texttt{EleutherAI/\allowbreak pythia-14m} (covering the 50,304-token outer output head, the 6-layer backbone, a 7-step progressive ablation, and position-bucketed 2,048-token WikiText-2 natural-language fidelity) and verify native-\texttt{FP32} cross-architecture generalization across 7:1 GQA, SwiGLU, \texttt{Pythia-70M} outlier layers, and \texttt{Qwen2.5-0.5B} singular normalization channels.

\subsection{Protocol and Native-FP32 Compliance Auditing}
\label{sec:exp_setup}

All primary end-to-end experiments target unmodified \texttt{EleutherAI/\allowbreak pythia-14m} ($L=6, d=128, H=24, r=32, r_{\rot}=8, m=3{,}072, V=50{,}304$) strictly under the native-\texttt{FP32} contract of Section~\ref{subsec:threat}.
Hardware TF32 is disabled on every run; dual-endpoint precision canaries verify strictly zero output shift under sub-half-ULP input perturbations and strictly positive super-ULP responses (with all outputs finite throughout extraction); and every oracle batch is committed to a SHA-256 query ledger reconciling exact per-stage token counts.
Offline extraction uses purely analytical double-precision linear algebra without automatic differentiation, first-order optimizers, explicit matrix inversions, or ground-truth weight reads.
All natural-language evaluations are performed strictly post-hoc on a standalone saved surrogate checkpoint against unseen WikiText-2~\cite{merity2017pointer} sequences (constructing $X_0$ from the target's public input embedding table, since discrete \texttt{embed\_in} lies outside the continuous post-embedding interface of Section~\ref{subsec:threat}): 64-token non-overlapping real-token slices (\RealTok-64, 2,048 tokens offset past validation and test slices), 128-token WikiText-2 validation and test sets (5,120 tokens each), and full 2,048-token WikiText-2 validation and test sets (8,192 tokens each).

\subsection{Complete Native-FP32 Extraction and 7-Step Deterministic Ablation}
\label{sec:exp_fp32}

Table~\ref{tab:fp32_progression} reports our 7-step progressive native-\texttt{FP32} ablation on unmodified \texttt{Pythia-14M}, tracing online query tokens, pure extraction runtime (in minutes), worst-case full-$d$ attention value-output error $\max_h \| \widehat{M}_{\OV,h} - M_{\OV,h}\|_\infty$, FFN structural completeness and layer accuracy, and unseen language-modeling Top-1 agreement across \RealTok-64, WikiText-2 128-token test, and full 2,048-token WikiText-2 test.

\begin{table}[t]
\centering
\caption{Seven-step progressive deterministic native-\texttt{FP32} ablation on unmodified \texttt{EleutherAI/pythia-14m} (runtimes report pure extraction minutes; each row cumulatively adds the named mechanism).}
\label{tab:fp32_progression}
\scriptsize
\setlength{\tabcolsep}{2.2pt}
\begin{tabular}{@{}lrrrrrrr@{}}
\toprule
\textbf{Cumulative Configuration} & \textbf{Tokens} & \textbf{Min} & $\max_h M_{\OV}$ $L_\infty$ & \textbf{FFN (Lyr)} & \textbf{RT-64} & \textbf{WT-128} & \textbf{WT-2k} \\
\midrule
Base (Incomplete FFN) & \ProgBTok{} & \ProgBExtMin{} & $\ProgBMovMax$ & \ProgBFfnMatched{} (\ProgBFfnLayerAcc{}) & \ProgBRTTopOne{} & \ProgBWTCXTstTopOne{} & \ProgBWTTstTopOne{} \\
+ Exact Zero-Ghost FFN & \ProgCTok{} & \ProgCExtMin{} & $\ProgCMovMax$ & \ProgCFfnMatched{} (\ProgCFfnLayerAcc{}) & \ProgCRTTopOne{} & \ProgCWTCXTstTopOne{} & \ProgCWTTstTopOne{} \\
+ Query Compr.\ (No Lie) & \ProgDTok{} & \ProgDExtMin{} & $\ProgDMovMax$ & \ProgDFfnMatched{} (\ProgDFfnLayerAcc{}) & \ProgDRTTopOne{} & \ProgDWTCXTstTopOne{} & \ProgDWTTstTopOne{} \\
+ Long-Lag RoPE ($\le\!1024$) & \ProgETok{} & \ProgEExtMin{} & $\ProgEMovMax$ & \ProgEFfnMatched{} (\ProgEFfnLayerAcc{}) & \ProgERTTopOne{} & \ProgEWTCXTstTopOne{} & \ProgEWTTstTopOne{} \\
+ Warm Inv-MSE \& BLUE & \ProgFTok{} & \ProgFExtMin{} & $\ProgFMovMax$ & \ProgFFfnMatched{} (\ProgFFfnLayerAcc{}) & \ProgFRTTopOne{} & \ProgFWTCXTstTopOne{} & \ProgFWTTstTopOne{} \\
+ Schur-Lie \& VJP Diag. & \ProgGTok{} & \ProgGExtMin{} & $\ProgGMovMax$ & \ProgGFfnMatched{} (\ProgGFfnLayerAcc{}) & \ProgGRTTopOne{} & \ProgGWTCXTstTopOne{} & \ProgGWTTstTopOne{} \\
\textbf{+ 32-Row Gauge Balance} & \textbf{\DetTokTotal{}} & \textbf{\DetExtMin{}} & \textbf{$\DetMovLinfMax$} & \textbf{\DetFfnMatched{} (\DetFfnLayerAcc{})} & \textbf{\DetRTTopOne{}} & \textbf{\DetWTCXTstTopOne{}} & \textbf{\DetWTTstTopOne{}} \\
\bottomrule
\end{tabular}
\end{table}

Every deterministic operator contributes a clean, measurable leap along this trajectory.
First, moving from the baseline configuration (\ProgBFfnMatched{} FFN units, \ProgBFfnLayerAcc{} layer accuracy) to exact zero-ghost FFN recovery and DC-mean-compensated layer verification (\ProgCFfnMatched/\DetFfnExpected{}, \ProgCFfnLayerAcc{}) raises \RealTok-64 Top-1 from \ProgBRTTopOne{} to \ProgCRTTopOne{} and full-context 2,048-token Top-1 from \ProgBWTTstTopOne{} to \ProgCWTTstTopOne{}, directly confirming the structural completeness cliff diagnosed in Section~\ref{subsec:failures}.
Second, activating query compression---overlapping dual-half gluing ($t_s^\star = 2^{-5}$), shared-$[Y]$ single-token recycling, and cached single-frame hollow-Gram tail TPI---cuts total tokens by $2.72\times$ (\ProgCTok{} $\to$ \ProgDTok{}) while halving worst-case $M_{\OV}$ $L_\infty$ error ($\ProgCMovMax \to \ProgDMovMax$).
Third, cumulatively adding multi-position long-lag RoPE probing up to $\Delta = 1{,}024$, warm-started alternating inverse-MSE $Q/K$ and BLUE $M_{\OV}$ updates, 440-dimensional Schur-quotient Lie-$\mathrm{GL}(32)$ closure with unbiased output-space VJP diagonal curvature, and exact 32-row gauge balancing lifts full-2,048-token WikiText-2 test Top-1 monotonically from \ProgDWTTstTopOne{} $\to$ \ProgEWTTstTopOne{} $\to$ \ProgFWTTstTopOne{} $\to$ \ProgGWTTstTopOne{} $\to$ \DetWTTstTopOne{} (\DetWTValTopOne{} validation) while reducing worst-case full-$d$ $M_{\OV}$ $L_\infty$ error to $\DetMovLinfMax$ (median $\DetMovLinfMed$, median cosine $\DetMovCosMed$, minimum cosine $\DetMovCosMin$) in \DetTokTotal{} tokens and \DetExtMin{} minutes of extraction.
Note the modest trade-off in the final gauge-balancing step: adding exact 32-row balancing and three-block preconditioner floors cuts worst-case $M_{\OV}$ $L_\infty$ error nearly twofold ($\ProgGMovMax \to \DetMovLinfMax$), halves full-context KL divergence, and improves \texttt{WT-128} (\ProgGWTCXTstTopOne{} $\to$ \DetWTCXTstTopOne{}) and \texttt{WT-2048} test (\ProgGWTTstTopOne{} $\to$ \DetWTTstTopOne{}), while shifting \RealTok-64 slightly from \ProgGRTTopOne{} to \DetRTTopOne{} (still at \DetRTTopFive{} Top-5 and \DetRTPplDrift{} perplexity drift).

Simultaneously, Stage~0 recovers the $50{,}304 \times 128$ outer output head to $\DetWlmRel$ relative weight error ($\DetBlmRel$ bias error), Stage~2 locks all \DetFfnMatched/\DetFfnExpected{} exact-GELU neurons with zero ghosts (median weight relative error $\DetWRelMed$, median output error $\DetARelMed$, median cosine $\DetWCosMed$), and Stage~3 drives identifiable centered layer-bias error $c_{\ell,p}$ down to $\DetCBlockPRel$ (full-$d$ error $\DetCBlockFullRel$, sitting near the $8.09\times 10^{-3}$ five-dimensional Pre-LN mean-bias gauge floor of Proposition~\ref{prop:gauge}).
Complete per-stage token diagnostics, the extended progression table (including $c_{\ell,p}$ and validation splits), and the 24-head per-head $M_{\OV}$ $L_\infty$ and L0--L5 FFN breakdown appear in Appendix Tables~\ref{tab:app_stage_tokens}--\ref{tab:app_per_layer_fp32}.

\begin{figure}[t]
\centering
\includegraphics[width=\linewidth]{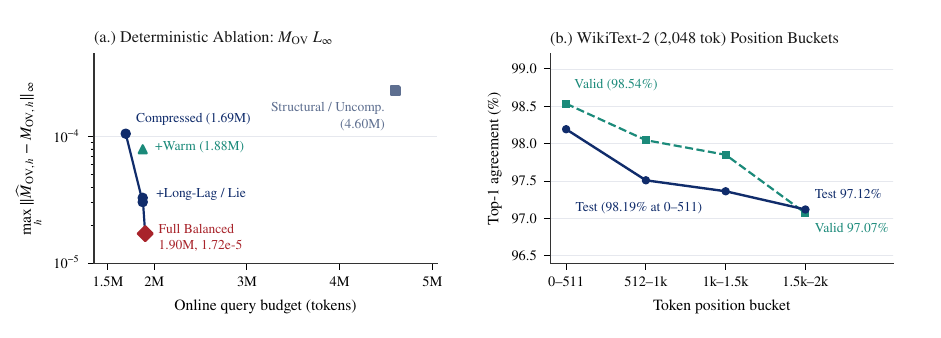}
\caption{Deterministic native-\texttt{FP32} ablation frontier and full-context fidelity on \texttt{Pythia-14M}. Panel~(a) maps online query tokens against worst-case full-$d$ $M_{\OV}$ $L_\infty$ error across all seven progressive deterministic configurations. Panel~(b) plots Top-1 agreement across the four 512-token position buckets of 2,048-token WikiText-2 on both Test and Validation splits.}
\label{fig:fp32_progression}
\end{figure}

Figure~\ref{fig:fp32_progression} visualizes both the ablation Pareto frontier and long-context stability.
In panel~(a), compressing queries from $4.60\text{M}$ down to $1.69\text{M}\text{--}1.90\text{M}$ tokens and progressively activating long-lag rotary sensing, Schur-quotient Lie-$\mathrm{GL}(32)$ updates, and 32-row gauge balancing drives worst-case $M_{\OV}$ $L_\infty$ error down by more than an order of magnitude ($\ProgBMovMax \to \DetMovLinfMax$).
In panel~(b), Top-1 agreement remains smooth across the entire 2,048-token context window, decaying gently from \DetWTTstPosATopOne{} (test) / \DetWTValPosATopOne{} (valid) in the opening 512 tokens to \DetWTTstPosDTopOne{} (test) / \DetWTValPosDTopOne{} (valid) in the far tail $1{,}536\text{--}2{,}047$.

\subsection{Natural-Language Corpus Fidelity Across Context Positions}
\label{sec:exp_nl}

Table~\ref{tab:wt2_buckets} details unseen post-hoc natural-language agreement across all four 512-token position buckets of 2,048-token WikiText-2 alongside the full 2,048-token test summary, 128-token WikiText-2 test, and non-overlapping 64-token \RealTok-64 slices.

\begin{table}[t]
\centering
\caption{Unseen natural-language fidelity of the final deterministic native-\texttt{FP32} \texttt{Pythia-14M} surrogate across 2,048-token WikiText-2 position buckets, 128-token WikiText-2, and 64-token \RealTok{} slices.}
\label{tab:wt2_buckets}
\scriptsize
\setlength{\tabcolsep}{4.0pt}
\begin{tabular}{@{}lrrrrrr@{}}
\toprule
\textbf{Evaluation Split / Bucket} & \textbf{Test Top-1} & \textbf{Valid Top-1} & \textbf{Test Top-5} & \textbf{Test KL} & \textbf{Test $X_6$ Rel.} & \textbf{Test $\Delta$PPL} \\
\midrule
WT2-2048, pos $0\text{--}511$ & \DetWTTstPosATopOne{} & \DetWTValPosATopOne{} & \DetWTTstPosATopFive{} & $\DetWTTstPosAKL$ & $\DetWTTstPosAXSRel$ & \DetWTTstPosADrift{} \\
WT2-2048, pos $512\text{--}1{,}023$ & \DetWTTstPosBTopOne{} & \DetWTValPosBTopOne{} & \DetWTTstPosBTopFive{} & $\DetWTTstPosBKL$ & $\DetWTTstPosBXSRel$ & \DetWTTstPosBDrift{} \\
WT2-2048, pos $1{,}024\text{--}1{,}535$ & \DetWTTstPosCTopOne{} & \DetWTValPosCTopOne{} & \DetWTTstPosCTopFive{} & $\DetWTTstPosCKL$ & $\DetWTTstPosCXSRel$ & \DetWTTstPosCDrift{} \\
WT2-2048, pos $1{,}536\text{--}2{,}047$ & \textbf{\DetWTTstPosDTopOne{}} & \textbf{\DetWTValPosDTopOne{}} & \textbf{\DetWTTstPosDTopFive{}} & $\DetWTTstPosDKL$ & $\DetWTTstPosDXSRel$ & \DetWTTstPosDDrift{} \\
\midrule
\textbf{WT2-2048 (Full Context)} & \textbf{\DetWTTstTopOne{}} & \textbf{\DetWTValTopOne{}} & \textbf{\DetWTTstTopFive{}} & $\DetWTTstKL$ & $\DetWTTstXSRel$ & \DetWTTstDrift{} \\
\textbf{WT2-128} & \textbf{\DetWTCXTstTopOne{}} & \textbf{\DetWTCXValTopOne{}} & \textbf{\DetWTCXTstTopFive{}} & $\DetWTCXTstKL$ & $\DetWTCXTstXSRel$ & \DetWTCXTstDrift{} \\
\textbf{\RealTok-64 (Test Offset)} & \textbf{\DetRTTopOne{}} & --- & \textbf{\DetRTTopFive{}} & $\DetRTKL$ & $\DetRTXSRel$ & \DetRTPplDrift{} \\
\bottomrule
\end{tabular}
\end{table}

Across all 8,192 unseen tokens of the full 2,048-token WikiText-2 test split, our deterministic surrogate achieves \DetWTTstTopOne{} Top-1 agreement, \DetWTTstTopFive{} Top-5 agreement (zero Top-5 misses across all four position buckets), $\DetWTTstKL$ KL divergence, $\DetWTTstXSRel$ final-hidden-state relative error, and \DetWTTstDrift{} perplexity drift (surrogate perplexity $\DetWTTstPplSurr$ vs.\ victim $\DetWTTstPplVic$; validation $\DetWTValPplSurr$ vs.\ $\DetWTValPplVic$, \DetWTValDrift{} drift, \DetWTValTopFive{} Top-5).
On 128-token WikiText-2 test and 64-token \RealTok{}, Top-1 rises to \DetWTCXTstTopOne{} and \DetRTTopOne{} with \DetRTTopFive{} Top-5 and perplexity drift as low as \DetRTPplDrift{} ($\DetRTPplSurr$ vs.\ $\DetRTPplVic$).
The remaining subtle gap between short-context ($99.1\%$) and full-2,048-token ($97.6\%$) agreement stems from residual multi-token $T \ge 2$ rotary coupling in the final layer-bias solve ($c_{\ell,p} = \DetCBlockPRel$); restricting the bias closure strictly to $T = 1$ via Theorem~\ref{thm:bias_layer}(2) is a direct avenue to tighten this residual further.

\subsection{Cross-Architecture Native-FP32 Generalization}
\label{sec:exp_cross_arch}

Table~\ref{tab:cross_arch_fp32} summarizes our blind-audited native-\texttt{FP32} GPU module evaluations across four modern architectural regimes beyond \texttt{Pythia-14M}: synthetic 7:1 grouped-query attention, pathological SwiGLU feed-forward blocks, real \texttt{Pythia-70M} Layer~2 (which hosts a dominant outlier neuron with $\PythiaSeventyOutlierDR\times$ local Hessian dynamic range), and real \texttt{Qwen2.5-0.5B} (both full-$d{=}896$ Layer-0 14:2 GQA and Layer-9 channel~490 with a $\QwenSingRatio\times$ singular RMSNorm scale ratio).

\begin{table}[t]
\centering
\caption{Blind-audited native-\texttt{FP32} cross-architecture GPU verification across GQA, SwiGLU, \texttt{Pythia-70M}, and \texttt{Qwen2.5-0.5B}.}
\label{tab:cross_arch_fp32}
\scriptsize
\setlength{\tabcolsep}{4.0pt}
\begin{tabularx}{\linewidth}{@{}lllX@{}}
\toprule
\textbf{Target Architecture / Regime} & \textbf{Metric} & \textbf{Native \texttt{FP32}} & \textbf{Structural Integrity \& Verification} \\
\midrule
7:1 GQA ($d{=}112, H_q{=}14, H_{kv}{=}2$) & Med.\ $M_{\OV}$ rel. & \GqaFPThreeTwoErr{} & 13 active + 1 sink head isolated; audit passed \\
Pathological SwiGLU ($d{=}64$) & Med.\ weak rel. & $\SwiFPThreeTwoErr$ & 100\% gate/up swap \& sign accuracy; all finite \\
Real \texttt{Pythia-70M} L2 ($\PythiaSeventyOutlierDR\times$ out.) & Outlier / Med.\ $w$ & \PythiaSeventyOutlierFP{} / \PythiaSeventyMedWFP{} & 8/8 target units matched; no false pruning \\
Real \texttt{Qwen2.5-0.5B} L0 ($d{=}896$ GQA) & Med.\ $M_{\OV}$ rel. & \QwenGqaFPThreeTwoErr{} & 13/14 active heads isolated on single GPU \\
Real \texttt{Qwen2.5-0.5B} L9 ($\QwenSingRatio\times$ sing.) & Good-subsp.\ err. & $\QwenSingFPThreeTwoErr$ & All finite; singular channel isolated cleanly \\
\bottomrule
\end{tabularx}
\end{table}

All five native-\texttt{FP32} targets satisfy our precision-canary and zero-leakage checks with zero numerical failures: Cai--Zhang shared-$V$ stacking~\cite{cai2018rate} recovers 7:1 GQA to \GqaFPThreeTwoErr{} and full-$d{=}896$ \texttt{Qwen2.5-0.5B} Layer-0 GQA to \QwenGqaFPThreeTwoErr{}; zero-truncation 4-point polarization recovers pathological SwiGLU to $\SwiFPThreeTwoErr$ with $100\%$ gate/up swap and sign accuracy; two-sided nullspace polarization extracts the $401.2\times$ \texttt{Pythia-70M} Layer-2 outlier to \PythiaSeventyOutlierFP{} (median weak-neuron error \PythiaSeventyMedWFP{}); and the SVD spectral-gap guard isolates the $199{,}171\times$ singular RMSNorm channel in \texttt{Qwen2.5-0.5B} Layer~9 while preserving $\QwenSingFPThreeTwoErr$ good-subspace precision.

\section{Further Analysis and Fundamental Limits}
\label{sec:deep_analysis}

Moving beyond point benchmarks, we establish three general analytical foundations for native-\texttt{FP32} Transformer cryptanalysis: (i) the native-\texttt{FP32} residual rounding floor and quadratic two-sided nullspace outlier bound; (ii) exact finite-horizon Fisher--Cram\'er--Rao and Le Cam minimax lower bounds for ultra-slow rotary embeddings together with our $\Delta = 1{,}024$ harmonic conditioning escape; and (iii) the seven-dimensional intrinsic weight pathology gap between real pretrained models and matched random initializations.

\subsection{Native-FP32 Rounding Floor and Quadratic Nullspace Outlier Bounds}
\label{subsec:deep_fp32_laws}

Every continuous-input query to a native-\texttt{FP32} Pre-LN Transformer adds the bounded layer response onto the residual stream under IEEE-754 round-to-nearest-even (RNE) arithmetic~\cite{ieee754_2019} with unit roundoff $u_{32} = 2^{-24}$.
The following lemma quantifies both the irreducible dense residual floor and why two-sided nullspace polarization neutralizes extreme pretrained outlier neurons quadratically.

\begin{lemma}[Native-\texttt{FP32} Residual Rounding Floor and Quadratic Nullspace Tolerance]
\label{lem:fp32_floor_outlier}
Consider native-\texttt{FP32} oracle queries with unit roundoff $u_{32} = 2^{-24}$ and hidden dimension $d$:
\begin{enumerate}
  \item \emph{Gaussian residual rounding floor and Haar dithering:} For dense unit-RMS Gaussian inputs $x_i \sim \mathcal{N}(0, 1)$, subtracting $x$ from $\fl_{32}(x + \delta)$ injects per-query residual rounding error with RMS $\sigma_{\mathrm{res}} \approx 0.425\,u_{32}\sqrt{d}$.
  Naive query repetition gives zero variance decay due to deterministic RNE rounding, whereas averaging across $K$ orthogonal Haar frames decorrelates the rounding phase and restores $O(u_{32}/\sqrt{K})$ variance decay down to the second-order RNE bias floor $O(u_{32}^2)$.
  \item \emph{Quadratic two-sided nullspace outlier tolerance:} Suppose an outlier FFN neuron has norm ratio $\rho = \|w_{\mathrm{out}}\|_2 / \|w_{\mathrm{weak}}\|_2 \gg 1$.
  Restricting both arms $(e, y)$ of the 4-point polarization operator~\eqref{eq:polarization_op} to the orthogonal complement $\mathcal{N}_{\mathrm{null}} \perp w_{\mathrm{out}}$ reduces the quantized outlier pre-activation to $O(u_{32}\|w_{\mathrm{out}}\|_2)$; because~\eqref{eq:polarization_op} cancels constant and linear terms identically, the leading outlier rounding leakage scales quadratically as $O(u_{32}^2 \rho^2)$ rather than $O(u_{32}\rho)$, expanding maximum tolerable dynamic range from $\rho^* = O(u_{32}^{-1/2})$ to $\rho_{\text{2-sided}}^* = O(u_{32}^{-1})$ (App.~\ref{app:rope_proof}).
\end{enumerate}
\end{lemma}

Lemma~\ref{lem:fp32_floor_outlier} explains why two-sided nullspace polarization cleanly extracts weak neurons even behind $401.2\times$ outliers on \texttt{Pythia-70M} (Table~\ref{tab:cross_arch_fp32}) without requiring extended-precision target arithmetic.

\subsection{Ultra-Slow RoPE Conditioning and Long-Lag Harmonic Escape}
\label{subsec:deep_rope}

We now state the exact finite-horizon minimax theorem grounding the Three-Tier Canonical $L_\infty$ Taxonomy introduced in Section~\ref{subsec:gauge}.
For any attention head $h$ with rotary frequencies $\Theta = (\theta_0 > \dots > \theta_{B-1} = \theta_{\min} > 0)$ probed over causal lags $\Delta \in \{0, \dots, N-1\}$, define the \emph{dimensionless horizon phase} $\Phi_{\min}(N) := \theta_{\min}(N-1)$.

\begin{theorem}[Finite-Horizon Ultra-Slow RoPE Near-Unidentifiability and Minimax Lower Bounds]
\label{thm:ultraslow_rope}
Let $\Psi_{\mathrm{unif}} \in \R^{N \times 3}$ have rows $N^{-1/2}[1,\allowbreak \cos(\theta_{\min}\Delta),\allowbreak \sin(\theta_{\min}\Delta)]$ and $\Psi_{bk} \in \R^{N \times 2}$ have rows $N^{-1/2}[\cos(\theta_{\min}\Delta)-1,\allowbreak \sin(\theta_{\min}\Delta)]$ ($\Delta = 0, \dots, N-1$).
As $\Phi := \Phi_{\min}(N) \to 0^+$ with $N \gg 1$:
\begin{enumerate}
  \item \emph{Exact asymptotic singular values and near-gauge direction:}
  \begin{align*}
    \sigma_1(\Psi_{\mathrm{unif}}) &= \sqrt{2} + O(\Phi^2), &
    \sigma_2(\Psi_{\mathrm{unif}}) &= \frac{\Phi}{2\sqrt{3}} + O(\Phi^3), \\
    \sigma_{\min}(\Psi_{\mathrm{unif}}) &= \frac{\Phi^2}{12\sqrt{10}} + O(\Phi^4), &
    \sigma_1(\Psi_{bk}) &= \frac{\Phi}{\sqrt{3}} + O(\Phi^3), \\
    \sigma_{\min}(\Psi_{bk}) &= \frac{\Phi^2}{8\sqrt{5}} + O(\Phi^4),
  \end{align*}
  so $\kappa(\Psi_{\mathrm{unif}}) = \frac{24\sqrt{5}}{\Phi^2} + O(1)$.
  The smallest right singular vector $v_3 = \frac{1}{\sqrt{2}}(1+O(\Phi^2),\allowbreak -1+O(\Phi^2),\allowbreak -\frac{\Phi}{2}+O(\Phi^3))^\T$ aligns with the exact finite-horizon near-gauge direction $v_{\mathrm{gauge}} = \frac{1}{\sqrt{2}}(1, -1, 0)^\T$ ($\cos(\angle(v_3, v_{\mathrm{gauge}})) = 1 - \frac{\Phi^2}{16} + O(\Phi^4)$), corresponding to $(N_{\stat}{+}\Delta_{\mathrm{g}}, C_{\min}{-}\Delta_{\mathrm{g}})$.
  \item \emph{Fisher--Cram\'er--Rao and Le Cam minimax lower bounds:} Under effective per-lag Gaussian online noise $\mathcal{N}(0, \sigma_{\mathrm{eff}}^2 I_N)$, every unbiased estimator satisfies ($\mathrm{Corr}(\hat{N}_{\stat}, \hat{C}_{\min}) = -1 + O(\Phi^4)$):
  \begin{align*}
    \sqrt{\mathrm{Var}(\hat{N}_{\stat})},\, \sqrt{\mathrm{Var}(\hat{C}_{\min})} &\ge \frac{12\sqrt{5}\,\sigma_{\mathrm{eff}}}{\sqrt{N}\,\Phi^2}\bigl(1 + O(\Phi^2)\bigr), \\
    \sqrt{\mathrm{Var}(\hat{S}_{\min})} &\ge \frac{8\sqrt{3}\,\sigma_{\mathrm{eff}}}{\sqrt{N}\,\Phi}\bigl(1 + O(\Phi^2)\bigr), \\
    \sqrt{\mathrm{Var}(\hat{\beta}_{C,\min})} &\ge \frac{8\sqrt{5}\,\sigma_{\mathrm{eff}}}{\sqrt{N}\,\Phi^2}\bigl(1 + O(\Phi^2)\bigr), \\
    \sqrt{\mathrm{Var}(\hat{\beta}_{S,\min})} &\ge \frac{4\sqrt{3}\,\sigma_{\mathrm{eff}}}{\sqrt{N}\,\Phi}\bigl(1 + O(\Phi^2)\bigr).
  \end{align*}
  Without assuming unbiasedness, Le Cam's two-point method along $\theta_\pm = \theta_0 \pm \delta v_3$ (and $v_{bk,2}$) yields
  \[
    \inf_{\hat{\theta}} \sup_{\theta} \E\bigl[\max(\|\hat{N}_{\stat}-N_{\stat}\|_\infty, \|\hat{C}_{\min}-C_{\min}\|_\infty)\bigr] \ge \frac{3\sqrt{5}\,\sigma_{\mathrm{eff}}}{2\sqrt{N}\,\Phi^2}\bigl(1+O(\Phi^2)\bigr)
  \]
  and $\inf_{\hat{\theta}} \sup_{\theta} \E[\|\hat{\beta}_{C,\min}-\beta_{C,\min}\|_\infty] \ge \frac{\sqrt{5}\,\sigma_{\mathrm{eff}}}{\sqrt{N}\,\Phi^2}(1+O(\Phi^2))$, whereas on the identical worst-case perturbation, every operational lag score error $|\hat{M}_\Delta - M_\Delta|$ and $|\hat{b}_{k,\Delta} - b_{k,\Delta}|$ for $\Delta \le N-1$ cancels by $\Theta(\Phi^{-2})$ down to $O(\sigma_{\mathrm{eff}}/\sqrt{N})$.
  \item \emph{Causal softmax dilution and multi-copy escape:} Under single-copy causal attention, lag-$\Delta$ sensitivity decays as $(1+\Delta)^{-1}$, weighting Fisher contributions by $(1+\Delta)^{-2}$.
  Relative to uniform weights, causal dilution degrades the $C_{\min}$ CRLB by $\frac{N}{\sqrt{15}} = \Theta(N)$ under equal-per-lag-noise Fisher information, and by $\frac{\pi}{\sqrt{90}}\sqrt{N} = \Theta(\sqrt{N})$ under probability-normalized weights.
  Multi-copy balanced long-lag probing (Theorem~\ref{thm:multicopy_vandermonde}) removes this causal penalty, while extending the horizon from $\Delta_{\max} = 128$ ($\Phi_{\min} = 0.128$) to $\Delta_{\max} = 1{,}024$ ($\Phi_{\min} = 1.024$) collapses the 8-column harmonic Vandermonde condition number $36{,}918\times$ from $1.81\times 10^6$ to $49.12$ (App.~\ref{app:rope_proof}).
\end{enumerate}
\end{theorem}

The complete $L^2[0,1]$ projection and Schur-complement proof (including the exact $O(N^2\ln^2 N)$ causal remainder) is given in Appendix~\ref{app:rope_proof}.
Numerical checks at $\Phi \in \{0.05, 0.1, 0.2, 0.5\}$ confirm exact-to-asymptotic ratios of $1.0394, 1.0199, 1.0101$, and $1.0047$ for $\sigma_{\min}(\Psi_{\mathrm{unif}})/(\Phi^2/(12\sqrt{10}))$, and $1.0146, 1.0072, 1.0028$, and $0.9958$ for $\sigma_{\min}(\Psi_{bk})/(\Phi^2/(8\sqrt{5}))$, with $\mathrm{Corr}(\hat{N}_{\stat}, \hat{C}_{\min}) = -0.9999997$ at $\Phi = 0.1$.

\begin{proposition}[Impossibility of Silent Ultra-Slow Deletion or Static Substitution]
\label{prop:silent_deletion}
Although $(N_{\stat}, C_{\min}, S_{\min}, \beta_{C,\min}, \beta_{S,\min})$ incur $\Omega(\Phi_{\min}^{-2})$ elementary conditioning whenever $\Phi_{\min}(N) \lesssim 1$, neither silently deleting the slowest rotary plane ($C_{\min} = S_{\min} = \beta_{C,\min} = \beta_{S,\min} = 0$) nor replacing it with a static $\theta_{\min} \leftarrow 0$ approximation preserves functional equivalence: deleting plane $B{-}1$ introduces $O(\|C_{\min}\|)$ error immediately at $\Delta = 0$, while freezing $\theta_{\min} \leftarrow 0$ causes $O((\|S_{\min}\|+\|\beta_{S,\min}\|)\theta_{\min}\Delta)$ drift that becomes $O(1)$ within standard context lengths.
\end{proposition}

On the exact ground-truth \texttt{EleutherAI/\allowbreak pythia-14m} weights, silently deleting plane $\nu = 3$ or freezing $\theta_3 \leftarrow 0$ collapses 128-token \RealTok{} Top-1 agreement from $100.0\%$ to $42.58\%$ (delete) / $76.95\%$ (static) and full-context 2,048-token WikiText-2 Top-1 to $23.33\%$ (static), confirming that the slowest rotary plane is functionally indispensable and grounding our Three-Tier Canonical $L_\infty$ Taxonomy (Section~\ref{subsec:gauge}).
Table~\ref{tab:rope_cross_arch} quantifies the cross-architecture universality of Theorem~\ref{thm:ultraslow_rope} from fast synthetic RoPE through \texttt{Pythia-14M}, \texttt{Pythia-70M}, and modern 4k/32k checkpoints.

\begin{table}[t]
\centering
\caption{Cross-architecture universality of Theorem~\ref{thm:ultraslow_rope}: exact SVD-computed $\sqrt{N}$-normalized Gram factors $\sqrt{(G^{-1})_{ii}}$ (the physical standard-deviation lower bound is $(\sigma_{\mathrm{eff}}/\sqrt{N})\cdot\text{factor}$) across uniform, equal-noise causal ($\Theta(N)$), and probability-normalized ($\Theta(\sqrt{N})$) regimes.}
\label{tab:rope_cross_arch}
\scriptsize
\setlength{\tabcolsep}{1.5pt}
\begin{tabular}{@{}lccccccl@{}}
\toprule
\textbf{Architecture ($N$)} & $\theta_{\min}$ & $\Phi_{\min}$ & $\kappa(\Psi_{\mathrm{unif}})$ & \textbf{Unif.\ $C$/$\beta_C$} & \textbf{Eq-Noise (Gain)} & \textbf{Prob-Norm (Gain)} & \textbf{Regime} \\
\midrule
24L Synth.\ (32) & $0.2$ & 6.200 & 1.43 & $1.40 / 0.82$ & $13.78$ ($9.83\times$) & $3.10$ ($2.21\times$) & None \\
\texttt{Rand-Fast} (1k) & $0.125$ & 127.9 & 1.42 & $1.42 / 0.82$ & $85.98$ ($60.7\times$) & $3.44$ ($2.43\times$) & None \\
\texttt{Pythia-14M} (256) & $10^{-3}$ & 0.255 & 817.6 & $406.6 / 273.4$ & $2.91{\times}10^{4}$ ($71.5\times$) & $2{,}328$ ($5.72\times$) & Severe \\
\texttt{Pythia-14M} (1k) & $10^{-3}$ & 1.023 & 49.97 & $22.80 / 16.24$ & $6{,}902$ ($303\times$) & $276.5$ ($12.1\times$) & Bord. \\
\texttt{Pythia-14M} (2k) & $10^{-3}$ & 2.047 & 11.76 & $3.93 / 3.49$ & $3{,}395$ ($864\times$) & $96.21$ ($24.5\times$) & Mild \\
\texttt{Pythia-70M} (2k) & $3.16{\times}10^{-4}$ & 0.647 & 126.7 & $61.13 / 41.83$ & $3.43{\times}10^{4}$ ($561\times$) & $972.2$ ($15.9\times$) & Severe \\
\texttt{Llama3/Qwen} (4k) & $10^{-6}$ & 0.0041 & $3.20{\times}10^{6}$ & $1.60{\times}10^{6}/1.07{\times}10^{6}$ & $1.71{\times}10^{9}$ ($1069\times$) & $3.43{\times}10^{7}$ ($21.4\times$) & Extreme \\
\texttt{Llama3/Qwen} (32k) & $10^{-6}$ & 0.0328 & $5.00{\times}10^{4}$ & $2.50{\times}10^{4}/1.67{\times}10^{4}$ & $2.12{\times}10^{8}$ ($8481\times$) & $1.50{\times}10^{6}$ ($60.1\times$) & Extreme \\
\bottomrule
\end{tabular}
\par\smallskip\raggedright\tiny Columns report uniform-weight Cram\'er--Rao factors for $C_{\min}$ and $\beta_{C,\min}$ (Unif.\ $C$/$\beta_C$), the $C_{\min}$ factor under equal-per-lag-noise causal dilution (Eq-Noise) and probability-normalized causal weights (Prob-Norm) with parenthetical degradation relative to uniform probing, and the resulting near-unidentifiability severity (Regime; Bord.\ = borderline).
\end{table}

\begin{figure}[t]
\centering
\includegraphics[width=\linewidth]{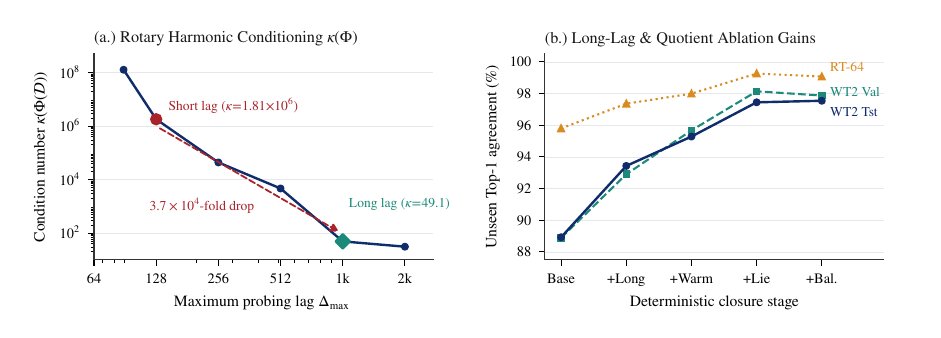}
\caption{Harmonic Vandermonde conditioning cliff and empirical long-lag closure gains in native \texttt{FP32}. Panel~(a) plots exact $\kappa(\Phi(\mathcal{D}))$ along our nested Fibonacci--dyadic lag schedule ($\mathcal{D}_{\mathrm{short}} = \{2,3,5,8,13,21,34,55,89,128\}$ extended by $\{256, 512, 1{,}024, 2{,}048\}$) for $\Theta = (1, 10^{-1}, 10^{-2}, 10^{-3})$, quantifying the $3.7\times 10^4$-fold conditioning collapse between $\Delta_{\max}=128$ and $\Delta_{\max}=1{,}024$. Panel~(b) tracks the resulting unseen Top-1 gains on \RealTok-64 and 2,048-token WikiText-2 across our compressed deterministic closure stages.}
\label{fig:rope_conditioning}
\end{figure}

Figure~\ref{fig:rope_conditioning} links this analytical conditioning law directly to our native-\texttt{FP32} empirical gains.
In panel~(a), extending maximum probing lag from $\Delta_{\max} = 128$ to $1{,}024$ collapses $\kappa(\Phi(\mathcal{D}))$ across nearly five orders of magnitude into the well-conditioned $\kappa \approx 49$ regime.
In panel~(b), unlocking long-lag multi-position rotary sensing, warm inverse-MSE updates, Schur-quotient Lie-$\mathrm{GL}(32)$ closure, and 32-row gauge balancing lifts full-context 2,048-token Top-1 smoothly from \ProgDWTTstTopOne{} to \DetWTTstTopOne{} (test) and \ProgDWTValTopOne{} to \DetWTValTopOne{} (validation) while keeping \RealTok-64 above $99\%$.

\subsection{Intrinsic Pretrained Weight Pathologies vs.\ Matched Random Controls}
\label{subsec:deep_weights}

To separate intrinsic properties of gradient-trained language-model weights from algorithm-specific behavior, Table~\ref{tab:rq3_7d_intrinsic} profiles seven algorithm-independent geometric dimensions across unmodified \texttt{Pythia-14M} and three isomorphic random controls of identical architecture ($1{,}179{,}067$ canonical parameters): matched-RMS random weights with Pythia's slow RoPE (\texttt{Rand-MatchedRMS}), matched-RMS random weights with fast RoPE base 16 (\texttt{Rand-FastRoPE}), and standard GPT-NeoX initialization ($\sigma = 0.02$, \texttt{Rand-StdInit}).

\begin{table}[t]
\centering
\caption{Seven-dimensional intrinsic weight pathology profile comparing unmodified \texttt{Pythia-14M} against three isomorphic random architectures of identical size ($1{,}179{,}067$ canonical parameters).}
\label{tab:rq3_7d_intrinsic}
\scriptsize
\setlength{\tabcolsep}{1.6pt}
\begin{tabular}{@{}lcccc@{}}
\toprule
\textbf{Intrinsic Geometric Dimension} & \textbf{\texttt{Pythia-14M}} & \textbf{\texttt{Rand-Matched}} & \textbf{\texttt{Rand-Fast}} & \textbf{\texttt{Rand-Std}} \\
\midrule
D1.\ Softmax logit-diff std (med/max) & $2.35$/\textbf{$10.79$} (L5H3) & $3.90$/$7.16$ & $4.20$/$7.24$ & $0.074$/$0.076$ \\
D2.\ $M_{\OV}$ $r_{99}$ min / max head $|\cos|$ & \textbf{17} (L2H2)/\textbf{0.848} & 30/0.019 & 30/0.019 & 30/0.022 \\
D3.\ Slow-RoPE $S_3$ $\sigma_1/\sigma_2$; $\|b_q\|/\|Q_p\|$ & \textbf{190.1}; \textbf{5.60} (L0H1) & 5.49; 2.82 & 5.49; 2.82 & 1.32; 0.20 \\
D4.\ FFN tail max/min; $b_{\eff}$ min & \textbf{$91.46\times$}; \textbf{$-2.404$} & $4.63\times$; $-0.801$ & $4.63\times$; $-0.801$ & $2.05\times$; $-0.073$ \\
D5.\ Canceling AP / opp.-in (units)$^\dagger$ & \textbf{18 (35)}/\textbf{19 (38)} & 0 (0)/0 (0) & 0 (0)/0 (0) & 0 (0)/0 (0) \\
D6.\ Cross-layer col.-span max/min & \textbf{$542.7\times$} & $8.31\times$ & $8.31\times$ & $2.08\times$ \\
D7.\ Low-scale LN pert.\ ($10^{-3}$, $0.02$)$^\ddagger$ & \textbf{$6.36{\times}10^{-2}$} ($5.85\times$) & $6.60{\times}10^{-3}$ ($3.61\times$) & $6.92{\times}10^{-3}$ ($3.68\times$) & $1.72{\times}10^{-3}$ ($16.7\times$) \\
\bottomrule
\end{tabular}
\par\smallskip\raggedright\tiny Metrics: D2 reports minimum $99\%$-energy rank $r_{99}$ of $M_{\OV,h}$ and maximum inter-head subspace cosine; D3 reports slowest-plane sine anisotropy $\sigma_1/\sigma_2$ of $S_3$ and query-bias-to-weight ratio $\|b_q\|/\|Q_p\|$; D4 reports FFN neuron-norm dynamic range and minimum effective bias $b_{\eff}$; D6 reports dynamic range of Stage-3 cross-layer ordering column norms. $^\dagger$Canceling anti-parallel pairs ($\mathrm{ov}\ge 0.75$: collinear inputs $|\cos_w|\approx 1$, opposing outputs $\cos_a\approx -1$, overlapping biases; all 18 pairs / 35 units in L3) and opposite-input pairs. $^\ddagger$Relative output shift under a $10^{-3}$ weight perturbation at low input scale $\sigma_x = 0.02$ (parentheses: amplification factor vs.\ unit input scale $\sigma_x = 1$).
\end{table}

Table~\ref{tab:rq3_7d_intrinsic} exposes why Gaussian random benchmarks underestimate real-model extraction difficulty along every structural axis: real pretraining collapses head effective ranks ($r_{99}=17$, pairwise head cosine $0.848$ vs.\ $0.019$), introduces $18$ canceling anti-parallel neuron pairs ($0$ in all random controls), stretches FFN dynamic range $20\times$ ($91.46\times$ vs.\ $4.63\times$), and amplifies cross-layer conditioning by $65\times$ ($542.7\times$ vs.\ $8.31\times$).
Scaling further to \texttt{Pythia-70M} and \texttt{Qwen2.5-0.5B} sharpens these same pathologies---raising local outlier dynamic range to $\PythiaSeventyOutlierDR\times$ in \texttt{Pythia-70M} Layer~2 and producing a $\QwenSingRatio\times$ singular RMSNorm channel in \texttt{Qwen2.5-0.5B} Layer~9---both of which our deterministic two-sided nullspace polarization and SVD spectral-gap guard neutralize cleanly in native \texttt{FP32} (Table~\ref{tab:cross_arch_fp32}).

\section{Discussion and Conclusion}
\label{sec:conclusion}

\subsection{Main Takeaways}
\label{sec:disc_takeaways}

Stepping back from individual algorithms and proofs, our study yields three broad lessons for cryptanalytic extraction of modern Transformers:
\begin{enumerate}
  \item \textbf{Standard 32-bit precision does not protect real pretrained Transformers against continuous-query extraction.}
  Earlier 64-to-128-bit requirements~\cite{lin2026multilayer,lin2026deep} reflected fragile high-order probing, extreme probe scales, and uneliminated continuous symmetries rather than a fundamental loss of identifiability in \texttt{FP32}.
  Once continuous parameter symmetries are removed analytically, complete deterministic recovery of a real pretrained model (\texttt{Pythia-14M}) becomes practical in standard 32-bit precision in under an hour on a single GPU.

  \item \textbf{Complete, error-free structural recovery is indispensable on real language models.}
  Because real token embeddings have small norms and pass through pre-layer normalization, omitting even a single weak feed-forward neuron severely degrades long-context text fidelity.
  Achieving exact component completeness with zero spurious units is therefore far more critical on pretrained checkpoints than on isotropic random benchmarks.

  \item \textbf{Pretrained weight geometry creates challenges that random-weight benchmarks hide.}
  Across real checkpoints from \texttt{Pythia-14M} up to \texttt{Pythia-70M} and \texttt{Qwen2.5-0.5B}, overlapping low-rank attention heads, near-canceling neuron pairs, extreme weight outliers, near-singular normalization channels, and ultra-slow rotary frequencies appear systematically.
  Realistic security-margin evaluation of model extraction must therefore test real gradient-trained models rather than relying solely on synthetic random initializations.
\end{enumerate}

\subsection{Limitations and Open Problems}
\label{sec:disc_limits}

Four concrete directions remain open for future work:
\begin{enumerate}
  \item \textbf{Single-Token Decoupled Bias Refinement.}
  In our end-to-end \texttt{Pythia-14M} run, the final layer-bias refinement still incorporates multi-token sequences, leaving a small residual bias error that explains the mild gap between short-context and full-2,048-token agreement.
  Restricting final bias refinement strictly to single-token queries---where causal attention is completely independent of query--key weights---is a direct avenue to narrow this gap further.

  \item \textbf{End-to-End Scaling to Wider Pretrained Models.}
  While we verified our native-\texttt{FP32} extraction primitives on real layers of \texttt{Pythia-70M} and \texttt{Qwen2.5-0.5B} (covering GQA, SwiGLU, extreme outliers, and near-singular normalization channels), scaling full end-to-end multi-layer refinement to much wider models motivates block-diagonal or layer-parallel solvers to keep offline memory bounded.

  \item \textbf{From Continuous Post-Embedding Queries to Discrete Token APIs.}
  Like prior multilayer residual-decoupling attacks~\cite{lin2026multilayer,lin2026deep}, our threat model queries continuous post-embedding vectors.
  Jointly recovering the discrete input embedding table and the internal Transformer layers from token-only prediction APIs remains an important open problem.

  \item \textbf{Extension Below 32-Bit Precision.}
  This work establishes complete deterministic extraction under standard 32-bit (\texttt{FP32}) inference.
  Understanding whether end-to-end deterministic recovery can extend into 16-bit formats---where much coarser rounding and tighter dynamic-range limits constrain probing---remains an open frontier.
\end{enumerate}

\subsection{Conclusion}
\label{sec:disc_conclusion}

We have presented a deterministic cryptanalytic framework for black-box parameter recovery of parallel-residual Transformers under standard 32-bit (\texttt{FP32}) inference.
By eliminating continuous parameter symmetries analytically rather than relying on high-precision finite differences or unconstrained search, our attack recovers the complete post-embedding \texttt{EleutherAI/\allowbreak pythia-14m} model---its 50,304-token output head, all \DetHeadsExt/\DetHeadsExp{} attention heads, and all \DetFfnMatched/\DetFfnExpected{} feed-forward neurons in their exact layers---using \DetTokTotal{} query tokens in \DetExtMin{} minutes on a single GPU.
On unseen natural text, the recovered surrogate reproduces the target model closely across both short contexts (\DetRTTopOne{} Top-1) and full 2,048-token WikiText-2 sequences (\DetWTTstTopOne{} test with \DetWTTstTopFive{} Top-5; \DetWTValTopOne{} validation with \DetWTValTopFive{} Top-5).
Together with our native-\texttt{FP32} module-level extensions to GQA, SwiGLU, \texttt{Pythia-70M}, and \texttt{Qwen2.5-0.5B} and our theoretical finite-horizon bounds on ultra-slow rotary embeddings, these results show that standard 32-bit inference offers no inherent barrier to cryptanalytic parameter recovery of real pretrained Transformers under continuous-query access.

\section*{AI-Use Disclosure}

The method design, mathematical derivations and proofs, experiment implementation and analysis, and manuscript writing of this paper were all completed with the assistance of large language models.
All results, proofs, code, and text have been independently verified by the authors, who take full responsibility for their correctness.

\bibliographystyle{abbrv}
\bibliography{references}

\clearpage
\appendix
\renewcommand{\theHsection}{app.\Alph{section}}
\section{Proofs and Operator Derivations}
\label{app:proofs}

This appendix provides complete proofs for the deterministic native-\texttt{FP32} theorems and operators in Sections~\ref{sec:theory}, \ref{sec:practical}, and~\ref{sec:deep_analysis}.

\subsection{Dyadic Outer Decoupling (Proposition~\ref{prop:fln_tangent})}
\label{app:fln_tangent}

\begin{proof}
Let $U = [u_1, \dots, u_p] \in \R^{d \times p}$ satisfy $U^\T U = I_p$ and $U U^\T = P = I_d - \frac{1}{d}\1\1^\T$.
For $x = \pm \eta_{\mathrm{lm}} u_k$ with $\eta_{\mathrm{lm}} \gg 1$, the backbone output obeys $X_L(\pm \eta_{\mathrm{lm}} u_k) = \pm \eta_{\mathrm{lm}} u_k + G_0(\pm u_k) + O(\eta_{\mathrm{lm}}^{-1})$.
Applying $\FinalLN$ maps the leading carrier onto $\pm \sqrt{d}\,u_k + O(\eta_{\mathrm{lm}}^{-1})$, yielding
\[
  Y_{\mathrm{logits}}(\pm \eta_{\mathrm{lm}} u_k) = b_{\mathrm{lm}} + W_{\mathrm{lm}}\beta_f \pm \sqrt{d}\,W_{\mathrm{lm}}\diag(\gamma_f) u_k + O(\eta_{\mathrm{lm}}^{-1} + u_{32}).
\]
Averaging antipodal pairs cancels the odd term identically and isolates $\widehat{b}_{\mathrm{lm}} = b_{\mathrm{lm}} + W_{\mathrm{lm}}\beta_f$, while summing half-differences against $u_k^\T$ uses $\sum_{k=1}^p u_k u_k^\T = P$ to recover $\widehat{A}_{\unemb} = W_{\mathrm{lm}}\diag(\gamma_f)P + O(\eta_{\mathrm{lm}}^{-1} + u_{32})$.
On the tangent space orthogonal to $x$, differentiating $\LN(x) = \gamma_f \odot \sqrt{d}\,Px / \|Px\|_2 + \beta_f$ along $v \perp x$ eliminates the radial derivative $(Px)^\T v = 0$, giving the horizon-free tangent map $T_x^\perp(v) = \frac{\sqrt{d}}{\|Px\|_2} \widehat{A}_{\unemb} v$.
\end{proof}

\subsection{Orthogonal Golub--Pereyra Hessian Splitting (Theorem~\ref{thm:gp_vp})}
\label{app:gp_vp}

\begin{proof}
Let $F(\theta) \in \R^{N_{\eff} \times Hp}$ have constant full column rank $Hp$ on an open neighborhood of $\theta$, so $G(\theta) = F^\T F = V\Lambda V^\T \succ 0$ is smoothly invertible via $G^+ = G^{-1} = V\Lambda^{-1}V^\T$ without active singular-value truncation.
Set $P_F = F G^{-1} F^\T$, $P_F^\perp = I - P_F$, $M^\star = G^{-1} F^\T Y$, and $R = P_F^\perp Y$, satisfying $F^\T R = 0$ and $P_F^\perp F = 0$ identically.
Differentiating $P_F^\perp = I - F (F^\T F)^{-1} F^\T$ along $\delta\theta$ via the Golub--Pereyra formula~\cite{golub1973varpro} yields
\[
  D P_F^\perp[\delta\theta] = -P_F^\perp (DF[\delta\theta]) G^{-1} F^\T - F G^{-1} (DF[\delta\theta])^\T P_F^\perp.
\]
Applying this operator to $Y$ gives $DR[\delta\theta] = -J_1[\delta\theta] - J_2[\delta\theta]$ with
\[
  J_1[\delta\theta] = P_F^\perp\big(DF[\delta\theta]\,M^\star\big) \in \mathrm{range}(F)^\perp,
  \qquad
  J_2[\delta\theta] = F G^{-1}\big(DF[\delta\theta]^\T R\big) \in \mathrm{range}(F).
\]
Because $P_F^\perp F = 0$, the cross inner product vanishes identically:
\[
  \langle J_1[\delta\theta_1], J_2[\delta\theta_2]\rangle_\Frob
  = \tr\!\big(M^{\star\T} DF[\delta\theta_1]^\T P_F^\perp F G^{-1} DF[\delta\theta_2]^\T R\big) \equiv 0.
\]
Likewise, $\langle J_2[\delta\theta], R\rangle_\Frob = \tr(R^\T F G^{-1} DF[\delta\theta]^\T R) = 0$ since $F^\T R = 0$.
Hence $\nabla_\theta \mathcal{L}_{\mathrm{VP}} = -J_1^\T R$, and the exact full Golub--Pereyra Gauss--Newton Hessian is
\[
  H_{\mathrm{GP}}(\theta) = (J_1 + J_2)^\T (J_1 + J_2) = J_1^\T J_1 + J_2^\T J_2 \succeq 0.
\]
For part~(3), writing $Y = F(\theta^\star) M_{\mathrm{true}} + \Xi$ with $\Delta F = F(\theta^\star) - F(\theta) = O(\|\Delta\theta\|)$ gives $M^\star(\theta) = M_{\mathrm{true}} + G^{-1} F^\T \Delta F\,M_{\mathrm{true}} + G^{-1} F^\T \Xi$.
Since $\|G^{-1} F^\T\|_2 = \sigma_{\min}(F)^{-1} = \kappa(G)^{1/2}/\sigma_{\max}(F)$, the deterministic mismatch contributes $O(\kappa(G)^{1/2}\|\Delta\theta\|)$ while projecting isotropic noise $\Xi$ onto the $Hp$-dimensional column span scales by $\sqrt{Hp/N_{\eff}}$, so Weyl/Eckart--Young perturbation yields
\[
  \tau_{\mathrm{tail}} = \frac{\|M^\star - \Pi_r(M^\star)\|_\Frob}{\|M^\star\|_\Frob}
  = O\!\left(\kappa(G)^{1/2}\Big(\|\Delta\theta\| + \frac{\sigma_\xi}{\|M_{\mathrm{true}}\|_\Frob}\sqrt{\frac{Hp}{N_{\eff}}}\Big)\right).
\]
On the training design $F(\theta)$, $F^\T R = 0$ implies $\|F\Pi_r(M^\star) - Y\|_\Frob^2 - \|R\|_\Frob^2 = \|F(M^\star - \Pi_r(M^\star))\|_\Frob^2 = O(\tau_{\mathrm{tail}}^2)$.
On an independent validation set $(F_{\mathrm{val}}, Y_{\mathrm{val}})$ of size $N_{\mathrm{val}}$ drawn from the same isotropic distribution, the linear cross-term $2\langle F_{\mathrm{val}}(M^\star - \Pi_r(M^\star)), R_{\mathrm{val}}\rangle_\Frob$ has zero mean and standard deviation $O(\tau_{\mathrm{tail}}/\sqrt{N_{\mathrm{val}}})$, giving total validation shift $O(\tau_{\mathrm{tail}}^2 + \tau_{\mathrm{tail}}/\sqrt{N_{\mathrm{val}}})$.
\end{proof}

\subsection{Multi-Copy RoPE Fr\'echet Derivative (Theorem~\ref{thm:multicopy_vandermonde})}
\label{app:multicopy}

\begin{proof}
For $[X^{k_x}, Y^{\Delta - k_x + 1}]$ read at $t = \Delta$, the foreground log-sum-exp is
\[
  L_{\mathrm{fg}} = \log \sum_{k \in \mathcal{K}_{\mathrm{fg}}} \exp\!\big(r^{-1/2} q^\T R(k) k_x\big).
\]
Differentiating $L_{\mathrm{fg}}$ produces the softmax-weighted average
\[
  \delta L_{\mathrm{fg}} = \sum_{k \in \mathcal{K}_{\mathrm{fg}}} w_k^{\mathrm{fg}}\, r^{-1/2}\big(\delta q^\T R(k) k_x + q^\T R(k) \delta k_x\big).
\]
Because each $2\times 2$ rotation block $R_{\theta_b}(k)$ is linear in $(\cos k\theta_b, \sin k\theta_b)$ and satisfies $R_{\theta_b}(k)^\T = R_{\theta_b}(-k)$, defining $(\bar{c}_{\mathrm{fg}}, \bar{s}_{\mathrm{fg}}) = \sum_{k \in \mathcal{K}_{\mathrm{fg}}} w_k^{\mathrm{fg}} (\cos k\theta, \sin k\theta)$ collapses the sum to
\[
  \delta L_{\mathrm{fg}} = r^{-1/2}\big(\delta q \cdot R(\bar{c}_{\mathrm{fg}}, \bar{s}_{\mathrm{fg}}) k_x + R(\bar{c}_{\mathrm{fg}}, -\bar{s}_{\mathrm{fg}}) q \cdot \delta k_x\big).
\]
Subtracting the analogous background derivative yields~\eqref{eq:lse_frechet}.
For part~(3), let $X_\pm = \alpha_c Y \pm \beta_c U$ with $\alpha_c^2 + \beta_c^2 = 1$, $Y \perp U$, and $Y, U \in \mathbb{S}_p(\sqrt{d})$, so $\|X_\pm\|_2 = \sqrt{d}$ identically and Pre-LN acts as the identity on both $X_\pm$ and $Y$.
The affine keys are $k_h(X_\pm) = W_{K,h}(\alpha_c Y \pm \beta_c U) + b_{K,h}$ and $k_h(Y) = W_{K,h} Y + b_{K,h}$.
Hence the lag-1 attention logits satisfy
\[
  \ell^\pm = r^{-1/2} q_h(Y)^\T \Big[R(1)\big(\alpha_c W_{K,h} Y \pm \beta_c W_{K,h} U + b_{K,h}\big) - \big(W_{K,h} Y + b_{K,h}\big)\Big].
\]
Averaging $\frac{1}{2}(\ell^+ + \ell^-)$ cancels the $\pm \beta_c W_{K,h} U$ term identically, leaving
\[
  \frac{\ell^+ + \ell^-}{2} = r^{-1/2} q_h(Y)^\T \Big[(\alpha_c R(1) - I_r) W_{K,h} Y + (R(1) - I_r) b_{K,h}\Big].
\]
Adding $(1-\alpha_c)\tilde{Y}^\T M_{1,h} Y = (1-\alpha_c) r^{-1/2} q_h(Y)^\T R(1) W_{K,h} Y$ yields
\[
  \delta_{0,h}(Y) = r^{-1/2} q_h(Y)^\T (R(1) - I_r)\big(W_{K,h} Y + b_{K,h}\big).
\]
Since $R(1) - I_r$ vanishes identically on all $r - r_{\rot}$ pass-through coordinates, only the rotary subspace $(W_{K,h,\rot} Y + b_{K,h,\rot})$ survives.
\end{proof}

\subsection{Block-Schur Downdate and Schur-LOO / VIF (Theorem~\ref{thm:schur_loo_vif})}
\label{app:schur_loo_vif}

\begin{proof}
Since $\lambda_\Phi > 0$, $G = \tilde{\Phi}^\T \tilde{\Phi} + \lambda_\Phi I = V\Lambda V^\T \succ 0$ has strictly positive eigenvalues $\lambda_k \ge \lambda_\Phi > 0$, so $G^{-1} = V\Lambda^{-1}V^\T$ is exact with diagonal $h_{jj} = (G^{-1})_{jj} = \sum_k V_{jk}^2 / \lambda_k$.
Partitioning $G$ into retained block $\mathcal{K}$ and deleted block $\mathcal{D}$ with optimal unrestricted weights $\Lambda^{(0)} = G^{-1}\tilde{\Phi}^\T Y_{\mathrm{tr}} = [\Lambda_{\mathcal{K}}^{(0)}; A_{\mathcal{D}}^{(0)\T}]$, completing the square gives $\mathcal{J}(\Lambda) - \mathcal{J}(\Lambda^{(0)}) = \tr((\Lambda - \Lambda^{(0)})^\T G (\Lambda - \Lambda^{(0)}))$.
Minimizing over $\Lambda_{\mathcal{K}}$ subject to $A_{\mathcal{D}} = 0$ yields the block-Schur downdate $\Lambda_{\mathcal{K}}^{\mathrm{down}} - \Lambda_{\mathcal{K}}^{(0)} = G_{\mathcal{K}\mathcal{K}}^{-1} G_{\mathcal{K}\mathcal{D}} A_{\mathcal{D}}^{(0)\T}$, whose exact excess is
\[
  \mathcal{J}(\Lambda_{\mathcal{K}}^{\mathrm{down}}) - \mathcal{J}(\Lambda^{(0)})
  = \tr\!\Big(A_{\mathcal{D}}^{(0)}\big(G_{\mathcal{D}\mathcal{D}} - G_{\mathcal{D}\mathcal{K}} G_{\mathcal{K}\mathcal{K}}^{-1} G_{\mathcal{K}\mathcal{D}}\big) A_{\mathcal{D}}^{(0)\T}\Big)
  = \tr\!\big(A_{\mathcal{D}}^{(0)} S_{\mathcal{D}|\mathcal{K}} A_{\mathcal{D}}^{(0)\T}\big) \ge 0.
\]
Setting $\mathcal{D} = \{j\}$ reduces the Schur complement to $S_{jj|\mathcal{K}} = 1 / (G^{-1})_{jj} = 1 / h_{jj}$, where $S_{jj|\mathcal{K}} = G_{jj} - G_{j,\mathcal{K}} G_{\mathcal{K}\mathcal{K}}^{-1} G_{\mathcal{K},j} \le G_{jj} = \|\phi_j\|_2^2 + \lambda_\Phi$.
Hence $h_{jj} \ge (\|\phi_j\|_2^2 + \lambda_\Phi)^{-1}$, giving the exact regularized lower bound $\mathrm{VIF}_j^{\mathrm{reg}} = \|\phi_j\|_2^2 h_{jj} \ge \|\phi_j\|_2^2 / (\|\phi_j\|_2^2 + \lambda_\Phi)$ (reducing to $\mathrm{VIF}_j^{(0)} \ge 1$ as $\lambda_\Phi \to 0^+$) and $s_j^{\mathrm{LOO}} = \|a_j\|_2 \|\phi_j\|_2 / (\sqrt{\mathrm{VIF}_j^{\mathrm{reg}}}\,\|Y_{\mathrm{tr}}\|_\Frob)$.
For part~(3), residual noise $E$ with $\|E\|_\Frob = \varepsilon_{\mathrm{res}}\|Y_{\mathrm{tr}}\|_\Frob$ projects through $(G^{-1})_{g,:}\tilde{\Phi}^\T E$ with amplification $\sqrt{h_{gg}} = \sqrt{\mathrm{VIF}_g^{\mathrm{reg}}}/\|\phi_g\|_2$, inducing $O(\varepsilon_{\mathrm{res}}(\|Y_{\mathrm{tr}}\|_\Frob/\sqrt{N_{\mathrm{tr}}})\max_g \sqrt{\mathrm{VIF}_g^{\mathrm{reg}}})$ bias drift into $\hat{c}_{\tot}$.
\end{proof}

\subsection{Two-Layer Orthogonal FFN Sign Algebra (Theorem~\ref{thm:two_layer_sign})}
\label{app:two_layer_sign}

\begin{proof}
Under an orthogonal split $x_\pm = c z_{\mathrm{anc}} \pm s u_m$ with $z_{\mathrm{anc}} \in S$, $u_m \in T$, $S \perp T$, flipping $w_T \mapsto -w_T$ swaps $w^\T x_+ \leftrightarrow w^\T x_-$ and leaves the even average $\frac{1}{2}(\GELU(w^\T x_+ + b) + \GELU(w^\T x_- + b))$ identically invariant.
On full-$\R^p$ single-token antipodal pairs $(+z, -z)$, however, $v_+ = \hat{w}_S + \hat{w}_T$ and $v_- = \hat{w}_S - \hat{w}_T$ obey
\[
  (v_+^\T z)^2 - (v_-^\T z)^2 = 4(\hat{w}_S^\T z)(\hat{w}_T^\T z) \not\equiv 0,
\]
so the even basis functions $\phi_{\mathrm{even}}(v_\pm^\T z)$ are linearly independent and uniquely resolve cross-block relative signs.
Moreover, by~\eqref{eq:gelu_parity}, flipping $(w_j, b_j) \mapsto (-w_j, -b_j)$ maps $\frac{1}{2}(\GELU(-w_j^\T z - b_j) + \GELU(w_j^\T z - b_j)) = \frac{1}{2}(\GELU(w_j^\T z + b_j) + \GELU(-w_j^\T z + b_j)) - b_j$, shifting only the constant intercept by $-b_j a_j$ while leaving all non-constant even terms strictly invariant.
Second, suppose a subset $\mathcal{F}$ of neurons carries flipped global signs $(w_j^{\mathrm{cur}}, b_j^{\mathrm{cur}}) = (-w_j^\star, -b_j^\star)$.
By~\eqref{eq:gelu_parity},
\[
  \GELU(w_j^{\star\T} z + b_j^\star) = \GELU(-w_j^{\mathrm{cur}\T} z - b_j^{\mathrm{cur}}) = \GELU(w_j^{\mathrm{cur}\T} z + b_j^{\mathrm{cur}}) - w_j^{\mathrm{cur}\T} z - b_j^{\mathrm{cur}}.
\]
Summing over $j = 1, \dots, m$ leaves $\Phi(Z)$ unchanged, shifts the intercept column $\1$ by $-\sum_{j\in\mathcal{F}} b_j^{\mathrm{cur}} a_j$ (which is absorbed identically by the free intercept in $[\Phi, z_{\mathrm{sc}} Z, \1]$ regression), and injects the exact linear defect $\Delta L = -\sum_{j=1}^{m} \alpha_j a_j (w_j^{\mathrm{cur}})^\T$ with $\alpha_j = \mathbf{1}_{\{j \in \mathcal{F}\}}$.
Taking Frobenius inner products against the linearly independent rank-1 basis $\{a_i (w_i^{\mathrm{cur}})^\T\}_{i=1}^m$ uses $\langle a_i w_i^\T, a_j w_j^\T\rangle_\Frob = (a_i^\T a_j)(w_i^\T w_j)$ to yield the uniquely solvable SPD Hadamard-Gram system~\eqref{eq:hadamard_sign}.
\end{proof}

\subsection{Streaming Parallel Ordering Equations}
\label{app:streaming_ord}

We state the exact chunked 2D BLAS forward action $\mathcal{M}_{\mathrm{ord}}(u)$ and algebraic adjoint $\mathcal{M}_{\mathrm{ord}}^\T(R)$ used in Stage~3 without allocating any 4D $[b_c, d, H, m]$ contraction tensor.

Let $u = (B_{\mathrm{AF}}, B_{\mathrm{FA}}, B_{\mathrm{AA}}, C_{\mathrm{pr}})$ pack $B_{\mathrm{AF}}, B_{\mathrm{FA}} \in \R^{H \times m}$, $B_{\mathrm{AA}} \in \R^{H \times H}$ (zero diagonal), and $C_{\mathrm{pr}} \in \R^{H \times p}$ ($N_{\mathrm{unk}} = 2Hm + H(H-1) + Hp$ unknowns).
Denote full-$d$ outputs by $M_{\OV,h} \in \R^{d \times p}$ and $A_{\mathrm{full}} \in \R^{m \times d}$ (rows $a_j^\T$), and their centered projections entering downstream Pre-LNs by $M_{\OV,h}^{(p)} := U^\T M_{\OV,h} \in \R^{p \times p}$ and $A_p := A_{\mathrm{full}} U \in \R^{m \times p}$.
For each chunk of $b_c$ sphere pairs $(x_b, y_b) \in \mathbb{S}_p(\sqrt{d}) \times \mathbb{S}_p(\sqrt{d})$ with $\Delta x_b = x_b - y_b$ and spherical tangent projector $J_z = I_p - \frac{1}{d} z z^\T$ (Section~\ref{subsec:arch}), write the lag-$\Delta$ attention logit between query $y$ and key $x$ as
$s_{\Delta,h}(x, y) = y^\T M_{\Delta,h}^{(p)} x + \mu_{\Delta,h}^\T y + \nu_{\Delta,h}^\T x + \gamma_{\Delta,h}$,
where $M_{\Delta,h}^{(p)} \in \R^{p \times p}$ is the top-$p \times p$ bilinear block of $M_{\Delta,h}$, $\mu_{\Delta,h} := r^{-1/2} W_{Q,h}^{\eff\T} R(\Delta) b_{K,h}^{\eff} \in \R^p$ is the rotated key-bias term, and $\nu_{\Delta,h} := r^{-1/2} W_{K,h}^{\eff\T} R(\Delta)^\T b_{Q,h}^{\eff} \in \R^p$ is the query-bias term.
Setting $s_{1,bh} := s_{1,h}(x_b, y_b)$ and $s_{0,bh} := s_{0,h}(y_b, y_b)$, we precompute per-head causal lag-1 quantities:
\begin{align*}
  p_{bh} &= \bigl(1 + \exp(-(s_{1,bh} - s_{0,bh}))\bigr)^{-1}, \qquad p'_{bh} = p_{bh}(1 - p_{bh}), \\
  g_{1,bh} &= M_{1,h}^{(p)\T} y_b + \nu_{1,h} \in \R^p, \\
  g_{2,bh} &= M_{1,h}^{(p)} x_b + \mu_{1,h} - \bigl(M_{0,h}^{(p)} + M_{0,h}^{(p)\T}\bigr) y_b - (\mu_{0,h} + \nu_{0,h}) \in \R^p, \\
  v_{bh}^\perp &= J_{y_b}\bigl(p_{bh} M_{\OV,h}^{(p)} \Delta x_b\bigr), \quad
  d^{(x)}_{bh} = J_{x_b}\bigl(M_{\OV,h}^{(p)} x_b\bigr), \quad
  d^{(y)}_{bh} = J_{y_b}\bigl(M_{\OV,h}^{(p)} y_b\bigr),
\end{align*}
together with GELU evaluations $s^{(x)}_{bj} = \sigma(w_j^\T x_b + b_j)$, $s^{(y)}_{bj} = \sigma(w_j^\T y_b + b_j)$, $s'_{bj} = \sigma'(w_j^\T y_b + b_j)$, and radial pullbacks $c^{(x)}_{bj} = s^{(x)}_{bj}\langle x_b, a_{p,j}\rangle / d$, $c^{(y)}_{bj} = s^{(y)}_{bj}\langle y_b, a_{p,j}\rangle / d$.
Chunk memory is $O(N(H + m) + NHp)$.

\paragraph{Factorized Forward Action $Y_{\mathrm{chunk}} = (\mathcal{M}_{\mathrm{ord}} u)_{\mathrm{chunk}} \in \R^{b_c \times d}$.}
(1) \emph{Attn$\to$FFN ($B_{\mathrm{AF}}$):} Compute $V_W[h,:,:] = v^\perp_h W_{\eff}^\T \in \R^{b_c \times m}$ via 2D \texttt{DGEMM}, form $\alpha_{bj} = \sum_h B_{\mathrm{AF}}[h,j]\,V_W[h,b,j]$, and set $Y_{\mathrm{AF}} = (s' \odot \alpha) A_{\mathrm{full}}$.
(2) \emph{Incoming perturbations ($B_{\mathrm{FA}}, B_{\mathrm{AA}}, C_{\mathrm{pr}}$):} Assemble
\begin{align*}
  D^{(x)}_{hb} &= \sum_{j=0}^{m-1} B_{\mathrm{FA}}[h,j]\, s^{(x)}_{bj} a_{p,j}
    - \Bigl(\sum_{j=0}^{m-1} B_{\mathrm{FA}}[h,j] c^{(x)}_{bj}\Bigr) x_b
    + \sum_{h'\neq h} B_{\mathrm{AA}}[h,h'] d^{(x)}_{bh'} + J_{x_b} C_{\mathrm{pr}}[h], \\
  D^{(y)}_{hb} &= \sum_{j=0}^{m-1} B_{\mathrm{FA}}[h,j]\, s^{(y)}_{bj} a_{p,j}
    - \Bigl(\sum_{j=0}^{m-1} B_{\mathrm{FA}}[h,j] c^{(y)}_{bj}\Bigr) y_b
    + \sum_{h'\neq h} B_{\mathrm{AA}}[h,h'] d^{(y)}_{bh'} + J_{y_b} C_{\mathrm{pr}}[h], \\
  V^{\mathrm{ex}}_{hb} &= \sum_{h'\neq h} B_{\mathrm{AA}}[h,h'] v^\perp_{bh'}.
\end{align*}
(3) \emph{Causal attention linearization:}
\begin{align*}
  Y_{\mathrm{chunk}, b} &= Y_{\mathrm{AF}, b}
    + \sum_{h=0}^{H-1} M_{\OV,h}\!\Bigl(p_{bh}\bigl(D^{(x)}_{hb} - D^{(y)}_{hb}\bigr) + (1 - p_{bh})\, V^{\mathrm{ex}}_{hb}\Bigr) \\
    &\quad + \sum_{h=0}^{H-1} p'_{bh}\Bigl(\langle g_{1,bh}, D^{(x)}_{hb} \rangle + \langle g_{2,bh}, D^{(y)}_{hb} + V^{\mathrm{ex}}_{hb} \rangle\Bigr) M_{\OV,h} \Delta x_b.
\end{align*}

\paragraph{Exact Algebraic Adjoint $\mathcal{M}_{\mathrm{ord}}^\T(R)$.}
For chunk residual $R_{\mathrm{chunk}} \in \R^{b_c \times d}$ (rows $R_b^\T$), define $m_{bh} := \langle R_b, M_{\OV,h}\Delta x_b\rangle p'_{bh}$ and $u_{bh} := M_{\OV,h}^\T R_b \in \R^p$:
\begin{align*}
  \bar{D}^{(x)}_{hb} &= p_{bh} u_{bh} + m_{bh} g_{1,bh}, \qquad
  \bar{D}^{(y)}_{hb} = -p_{bh} u_{bh} + m_{bh} g_{2,bh}, \qquad
  \bar{V}^{\mathrm{ex}}_{hb} = (1 - p_{bh}) u_{bh} + m_{bh} g_{2,bh},
\end{align*}
and accumulate via 2D \texttt{DGEMM}:
\begin{align*}
  G_{\mathrm{AF}}[h,j] &\mathrel{+}= \sum_{b=0}^{b_c-1} s'_{bj}\,\langle R_b, a_j \rangle\, V_W[h,b,j], \\
  G_{\mathrm{FA}}[h,j] &\mathrel{+}= \sum_{b=0}^{b_c-1} \Bigl(s^{(x)}_{bj}\langle \bar{D}^{(x)}_{hb}, a_{p,j} \rangle - \langle \bar{D}^{(x)}_{hb}, x_b \rangle c^{(x)}_{bj} + s^{(y)}_{bj}\langle \bar{D}^{(y)}_{hb}, a_{p,j} \rangle - \langle \bar{D}^{(y)}_{hb}, y_b \rangle c^{(y)}_{bj}\Bigr), \\
  G_{\mathrm{AA}}[h,h'] &\mathrel{+}= \sum_{b=0}^{b_c-1} \Bigl(\langle \bar{D}^{(x)}_{hb}, d^{(x)}_{bh'} \rangle + \langle \bar{D}^{(y)}_{hb}, d^{(y)}_{bh'} \rangle + \langle \bar{V}^{\mathrm{ex}}_{hb}, v^\perp_{bh'} \rangle\Bigr), \\
  G_{\mathrm{pr}}[h] &\mathrel{+}= \sum_{b=0}^{b_c-1} \bigl(J_{x_b}\bar{D}^{(x)}_{hb} + J_{y_b}\bar{D}^{(y)}_{hb}\bigr).
\end{align*}
Inner-product checks confirm relative adjoint accuracy $\DetAdjErrSThree$ in \texttt{FP64}.

\subsection{Pre-LN Bias Gauge, \texorpdfstring{$T=1$}{T=1} Orthogonality, and \texorpdfstring{$P_{\ell+1}$}{P} Verifier (Theorem~\ref{thm:bias_layer})}
\label{app:bias_layer}

\begin{proof}
First, since $\LN(x + \alpha\1_d) \equiv \LN(x)$ for any scalar $\alpha \in \R$, shifting $c_\ell \mapsto c_\ell + \alpha_\ell \1_d$ adds $(\sum_{j=0}^{k-1}\alpha_j)\1_d$ to every $X_k$ ($k > \ell$), leaving all intermediate LayerNorm outputs invariant; imposing $\sum_{\ell=0}^{L-1}\alpha_\ell = 0$ preserves $X_L$ as well, yielding the $(L-1)$-dimensional mean-bias gauge.
Second, expanding $X_L(\eta z) - \eta z = G_0(z) + c_{\tot} + \eta^{-1}\sum_{k=0}^{L-2} J_{>k}(z) c_k + O(\eta^{-2})$ shows that differential bias sensitivities scale as $O(\eta^{-1})$.
Weighting residuals by $\eta^2$ amplifies $\eta$-independent error $\Delta G_0$ relative to $\eta^{-1} J_{>k}(z)\Delta c_k$, inflating $\kappa(G)$ quadratically in $\eta_{\max}/\eta_{\min}$, whereas equal-weighted low-$\eta$ multi-scale Gauss--Newton balances all Jacobian columns to $O(1)$.
Third, at $T = 1$, causal softmax has only one key index $s = 0$, so $p_{h,0,0} \equiv 1$ identically regardless of $(W_Q, b_Q, W_K, b_K)$, giving $\partial X_L / \partial(W_Q, b_Q, W_K, b_K) \equiv 0$.
Fourth, moving neuron $j$ from $\ell_0$ to $\ell'$ while transferring $\bar{\phi}_j a_j$ from $c_{\ell'}$ to $c_{\ell_0}$ conserves $c_{\tot}$ identically and replaces $\phi_j$ by $\phi_j - \bar{\phi}_j$; linearizing through $P_{\ell+1} = \partial X_L / \partial X_{\ell+1}$ gives~\eqref{eq:dc_comp_move}, and substituting $r = \alpha_{\mathrm{true}}\Delta y^{\mathrm{mc}}$ ($\alpha_{\mathrm{true}} \in \{0, 1\}$, $\|\Delta y^{\mathrm{mc}}\|_\Frob > 0$) yields $\alpha_j^\star = \langle r, \Delta y^{\mathrm{mc}}\rangle_\Frob / \|\Delta y^{\mathrm{mc}}\|_\Frob^2 = \alpha_{\mathrm{true}}$.
\end{proof}

\subsection{Schur-Quotient Lie-\texorpdfstring{$\mathrm{GL}(r)$}{GL(r)} Manifold (Theorem~\ref{thm:schur_lie})}
\label{app:schur_lie}

\begin{proof}
Under~\eqref{eq:lie_retract}, $(Q_{a,h}^{\mathrm{new}})^\T R_1 W_{K,h}^{\mathrm{new}} = Q_{a,h}^\T R_1 \exp(-E_h) R_1^\T R_1 \exp(E_h) W_{K,h} = Q_{a,h}^\T R_1 W_{K,h} = \sqrt{r}\,M_{1,h}$ identically since $R_1^\T R_1 = I_r$.
Conversely, any two full-rank factorizations sharing $M_1$ satisfy $\tilde{W}_K = G W_K$ and $\tilde{Q}_a = R_1 G^{-\T} R_1^\T Q_a$ for a unique $G \in \mathrm{GL}_r(\R)$, giving transitivity on $\mathrm{GL}^+(r)$.
For lag $\Delta$, the transformed score matrix is $r^{-1/2} Q_a^\T R_1 \exp(-E) R(\Delta - 1)\exp(E) W_K$; differentiating at $E = 0$ shows invariance for all $\Delta \in \mathbb{Z}$ holds if and only if $[E, R(\delta)] = 0$ for all $\delta \in \mathbb{Z}$.
Because $\theta_b \not\equiv 0, \pi \pmod{2\pi}$ and $\theta_a \not\equiv \pm \theta_b \pmod{2\pi}$, each $2\times 2$ block $R_{\theta_b}(\delta)$ is an irreducible real 2D representation with distinct conjugate eigenvalues $e^{\pm i\theta_b\delta} \neq \pm 1$, pairwise non-isomorphic across $b$ and disjoint from the $(r-r_{\rot})$-dimensional trivial representation $I_{r-r_{\rot}}$.
By Schur's Lemma, every $E \in \mathfrak{z}$ is block-diagonal with an arbitrary $(r-r_{\rot})\times(r-r_{\rot})$ pass-through block and a $2\times 2$ matrix commuting with non-trivial rotations in each rotary block---precisely $\alpha_b I_2 + \beta_b J_2$ ($J_2 = \begin{pmatrix}0 & -1\\ 1 & 0\end{pmatrix}$).
Hence $\dim\mathfrak{z} = (r-r_{\rot})^2 + r_{\rot}$ and $\dim(\mathfrak{gl}(r)/\mathfrak{z}) = r^2 - (r-r_{\rot})^2 - r_{\rot}$.
Direct multiplication verifies $[S_b, R_{\theta_b}(\delta)] = 2\sin(\theta_b\delta) S_b'$ with $S_b' = \begin{pmatrix}\tau_b & -\gamma_b\\ -\gamma_b & -\tau_b\end{pmatrix} \neq 0$, confirming all $2B$ squeeze modes lie strictly in $\mathfrak{gl}(r)/\mathfrak{z}$.
Finally, differentiating~\eqref{eq:lie_retract} at $E = 0$ gives $dW_K = \Pi_{\quot}(dE) W_K$ and $dQ_a = -R_1 \Pi_{\quot}(dE)^\T R_1^\T Q_a$, whose Frobenius adjoint is $G_E = \Pi_{\quot}(G_{W_K} W_K^\T - R_1^\T Q_a G_{Q_a}^\T R_1)$.
\end{proof}

\subsection{Output-Space VJP Variance Bound and Softmax Fisher Collapse (Theorem~\ref{thm:vjp_diag} \& Proposition~\ref{prop:fisher_cliff})}
\label{app:vjp_diag}
\label{app:fisher_cliff}

\begin{proof}
For Theorem~\ref{thm:vjp_diag}, let $u_k := \sqrt{w_k} J_{\mathrm{6L},ki}$ and let $z \in \{\pm 1\}^{N_{\mathrm{out}}}$ be i.i.d.\ Rademacher.
For a single draw $X = (\sum_k u_k z_k)^2 = \sum_k u_k^2 + \sum_{k \neq \ell} u_k u_\ell z_k z_\ell$, $\E[z_k z_\ell] = \delta_{k\ell}$ gives $\E[X] = \sum_k u_k^2 = H_{ii} \ge 0$.
Subtracting $\E[X]$ leaves $X - H_{ii} = \sum_{k \neq \ell} u_k u_\ell z_k z_\ell$.
Squaring and taking expectation, every pair $(k, \ell)$ with $k \neq \ell$ matches both $(k, \ell)$ and $(\ell, k)$ while all four-index terms with an unpaired index vanish, yielding
\[
  \mathrm{Var}(X) = 2 \sum_{k \neq \ell} u_k^2 u_\ell^2 = 2\Big(\big(\sum_k u_k^2\big)^2 - \sum_k u_k^4\Big) = 2\Big(H_{ii}^2 - \sum_k w_k^2 J_{\mathrm{6L},ki}^4\Big) \le 2 H_{ii}^2.
\]
Averaging $M$ independent draws divides variance by $M$, proving~\eqref{eq:vjp_var}.
For Proposition~\ref{prop:fisher_cliff}, on i.i.d.\ isotropic Gaussian inputs of length $T$, bounded attention logits satisfy $\max_{s \le t} a_{t,s} = O(1/t)$, so $\sum_{s=1}^t a_{t,s}^2 = O(1/t)$.
Under a non-degenerate rotary projection ($\|M_{\Delta,h,\rot}\|_\Frob > 0$) attaining target-horizon logit margin $\gamma_h \ge \log T + c_0$ above background keys, placing a repeated motif pair at lag $s^\star$ yields $a_{t,s^\star} \ge e^{\gamma_h}/(T + e^{\gamma_h}) \ge e^{c_0}/(1 + e^{c_0}) = \Omega(1)$, restoring $\sum_s a_{t,s}^2 = \Omega(1)$.
\end{proof}

\subsection{Native-FP32 Bounds and Ultra-Slow RoPE Proof (Lemma~\ref{lem:fp32_floor_outlier}, Theorem~\ref{thm:ultraslow_rope})}
\label{app:rope_proof}

\begin{proof}[Proof of Lemma~\ref{lem:fp32_floor_outlier}]
(1) For unit-RMS Gaussian coordinates $x_i \sim \mathcal{N}(0, 1)$, adding a small update $\delta_i$ in IEEE-754 RNE rounds $\delta_i$ to spacing $2 u_{32} 2^{\lfloor \log_2 |x_i|\rfloor}$; integrating the uniform bin variance $\frac{1}{12}(2 u_{32} 2^{\lfloor \log_2 |x_i|\rfloor})^2$ over $x_i \sim \mathcal{N}(0,1)$ gives RMS $\approx 0.425\,u_{32}\sqrt{d}$.
Rotating through $K$ orthogonal Haar frames decorrelates the RNE phase across frames, reducing variance as $O(u_{32}^2 / K)$ down to the $O(u_{32}^2)$ deterministic bias floor.
(2) When $e, y \in \mathcal{N}_{\mathrm{null}}$ satisfy $w_{\mathrm{out}}^\T e = w_{\mathrm{out}}^\T y = 0$ up to $O(u_{32})$ input rounding, the quantized pre-activation is $O(u_{32}\|w_{\mathrm{out}}\|_2)$.
Since~\eqref{eq:polarization_op} cancels constant and linear terms identically, the leading outlier residual is quadratic $O((u_{32}\|w_{\mathrm{out}}\|_2)^2) = O(u_{32}^2\rho^2)$, which stays below $O(1)$ unit signals up to $\rho_{\text{2-sided}}^* = O(u_{32}^{-1})$.
\end{proof}

\begin{proof}[Proof of Theorem~\ref{thm:ultraslow_rope}]
Set $\xi = \Delta / (N-1) \in [0, 1]$. As $N \to \infty$, $\Psi_{\mathrm{unif}}^\T \Psi_{\mathrm{unif}}$ converges to the $L^2[0,1]$ Gram matrix of $\{1, \cos(\Phi \xi), \sin(\Phi \xi)\}$, where $\cos(\Phi \xi) = 1 - \frac{1}{2}\Phi^2 \xi^2 + \frac{1}{24}\Phi^4 \xi^4 + O(\Phi^6)$ and $\sin(\Phi \xi) = \Phi \xi - \frac{1}{6}\Phi^3 \xi^3 + O(\Phi^5)$.
\begin{enumerate}
  \item \emph{Singular values and exact smallest singular vectors:}
  The symmetric pair $\{1, \cos(\Phi \xi)\}$ aligns with $v_1 = \frac{1}{\sqrt{2}}(1,1,0)^\T$, giving $\sigma_1 = \sqrt{2} + O(\Phi^2)$.
  Orthogonalizing $\sin(\Phi \xi) = \Phi \xi + O(\Phi^3)$ against $1$ gives $\Phi(\xi - \frac{1}{2})$ with $L^2[0,1]$ norm $\frac{\Phi}{2\sqrt{3}}$, yielding $\sigma_2 = \frac{\Phi}{2\sqrt{3}} + O(\Phi^3)$ and $v_2 = (O(\Phi), O(\Phi), 1+O(\Phi^2))^\T$.
  For $v_{\mathrm{gauge}} = \frac{1}{\sqrt{2}}(1,-1,0)^\T$, $\Psi_{\mathrm{unif}} v_{\mathrm{gauge}} = \frac{1}{\sqrt{2}}(1-\cos(\Phi \xi)) = \frac{\Phi^2}{2\sqrt{2}} \xi^2 + O(\Phi^4)$.
  Projecting $\xi^2$ orthogonally to $\operatorname{span}\{1, \xi\}$ leaves the shifted Legendre polynomial $P_2(\xi) = \xi^2 - \xi + \frac{1}{6}$ with $\|P_2\|_{L^2[0,1]}^2 = \frac{1}{180}$.
  Writing $\xi = \Phi^{-1}\sin(\Phi \xi) + O(\Phi^2)$ shows that the exact smallest right singular vector is
  \[
    v_3 = \frac{1}{\sqrt{2}}\Bigl(1 + O(\Phi^2),\; -1 + O(\Phi^2),\; -\frac{\Phi}{2} + O(\Phi^3)\Bigr)^\T,
  \]
  giving $\cos(\angle(v_3, v_{\mathrm{gauge}})) = 1 - \frac{\Phi^2}{16} + O(\Phi^4)$ and $\sigma_{\min}(\Psi_{\mathrm{unif}}) = \frac{\Phi^2}{12\sqrt{10}} + O(\Phi^4)$ ($\sigma_{\min}^2 = \frac{\Phi^4}{1440} + O(\Phi^6)$).
  For $\Psi_{bk} = N^{-1/2}[\cos(\Phi \xi)-1, \sin(\Phi \xi)]$, $\sigma_1(\Psi_{bk}) = \frac{\Phi}{\sqrt{3}} + O(\Phi^3)$; projecting $-\frac{1}{2}\Phi^2\xi^2$ orthogonally to $\Phi\xi$ leaves $-\frac{1}{2}\Phi^2(\xi^2 - \frac{3}{4}\xi)$ with $\|\xi^2 - \frac{3}{4}\xi\|_{L^2[0,1]}^2 = \frac{1}{80}$, giving $v_{bk,2} = (1+O(\Phi^2), \frac{3}{8}\Phi+O(\Phi^3))^\T$ and $\sigma_{\min}(\Psi_{bk}) = \frac{\Phi^2}{8\sqrt{5}} + O(\Phi^4)$ ($\sigma_{\min}^2 = \frac{\Phi^4}{320} + O(\Phi^6)$).

  \item \emph{Exact Fisher--Cram\'er--Rao bounds:} Under Gaussian noise $\mathcal{N}(0, \sigma_{\mathrm{eff}}^2 I_N)$, $\mathcal{I} = \frac{N}{\sigma_{\mathrm{eff}}^2}\Psi_{\mathrm{unif}}^\T \Psi_{\mathrm{unif}}$, so $(\mathcal{I}^{-1})_{ii} = \frac{\sigma_{\mathrm{eff}}^2}{N}\sum_{k=1}^3 v_{k,i}^2 / \sigma_k^2$.
  For $i \in \{1, 2\}$, $v_{3,i}^2 / \sigma_{\min}^2 = \frac{720}{\Phi^4}(1+O(\Phi^2))$, yielding $\sqrt{\mathrm{Var}(\hat{N}_{\stat})}, \sqrt{\mathrm{Var}(\hat{C}_{\min})} \ge \frac{12\sqrt{5}\,\sigma_{\mathrm{eff}}}{\sqrt{N}\Phi^2}(1+O(\Phi^2))$ and $\mathrm{Corr}(\hat{N}_{\stat}, \hat{C}_{\min}) = -1 + O(\Phi^4)$.
  For $i = 3$ ($\hat{S}_{\min}$), modes $k=2,3$ sum to $\frac{12}{\Phi^2} + \frac{180}{\Phi^2} = \frac{192}{\Phi^2}$, giving $\sqrt{\mathrm{Var}(\hat{S}_{\min})} \ge \frac{8\sqrt{3}\,\sigma_{\mathrm{eff}}}{\sqrt{N}\Phi}(1+O(\Phi^2))$.
  For $\Psi_{bk}$, $(\mathcal{I}_{bk}^{-1})_{11} = \frac{\sigma_{\mathrm{eff}}^2}{N}\frac{320}{\Phi^4}(1+O(\Phi^2))$ and $(\mathcal{I}_{bk}^{-1})_{22} = \frac{\sigma_{\mathrm{eff}}^2}{N}\frac{48}{\Phi^2}(1+O(\Phi^2))$, yielding $\frac{8\sqrt{5}\,\sigma_{\mathrm{eff}}}{\sqrt{N}\Phi^2}$ and $\frac{4\sqrt{3}\,\sigma_{\mathrm{eff}}}{\sqrt{N}\Phi}$.

  \item \emph{Exact Le Cam two-point minimax bounds:} Set $\theta_\pm = \theta_0 \pm \delta v_3$ with $\delta = \frac{\sigma_{\mathrm{eff}}}{2\sqrt{N}\sigma_{\min}}$.
  Since $\|\Psi_{\mathrm{unif}}(2\delta v_3)\|_2^2 = 4\delta^2\sigma_{\min}^2$, $D_{\mathrm{KL}}(P_+ \| P_-) = \frac{2N\delta^2\sigma_{\min}^2}{\sigma_{\mathrm{eff}}^2} = \frac{1}{2}$, and Le Cam's inequality yields
  \begin{align*}
    \inf_{\hat{\theta}}\sup_{\theta \in \{\theta_+,\theta_-\}} \E\bigl[\max(|\hat{N}_{\stat}-N_{\stat}|,\, |\hat{C}_{\min}-C_{\min}|)\bigr]
    &\ge \frac{\delta}{2\sqrt{2}}\Bigl(1 - \sqrt{\tfrac{D_{\mathrm{KL}}}{2}}\Bigr)\bigl(1+O(\Phi^2)\bigr) \\
    &= \frac{3\sqrt{5}\,\sigma_{\mathrm{eff}}}{2\sqrt{N}\Phi^2}\bigl(1+O(\Phi^2)\bigr).
  \end{align*}
  At every operational lag $\Delta \in \{0,\dots,N-1\}$, $|(2\delta\sqrt{N}\Psi_{\mathrm{unif}} v_3)_\Delta| \le \sqrt{5}\,\sigma_{\mathrm{eff}} N^{-1/2}(1+O(\Phi^2))$ (since $\max_{\xi\in[0,1]}|P_2(\xi)| = \frac{1}{6}$), canceling by $\Theta(\Phi^{-2})$.
  Perturbing along $v_{bk,2}$ analogously yields $\inf_{\hat{\theta}}\sup_\theta \E|\hat{\beta}_{C,\min}-\beta_{C,\min}| \ge \sqrt{5}\,\sigma_{\mathrm{eff}} N^{-1/2}\Phi^{-2}(1+O(\Phi^2))$.

  \item \emph{Exact causal softmax dilution:} With weights $w_\Delta = (1+\Delta)^{-2}$, define $S_k := \sum_{\Delta=0}^{N-1} \Delta^k / (1+\Delta)^2$.
  Euler--Maclaurin summation gives $S_0 = \frac{\pi^2}{6} + O(N^{-1})$, $S_1 = \ln N + O(1)$, $S_2 = N + O(\ln N)$, $S_3 = \frac{N^2}{2} + O(N)$, and $S_4 = \frac{N^3}{3} + O(N^2)$.
  Orthogonalizing $\frac{1}{2}\theta^2\Delta^2$ against $\{1, \theta\Delta\}$ yields the $2\times 2$ Schur complement residual
  \[
    \frac{\theta^4}{4}\!\left(S_4 - \frac{S_3^2}{S_2} - \frac{(S_2^2 - S_1 S_3)^2}{S_2(S_0 S_2 - S_1^2)}\right)
    = \frac{\theta^4 N^3}{48}\!\left(1 + O\!\left(\frac{\ln^2 N}{N}\right)\right).
  \]
  Comparing against the uniform-weight Schur residual $\frac{\theta^4 N^5}{720}$ yields exact equal-per-lag-noise CRLB degradation $\sqrt{(N^5/720)/(N^3/48)} = \frac{N}{\sqrt{15}} = \Theta(N)$; under probability-normalized weights $w_\Delta / \sum_j w_j$, dividing by $S_0 \to \frac{\pi^2}{6}$ reduces the ratio to $\frac{\pi}{\sqrt{90}}\sqrt{N} = \Theta(\sqrt{N})$.
\end{enumerate}
\end{proof}

\section{Detailed Native-FP32 Experimental Tables}
\label{app:tables}

This appendix provides the complete per-stage query token and operator verification ledger (Table~\ref{tab:app_stage_tokens}), the extended seven-step deterministic ablation progression supplementing Table~\ref{tab:fp32_progression} with layer-bias error $c_{\ell,p}$ and both validation/test 2,048-token WikiText-2 splits (Table~\ref{tab:app_progression}), and the complete per-head (all 24 heads) $M_{\OV}$ full-$d$ $L_\infty$ and per-layer L0--L5 FFN recovery breakdown (Table~\ref{tab:app_per_layer_fp32}) for unmodified \texttt{EleutherAI/\allowbreak pythia-14m}.

\begin{table}[htp]
\centering
\caption{Per-stage online query tokens and exact operator verification diagnostics for full native-\texttt{FP32} extraction of unmodified \texttt{EleutherAI/pythia-14m}.}
\label{tab:app_stage_tokens}
\footnotesize
\setlength{\tabcolsep}{4.8pt}
\begin{tabularx}{\linewidth}{@{}lrX@{}}
\toprule
\textbf{Pipeline Stage} & \textbf{Online Tokens} & \textbf{Deterministic Operator Verification Diagnostics} \\
\midrule
Stage 0 (Canary + Outer Head) & \DetTokStageZero{} & $W_{\mathrm{lm}}$ rel.\ $\DetWlmRel$ ($L_\infty\;\DetWlmLinf$), $b_{\mathrm{lm}}$ rel.\ $\DetBlmRel$; precision canaries passed \\
Stage 1A (Dual-Half Gluing) & \DetTokStageOneA{} & $t_s^\star{=}2^{-5}$, $[60,8,59]$; spectral cliffs $\DetCliffA\times / \DetCliffB\times$; gluing affinity $\ge \DetGlueAffMin$ \\
Stage 1B (GP-VP-GN + RoPE) & \DetTokStageOneB{} & $H_{\mathrm{GP}}$ sym.\ $\DetVpSymErr$, $\kappa(G){=}\DetVpCondG$, tail $\DetVpTailLeak$, $\Delta G_0{=}\DetDgZeroSOneB$ \\
Stage 2 (Polarization + LOO) & \DetTokStageTwo{} & \DetFfnMatched/\DetFfnExpected{} (0 ghosts, $m_{\mathrm{rem}}{=}\DetStageTwoRemTail$), med.\ $w$ rel.\ $\DetWRelMed$ (p90 $\DetWRelPNinety$), med.\ $a$ rel.\ $\DetARelMed$ \\
Stage 3 (Ordering + Biases) & \DetTokStageThree{} & Adjoint err.\ $\DetAdjErrSThree$; \DetHeadLayerAcc{} head \& \DetFfnLayerAcc{} FFN layer acc.; $c_p$ rel.\ $\DetCBlockPRel$ \\
Stage 4 (Schur-Lie Closure) & \DetTokStageFour{} & Gauge balance $\DetGaugeBalDiff$; Lie adj.\ $\DetAdjErrLie$; motif $\DetValMotifInit \to \DetValMotifFinal$; $\Delta G_0{=}\DetDgZeroSFour$ \\
\midrule
\textbf{Total (Ledger Reconciled)} & \textbf{\DetTokTotal{}} & \DetCallsTotal{} batched calls (\DetSeqsTotal{} seqs); \DetExtMin\;min ext.\ + \DetEvalSec\;s eval.; all finite \\
\bottomrule
\end{tabularx}
\end{table}

\begin{table}[htp]
\centering
\caption{Extended seven-step deterministic native-\texttt{FP32} progression on unmodified \texttt{Pythia-14M}, supplementing Table~\ref{tab:fp32_progression} with centered layer-bias error $c_{\ell,p}$ and both validation and test 2,048-token WikiText-2 Top-1 splits.}
\label{tab:app_progression}
\scriptsize
\setlength{\tabcolsep}{1.6pt}
\begin{tabular}{@{}lrrrrrrr@{}}
\toprule
\textbf{Cumulative Configuration} & \textbf{Tokens} & \textbf{Min} & $\max_h M_{\OV}$ & \textbf{FFN (Lyr)} & $c_{\ell,p}$ & \textbf{RT-64} & \textbf{WT-2k V / T} \\
\midrule
Base (Incomplete FFN) & \ProgBTok{} & \ProgBExtMin{} & $\ProgBMovMax$ & \ProgBFfnMatched{} (\ProgBFfnLayerAcc{}) & $\ProgBCPRel$ & \ProgBRTTopOne{} & \ProgBWTValTopOne{}/\ProgBWTTstTopOne{} \\
+ Exact Zero-Ghost FFN & \ProgCTok{} & \ProgCExtMin{} & $\ProgCMovMax$ & \ProgCFfnMatched{} (\ProgCFfnLayerAcc{}) & $\ProgCCPRel$ & \ProgCRTTopOne{} & \ProgCWTValTopOne{}/\ProgCWTTstTopOne{} \\
+ Query Compr.\ (No Lie) & \ProgDTok{} & \ProgDExtMin{} & $\ProgDMovMax$ & \ProgDFfnMatched{} (\ProgDFfnLayerAcc{}) & $\ProgDCPRel$ & \ProgDRTTopOne{} & \ProgDWTValTopOne{}/\ProgDWTTstTopOne{} \\
+ Long-Lag RoPE ($\le\!1024$) & \ProgETok{} & \ProgEExtMin{} & $\ProgEMovMax$ & \ProgEFfnMatched{} (\ProgEFfnLayerAcc{}) & $\ProgECPRel$ & \ProgERTTopOne{} & \ProgEWTValTopOne{}/\ProgEWTTstTopOne{} \\
+ Warm Inv-MSE \& BLUE & \ProgFTok{} & \ProgFExtMin{} & $\ProgFMovMax$ & \ProgFFfnMatched{} (\ProgFFfnLayerAcc{}) & $\ProgFCPRel$ & \ProgFRTTopOne{} & \ProgFWTValTopOne{}/\ProgFWTTstTopOne{} \\
+ Schur-Lie \& VJP Diag. & \ProgGTok{} & \ProgGExtMin{} & $\ProgGMovMax$ & \ProgGFfnMatched{} (\ProgGFfnLayerAcc{}) & $\ProgGCPRel$ & \ProgGRTTopOne{} & \ProgGWTValTopOne{}/\ProgGWTTstTopOne{} \\
\textbf{+ 32-Row Gauge Balance} & \textbf{\DetTokTotal{}} & \textbf{\DetExtMin{}} & \textbf{$\DetMovLinfMax$} & \textbf{\DetFfnMatched{} (\DetFfnLayerAcc{})} & \textbf{$\DetCBlockPRel$} & \textbf{\DetRTTopOne{}} & \textbf{\DetWTValTopOne{}/\DetWTTstTopOne{}} \\
\bottomrule
\end{tabular}
\end{table}

\begin{table}[htp]
\centering
\caption{Per-layer and per-head native-\texttt{FP32} recovery detail on unmodified \texttt{Pythia-14M}: full-$d$ $M_{\OV}$ $L_\infty$ error across all 24 attention heads (L0H0--L5H3) and exact FFN neuron recovery across layers L0--L5.}
\label{tab:app_per_layer_fp32}
\scriptsize
\setlength{\tabcolsep}{3.6pt}
\begin{tabular}{@{}lccccccc@{}}
\toprule
\textbf{Layer} & \textbf{Head 0} & \textbf{Head 1} & \textbf{Head 2} & \textbf{Head 3} & \textbf{Layer Max $M_{\OV}$} & \textbf{FFN Matched} & \textbf{Layer Acc.} \\
\midrule
L0 & $\DetHeadMovLZeroHZero$ & $\DetHeadMovLZeroHOne$ & $\DetHeadMovLZeroHTwo$ & $\DetHeadMovLZeroHThree$ & $\DetLayerMovMaxLZero$ & \DetLayerFfnMatchLZero/\DetLayerFfnExpLZero & 100.0\% \\
L1 & $\DetHeadMovLOneHZero$ & $\DetHeadMovLOneHOne$ & $\DetHeadMovLOneHTwo$ & $\DetHeadMovLOneHThree$ & $\DetLayerMovMaxLOne$ & \DetLayerFfnMatchLOne/\DetLayerFfnExpLOne & 100.0\% \\
L2 & $\DetHeadMovLTwoHZero$ & $\DetHeadMovLTwoHOne$ & $\DetHeadMovLTwoHTwo$ & $\DetHeadMovLTwoHThree$ & $\DetLayerMovMaxLTwo$ & \DetLayerFfnMatchLTwo/\DetLayerFfnExpLTwo & 100.0\% \\
L3 & $\DetHeadMovLThreeHZero$ & $\DetHeadMovLThreeHOne$ & $\DetHeadMovLThreeHTwo$ & $\DetHeadMovLThreeHThree$ & $\DetLayerMovMaxLThree$ & \DetLayerFfnMatchLThree/\DetLayerFfnExpLThree & 100.0\% \\
L4 & $\DetHeadMovLFourHZero$ & $\DetHeadMovLFourHOne$ & $\DetHeadMovLFourHTwo$ & $\DetHeadMovLFourHThree$ & $\DetLayerMovMaxLFour$ & \DetLayerFfnMatchLFour/\DetLayerFfnExpLFour & 100.0\% \\
L5 & $\DetHeadMovLFiveHZero$ & $\DetHeadMovLFiveHOne$ & $\DetHeadMovLFiveHTwo$ & $\DetHeadMovLFiveHThree$ & $\DetLayerMovMaxLFive$ & \DetLayerFfnMatchLFive/\DetLayerFfnExpLFive & 100.0\% \\
\midrule
\textbf{Global} & \multicolumn{4}{c}{Median full-$d$ $M_{\OV}\;L_\infty = \DetMovLinfMed$ (cos $\ge \DetMovCosMin$)} & \textbf{$\DetMovLinfMax$} & \textbf{\DetFfnMatched/\DetFfnExpected} & \textbf{\DetFfnLayerAcc{}} \\
\bottomrule
\end{tabular}
\end{table}

\end{document}